%% file: main.tex
\newif\ifGenericPathFormulation
\GenericPathFormulationfalse
\documentclass[11pt]{article}

\usepackage[margin=1in]{geometry}
\usepackage{mathtools}
\usepackage{amsmath,amssymb,amsthm}
\usepackage{xfrac}
\usepackage{graphicx}
\usepackage{booktabs}
\usepackage[ruled,vlined]{algorithm2e}
\usepackage{placeins}
\usepackage[dvipsnames]{xcolor}
\usepackage[hidelinks]{hyperref}
\usepackage[round]{natbib}
\usepackage[normalem]{ulem}
\usepackage{lmodern} 

\input{macros/macros}

\theoremstyle{definition}
\newtheorem{definition}{Definition}

\theoremstyle{plain}
\newtheorem{proposition}{Proposition}

\newtheorem{lemma}{Lemma}
\theoremstyle{remark}
\newtheorem{remark}{Remark}
\theoremstyle{definition}
\newtheorem{example}{Example}

\title{Stabilised Tempering for Transdimensional Monte Carlo}
\author{Laurence Davies$^{1}$,\quad Francesca R. Crucinio$^{2}$,\quad Matthew Sutton$^{3}$\\
$^{1}$ University of New South Wales, Australia\\
$^{2}$ ESOMAS \& Collegio Carlo Alberto, University of Turin, Italy \\
$^{3}$ University of Queensland, Australia}
\date{}

\begin{document}
\maketitle

\begin{abstract}
Geometric tempering is a simple, target-agnostic device for helping Markov chain Monte Carlo methods move between an initial distribution and a target distribution, and can mitigate some sampling difficulties by introducing intermediate distributions.
Its ease of implementation has made it a default choice in transdimensional problems.
However, some problems exhibit \textit{probability mass teleportation} wherein the sequence of intermediate distributions can exhibit dropout of probability mass in regions of the state space, or in entire models, only for that mass to return at the final target.
We study this mechanism in transdimensional sequential Monte Carlo and formulate an ideal KL-geometric mass-stabilised path whose marginal model log-odds move at constant speed.
We develop a local tangent approximation to this path and characterise its curvature-induced error.
The tangent construction is implemented in sequential Monte Carlo, with online evidence recycling used as an optional estimator-variance reduction device, and is examined in exact and challenging numerical examples.
\end{abstract}

\section{Introduction}
Transdimensional inference concerns probability distributions supported on spaces of the form
\begin{equation}
    \StateSpace
    =
    \bigcup_{\Model\in\ModelSet}
    \left(\{\Model\}\times\ParamSpace\right),
    \label{eq:state-space}
\end{equation}
where \(\ModelSet\) is a discrete model index set, \(\ParamSpace\subseteq\R^{\ModelDim}\) is the model-specific parameter space, and \(\ModelDim\) may vary with \(\Model\). The support is therefore a union of parameter spaces of potentially different dimensions, a so-called transdimensional space.
Such spaces arise naturally in Bayesian model choice, Bayesian nonparametrics, changepoint models, mixture models, and other posterior distributions with a discrete structural component.

Reversible-jump Markov chain Monte Carlo (RJMCMC) 
is a generalisation of the Metropolis-Rosenbluth-Teller-Hastings family of algorithms \citep{green_reversible_1995}, and
was developed as a principled Markov chain framework for sampling distributions on transdimensional spaces via the use of dimension-matching diffeomorphisms in the construction of the proposal distributions.
The difficulty of constructing these proposals for efficient performance is well-known and arises from the need to both match dimension and place probability mass in plausible regions that are often mismatched between individual models \citep{davies_transport_2023,hastie_towards_2005,al-awadhi_improving_2004,fan_automating_2008}.
Bespoke RJMCMC algorithms can be effective for particular model classes \citep{chevallier_reversible_2022,gagnon_nonreversible_2021}, but broadly efficient generic transdimensional proposals remain difficult to design a priori.
Moreover, while gradient-based Markov chain methods are central in many fixed-dimensional problems, cross-model moves are not naturally handled by standard gradient kernels.
Consequently, Langevin-based MCMC remains less developed in transdimensional settings.

Population-based tempering methods provide another route.
Instead of attempting to sample directly from a final target \(\FinalTarget\), these methods sample an intitial distribution $\InitialTarget$ and then propagate the sample population through a sequence of intermediate distributions \(\InitialTarget=  \Target_{\Temperature_0}, \Target_{\Temperature_1}, \dots, \Target_{\Temperature_T} = \FinalTarget\), indexed by an increasing schedule \(0 = \Temperature_0 < \Temperature_1 < \dots < \Temperature_T = 1\). 
This sequence is the tempering, or annealing, path.
Sequential Monte Carlo, annealed importance sampling, path sampling, simulated tempering, and parallel tempering all use this idea in different ways \citep{del_moral_sequential_2006,neal_annealed_2001,gelman_simulating_1998,marinari_simulated_1992,syed_parallel_2021}.
More generally, SMC is not restricted to tempering paths on a common state space. For example, \citet{naesseth_sequential_2014} construct auxiliary targets on an increasing sequence of probability spaces through a sequential decomposition of a graphical model. Here we focus instead on tempering paths defined on a common transdimensional state space.
In transdimensional applications, the path is often chosen by default to be geometric \citep{zhou_toward_2016}, but as we demonstrate in the next section
, this choice can introduce instability in various problem types. It is also possible to address the issue of particle diversity in transdimensional SMC by changing the sampler architecture rather than the path. A primary example is the interacting SMC design of \citet{jasra_interacting_2008} that runs restricted samplers on subsets of the full transdimensional state space that are known in advance to have better RJMCMC mixing performance, or even individual models, before combining all samples into the full transdimensional space at the final stage.

It is known that geometric tempering does not preserve regional probability mass \citep{woodard_sufficient_2009,tawn_weight-preserving_2020}.
In a transdimensional sampler this can mean that an important model has very small marginal probability across a large part of the path before returning at the final target.
For a finite-particle algorithm, such as SMC, the model can then be represented by few particles or no particles at all. In combination with the aforementioned issue with designing efficient RJMCMC proposals, this can lead to stubborn ``model-dropout'' that is distinct from ordinary within-model mixing difficulty.
We will show that the same default tempering scheme introduces similar instability on the marginal model space along the tempering sequence, and will subsequently propose a tangent mass-stabilised approach using quantities already available in a typical sequential Monte Carlo sampler algorithm.

\subsection{Other related work}

Earlier approaches toward automatic efficient RJMCMC proposals are numerous. \citet{green_delayed_2001} considered the challenge of inefficient proposals between non-overlapping targets by introducing a delayed-rejection mechanism with auxiliary proposals. \citet{hastie_towards_2005} tackled multi-modal conditional target densities through Gaussian mixture modelling and corresponding shift-whitening transformations. \citet{fan_generalised_2008} developed a conditional factorisation method for differentiable target densities to systematically construct proposals. \citet{gagnon_informed_2021} adapted locally-informed MCMC techniques from discrete space applications to enhance model space exploration when global jump proposals are unavailable.

Transdimensional population methods include population RJMCMC \citep{jasra_population-based_2007}, strategies that use samples across intermediate distributions \citep{gramacy_importance_2010}, AIS-assisted RJMCMC proposals \citep{karagiannis_annealed_2013}, and the SMC approaches reviewed by \citet{zhou_toward_2016}.
Stratified or interacting SMC methods address model-space degeneration, also known as probability mass teleportation, by allocating particles to restricted subspaces before moving to the full transdimensional space. \citet{jasra_interacting_2008}, for example, run parallel SMC samplers initially on different regions of the state space, expand those regions over the tempering sequence, and combine the samplers once they share a common space. This increases particle diversity, but requires a partition and expansion schedule, which may need to be chosen problem by problem.
Our approach differs in that it modifies the transdimensional tempering path so that the marginal model path itself is less prone to dropout.
There is also a growing literature on tempering path design.
Alternatives to the geometric path include moment-averaged and nonlinear paths \citep{grosse_annealing_2013,brekelmans_annealed_2020,syed_parallel_2021}.
\citet{tawn_weight-preserving_2020} develop a path that preserves modal weights when the modes are known or can be approximated.
This inspired the present work, but our focus is transdimensional inference and the preservation of model probability mass rather than known modal regions within a fixed-dimensional target. We discuss and extend their Gaussian-approximation approach to a tempered path between two Gaussian distributions in Example~\ref{ex:gaussian-mass-stabilisation}, based on an optimisation-based generalisation of the idea that extends to non-Gaussian quantities in Section~\ref{sec:optimised-and-tangent-mass-stabilised-tempering}.
Recent work also gives an optimisation-geometric interpretation of tempering: \citet{chopin_connection_2024, domingo-enrich2023an} show that geometric tempering may be viewed as entropic mirror descent for reverse KL in Fisher--Rao geometry, and use this perspective to justify adaptive tempering schedules.
This reinforces that path choice is a substantive part of the algorithm rather than a harmless implementation detail.

We make three contributions.
First, we show how geometric tempering can create unstable marginal model probabilities and probability mass teleportation in transdimensional Monte Carlo.
Second, we formulate an optimised KL-geometric mass-stabilised path whose relative model log-odds move at constant speed and connect it to separate weighted-KL optimisation problems for the model marginal and within-model conditionals.
Third, we construct a tangent mass-stabilised approximation using local model-mass information, establish its model-wise lower-bound property, characterise the relative-curvature error of its dense limit, give a fixed-schedule SMC consistency result, and examine online evidence recycling as a variance-reduction plug-in.

\section{Tempering between transdimensional distributions}
\label{sec:tempering-transdimensional}

In this section, we provide an overview of transdimensional inference and geometric tempering based algorithms. To fix notation, suppose we want to compute expectations with respect to a transdimensional distribution on support $\StateSpace$. For any given model $\Model\in\ModelSet$, a corresponding probability distribution is known up to proportionality, i.e. $\Target(\Param\mid\Model)=\ModelEvidence^{-1}\Untarget(\Param\mid\Model)$ where $\Untarget$ is the unnormalised conditional density and $\ModelEvidence$ is an intractable normalising constant
\begin{equation*}
    \ModelEvidence
    =
    \int_{\ParamSpace}
    \Untarget(\Param\mid\Model)\,\dd\Param.
\end{equation*}
In the Bayesian setting, given data $\Data$, likelihood $\Likelihood$, conditional prior $\Prior(\Param\mid\Model)$, 
we write
\begin{equation*}
    \Untarget(\Param\mid\Model)
    =
    \Likelihood\Prior(\Param\mid\Model),
    \qquad
    \ModelEvidence
    =
    \int_{\ParamSpace}
    \Likelihood\Prior(\Param\mid\Model)\,\dd\Param,
\end{equation*}
so that \(\ModelEvidence\) is the marginal likelihood for model \(\Model\).
In Bayesian transdimensional inference problems, we define a prior over model masses $\Prior(\Model)$. Thus we can write the joint target 
\begin{equation}
    \Target(\Model,\Param)
    =
    \frac{\Prior(\Model)\Untarget(\Param\mid\Model)}
    {\sum_{\AltModel\in\ModelSet}\Prior(\AltModel)\AltModelEvidence},
    \label{eq:joint-target}
\end{equation}
and our main interest is in the marginal model probabilities $\pi(m) \propto
   \Prior(\Model)\ModelEvidence$.

\textit{Geometric tempering:} Tempering approaches reach a target $\Target$ through a sequence of intermediate distributions. Let $\InitialTarget(\Model, \Param) = \InitialTarget(\Model)\, \InitialTarget(\Param \mid \Model)$
be a normalised reference distribution that is easily sampled. The geometric path from $\InitialTarget$ to the final target $\FinalTarget=\Target$ is\begin{equation}\label{eq:geometric-path}
 \TemperedTarget(\Model, \Param) \propto
  \InitialTarget(\Model, \Param)^{1-\Temperature}\,
  \bigl\{ \Prior(\Model)\, \Untarget(\Param \mid \Model) \bigr\}^{\Temperature}, \qquad \beta\in[0,1],
\end{equation}
using a schedule $0 = \Temperature_0 < \dots < \Temperature_T = 1$. Normalising \eqref{eq:geometric-path} gives the same form as \eqref{eq:joint-target},
\begin{equation}\label{eq:joint-geometric-path}
  \TemperedTarget(\Model, \Param)
  = \frac{\TemperedMarginalPrior(\Model)\, \TemperedUntarget(\Param \mid \Model)}
         {\sum_{\AltModel \in \ModelSet} \TemperedMarginalPrior(\AltModel)\, \AltTemperedEvidence},
\end{equation}
where  $\TemperedMarginalPrior(\Model) =\InitialTarget(\Model)^{1-\Temperature}\, \Prior(\Model)^{\Temperature},$
 is the tempered model weight,
\begin{equation}\label{eq:conditional-geometric-path}
  \TemperedUntarget(\Param \mid \Model)
  = \InitialTarget(\Param \mid \Model)^{1-\Temperature}\, \Untarget(\Param \mid \Model)^{\Temperature},
\end{equation}
is the unnormalised tempered
conditional density, and  $\TemperedEvidence = \int_{\ParamSpace} \TemperedUntarget(\Param \mid \Model)\, \dd\Param$ is the tempered evidence, with $\ModelEvidence(0) = 1$ and $\ModelEvidence(1) = \ModelEvidence$.
The marginal model probabilities for the tempered distribution are therefore 
\begin{equation}\label{eq:marginal-geometric-path}
\TemperedTarget(m)\propto \TemperedMarginalPrior(\Model)\TemperedEvidence.    
\end{equation}
Note that $\TemperedEvidence$ is not $\ModelEvidence^\beta$, and while the derivative of \(\log(\ModelEvidence^\Temperature)\) is constant in \(\Temperature\), the derivative of \(\log\TemperedEvidence\) need not be. When this temperature dependence does not cancel between models, geometric tempering on the joint space produces non-affine marginal log-odds.
Sections \ref{sec:motivating-example} and \ref{sec:Tempered-instability} examine the consequences. 

\textit{Likelihood annealing:} A common choice takes the initial distribution to be the joint prior:
$\InitialTarget(\Model,\Param) = \Prior(\Model)\Prior(\Param \mid \Model)$. Then $\TemperedMarginalPrior(\Model)= p(m)$ and the path takes the following form,
\begin{equation}
\TemperedTarget(\Model,\Param)
    =
    \frac{
    \Prior(\Model)
    \Prior(\Param\mid\Model)
    \Likelihood^{\Temperature}
    }
    {
    \sum_{\AltModel\in\ModelSet}\Prior(\AltModel)\AltTemperedEvidence
    }.
    \label{eq:likelihood-annealed-path}
\end{equation}
The likelihood annealing path for transdimensional problems has been considered in \citet{jasra_population-based_2007}. See also \citet{zhou_toward_2016, davies_bayesian_2023} for its use in an SMC setting.

A distinct SMC construction targets a sequence of posterior distributions defined on spaces of changing dimension, using deterministic transformations between successive targets \citep{everitt_sequential_2020}. This differs from the tempering paths considered here, which are defined on a common transdimensional state space.

\subsection{Motivating example}\label{sec:motivating-example}
\begin{figure}[t]
    \centering
    \includegraphics[width=\linewidth]{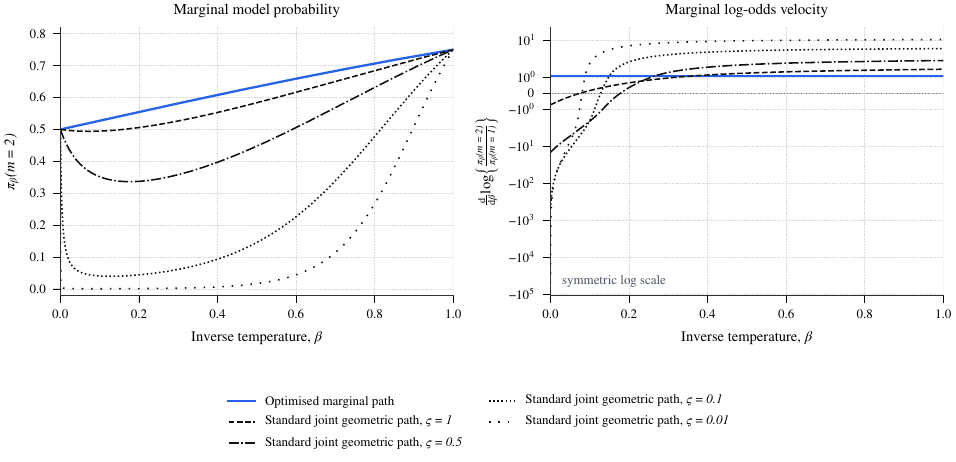}
    \caption{Two-model Gaussian motivating example. Left: intermediate probability of $\Model=2$. Right: the log-odds velocity for $\Model=2$ against $\AltModel=1$, shown on a symmetric-logarithmic scale that is linear between $-1$ and $1$. The blue optimised path (the same regardless of $\EgTargetScale$) has constant marginal log-odds velocity, whereas the standard joint geometric paths vary with $\Temperature$ and, for the smaller values of $\EgTargetScale$, change sign as model probability drops and recovers.}
    \label{fig:gaussian2modelexample}
\end{figure}

We introduce a simple motivating example that demonstrates how geometric tempering can degrade model marginal probabilities in intermediate distributions along the geometric path. Consider tempering between the following transdimensional Gaussian distributions,
\begin{equation}
    \Target_0(\Model,\Param)=\begin{cases}
        \sfrac{1}{2}\;\Normal(\ParamForModel{1};0,2^2), & \Model=1,\\
        \sfrac{1}{2}\;\Normal(\ParamForModel{2};\boldsymbol{0},2^2\IdentityMatrix), & \Model=2,
    \end{cases}
    \qquad
    \Target_1(\Model,\Param)=\begin{cases}
        \sfrac{1}{4}\;\Normal(\ParamForModel{1};0,1), & \Model=1,\\
        \sfrac{3}{4}\;\Normal(\ParamForModel{2};\boldsymbol{1},\EgTargetScale^2\IdentityMatrix), & \Model=2,
    \end{cases}
\end{equation}
where $\EgTargetScale$ is a scaling parameter that is chosen to deflate the variance for the conditional target Normal distribution in model $\Model=2$. We explore the effect of changing this scaling for four choices $\EgTargetScale\in\{1,0.5,0.1,0.01\}$. Despite using an almost ideal importance distribution, Figure~\ref{fig:gaussian2modelexample} shows the magnitude of $\EgTargetScale$ drastically affects the intermediate model probabilities $\TemperedTarget(\Model)$ over the temperature sequence and compares them with the model probabilities given by our optimised marginal path (see Example \ref{ex:gaussian-mass-stabilisation} for details on the computation of $\TemperedTarget(\Model)$). In particular, for the target distribution where $\EgTargetScale=0.01$, we have $\TemperedTarget(\Model=2)\approx 6.7\times 10^{-4}$ when $\Temperature=0.0738$, meaning that for a population-based sampler with $\NumParticles=10^4$ particles, one would expect less than seven particles representing $\TemperedTarget(\Param\mid\Model=2)$ at this temperature. 

To help characterise this behaviour we track the log-odds of model \(\Model=2\) against model \(\Model=1\), and its derivative \(\frac{\mathrm{d}}{\mathrm{d}\Temperature}\log\left \{\frac{\TemperedTarget(\Model=2)}{\TemperedTarget(\Model=1)}\right\}\), which we call the marginal log-odds velocity. Intuitively, the velocity measures how quickly probability mass is shifting between the two models as the temperature increases. The corresponding marginal log-odds velocity changes sign over the path, resulting in the odds of $\Model=2$ first decreasing and subsequently recovering to their target value.  

\subsection{Tempered marginal instability}\label{sec:Tempered-instability}
In this section, we seek to quantify the tempered marginal model instability in \ref{sec:motivating-example}. Let $\{\GenericPath_\Temperature(\Model)\}_{\Temperature\in[0,1]}$ be any path of model marginals from $\GenericPath_0(\Model)=\InitialTarget(\Model)$ to $
\GenericPath_1(\Model)=\FinalTarget(\Model).$ 
For any pair $\Model, \AltModel\in\ModelSet$ whose marginal probabilities are positive throughout the path, their marginal log-odds and marginal log-odds velocity are
\[
    \GenericLogOdds(\Temperature)
    :=
    \log\frac{\GenericPath_\Temperature(\Model)}{\GenericPath_\Temperature(\AltModel)}, \qquad v_{m,m'}^q(\beta) := \frac{\dd}{\dd\Temperature}\GenericLogOdds(\Temperature),
\]
where the derivative exists.
Large positive or negative values of $v_{m,m'}^q$ correspond to rapid changes in their relative probabilities. 
The endpoints $
\GenericLogOdds(0)=\log\{\InitialTarget(\Model)/\InitialTarget(\AltModel)\}$ and $\GenericLogOdds(1)=\log\{\FinalTarget(\Model)/\FinalTarget(\AltModel)\}$ are fixed and don't depend on the path $q$. Consequently, every path achieves the same total log-odds displacement 
$$\GenericLogOdds(1) - \GenericLogOdds(0) =\Delta \ell_{m,m'},$$
but may distribute that displacement differently over \(\Temperature\in[0,1]\). We measure this variation using the integrated squared velocity. The following result
applies Lemma 1 of \cite{gelman_simulating_1998} to the marginal odds.
\begin{lemma}[Marginal log-odds bound]
    \label{lem:log-odds-energy-bound}
    Suppose that \(\GenericLogOdds(\Temperature)\) is absolutely continuous on the tempering interval and that its derivative is square-integrable, then
    \begin{equation}
        \int_0^1
        \left[v_{m,m'}^q(\Temperature)
        \right]^2
        \dd\Temperature 
        \geq
        (\Delta \ell_{m,m'})^2.
        \label{eq:log-odds-energy-bound}
    \end{equation}
Equality holds if and only if $v_{m,m'}^q = \Delta \ell_{m,m'}$ for almost every temperature.
\end{lemma}
The proof is given in Appendix~\ref{app:cauchyschwarzequality}.
Following from Lemma~\ref{lem:log-odds-energy-bound}, if $v_{m,m'}^q(\Temperature) = \Delta \ell_{m,m'}$ for almost every $\Temperature\in[0,1]$, then by absolute continuity 
\[ \GenericLogOdds(\Temperature)-\GenericLogOdds(0)=
      \int_0^\Temperature v_{\Model,\AltModel}^{\GenericPath}(s)\,\dd s=\Temperature\,\Delta\ell_{\Model,\AltModel}, 
      \qquad\text{for every }\,\Temperature\in[0,1].
\]
Hence, the minimum bound is attained for every pair of models when 
\begin{equation}
    \OptimisedLogOdds(\Temperature) = (1-\Temperature)\GenericLogOdds(0) + \Temperature\GenericLogOdds(1), \qquad \text{for all }\Model,\AltModel\in \ModelSet.\label{eq:opt-log-odds}
\end{equation}
Correspondingly, geometric tempering on the marginal model space,
\begin{equation}
\label{eq:ideal-marginal-path}
\IdealMarginalTarget(\Model)
\propto \InitialTarget(m)^{1-\Temperature}\FinalTarget(m)^\Temperature, 
\end{equation}
will yield this bound and is explored further in Section~\ref{sec:optimised-and-tangent-mass-stabilised-tempering}.
In contrast, geometric tempering (and hence likelihood tempering) have marginal log-odds 
\begin{equation}
    \GeometricLogOdds(\Temperature)
    :=\log\frac{\TemperedMarginalPrior(\Model)\TemperedEvidence}{\TemperedMarginalPrior(\AltModel)\AltTemperedEvidence}.
    \label{eq:marginal-log-odds}
\end{equation}
For a given model pair $\Model,\AltModel$ in \eqref{eq:marginal-log-odds}, the path follows the minimum marginal log-odds bound exactly when $\log\{\TemperedEvidence/\AltTemperedEvidence\}$ is linear in $\Temperature$. By Lemma \ref{lem:log-odds-energy-bound}, any curvature in this ratio of tempered evidences will add excess squared log-odds velocity. This curvature can result in a model probability potentially decreasing too much before recovering. A sufficiently deep decrease can cause a finite-particle sampler such as SMC to ``lose'' an ultimately important model before the final temperature is reached.

This behaviour can be seen clearly in the motivating example of Section~\ref{sec:motivating-example}. The right panel of Figure~\ref{fig:gaussian2modelexample} shows that the optimised path has constant marginal log-odds velocity, whereas the standard joint geometric paths distribute the endpoint displacement unevenly and the marginal log-odds velocity can change sign. In the case where $\EgTargetScale=0.01$, this causes the model probability to fall to near zero very early in the $\Temperature$ sequence before recovering. 
\section{Optimised and tangent mass-stabilised tempering}
\label{sec:optimised-and-tangent-mass-stabilised-tempering}

Our aim in this section is to identify the optimal path for the transdimensional distribution defined in~\eqref{eq:joint-target}.
The previous section identifies the pairwise log-odds paths that attain the energy bound. The corresponding path of model probabilities in \eqref{eq:ideal-marginal-path} is the geometric interpolation of the endpoint model marginals.
We now formalise this idea by connecting with the literature which identifies geometric tempering as a sequence of distributions minimising the Kullback--Leibler (KL) divergence \citep{chopin_connection_2024, grosse_annealing_2013, domingo-enrich2023an}.
Interestingly, despite a wide interest in tempering in sampling methods and transdimensional sampling, the clear deficit of geometric annealing for this issue appears understudied in the literature. While there are many notions of optimal tempering \citep{syed_optimised_2025,syed_parallel_2021,grosse_annealing_2013, crucinio2026properties, Chehab2024, goshtasbpour2023adaptive} for this work we refer to the solution to the following coupled optimisation problem as the optimal tempering sequence. 
\begin{definition}[Optimised KL-geometric mass stabilisation]
\label{def:optimised-kl-geometric-mass-stabilisation}
Let \(\InitialTarget\) and \(\FinalTarget\) be distributions on \(\StateSpace\).
For \(\Temperature\in[0,1]\), the optimised mass-stabilised path is obtained by applying the weighted-KL geometric interpolation separately to the model marginal and the within-model conditionals:
\begin{alignat*}{3}
	\textbf{Marginal:}&&\quad
    \IdealMarginalTarget(\Model)
	&\in
    \argmin_{\ModelMeasure\in\ProbMeasures(\ModelSet)}
    \left\{
    (1-\Temperature)\KL(\ModelMeasure\Vert\InitialTarget(\Model))
    +
    \Temperature\KL(\ModelMeasure\Vert\FinalTarget(\Model))
    \right\},
    \\
	\textbf{Conditional:}&&\quad
    \IdealMarginalTarget(\cdot\mid\Model)
	&\in
    \argmin_{\ConditionalMeasure\in\ProbMeasures(\ParamSpace)}
    \left\{
    (1-\Temperature)\KL(\ConditionalMeasure\Vert\InitialTarget(\cdot\mid\Model))
    +
    \Temperature\KL(\ConditionalMeasure\Vert\FinalTarget(\cdot\mid\Model))
    \right\}.
\end{alignat*}
\end{definition}
Each optimisation subproblem follows the same form and is optimally solved by the geometrically annealed sequence \citep{grosse_annealing_2013}. Moreover, each subproblem can be solved independently 
\begin{align}
    \IdealMarginalTarget(\Model)
    &=
    \frac{\InitialTarget(\Model)^{1-\Temperature}
    \{p(m)Z_m(1)\}^{\Temperature}}{\sum_{\AltModel\in\ModelSet} \InitialTarget(\AltModel)^{1-\Temperature}
    \{p(\AltModel)Z_{\AltModel}(1)\}^{\Temperature}}
    \label{eq:ideal-marginal-geometric-form}\\
    \IdealMarginalTarget(\Param\mid\Model)&=\TemperedEvidence^{-1}\TemperedUntarget(\Param\mid\Model). \label{eq:ideal-geometric-form}
\end{align}
The marginal \eqref{eq:ideal-marginal-geometric-form} is exactly geometric tempering on the marginal model space \eqref{eq:ideal-marginal-path} so the bound from Lemma \ref{lem:log-odds-energy-bound} is attained for every pair of models. The conditionals \eqref{eq:ideal-geometric-form} match the usual geometric path. Multiplying \eqref{eq:ideal-marginal-geometric-form} and \eqref{eq:ideal-geometric-form} gives the optimal joint distribution
\begin{equation}
	\IdealMarginalTarget(\Model,\Param)
    =\frac{\ModelEvidence(1)^{\Temperature}\TemperedEvidence^{-1}
    \TemperedMarginalPrior(\Model)
    \TemperedUntarget(\Param\mid\Model)}
    {\sum_{\AltModel\in\ModelSet}\TemperedMarginalPrior(\AltModel)\AltModelEvidence(1)^{\Temperature}}.
    \label{eq:ideal-marginal-path-density}
\end{equation}
Comparing \eqref{eq:ideal-marginal-path-density} to the geometric path \eqref{eq:geometric-path} the two paths differ by a simple reweighting $\IdealMarginalTarget(\Model,\Param) \propto \TemperedTarget(\Model, \Param)\ModelEvidence(1)^{\Temperature}/\ModelEvidence(\Temperature)$, so that the tempered evidence $\ModelEvidence(\Temperature)$ is replaced by $\ModelEvidence(1)^\Temperature$.
Unfortunately, using this sequence would require knowledge of the normalising constants $\ModelEvidence(1)$ for each model $\Model\in\ModelSet$ which are unknown in realistic applications.
We instead consider a generalisation of \eqref{eq:ideal-marginal-path-density},
\begin{equation}
    \StabilisedTarget(\Model,\Param)
    =
    \frac{
    \StabWeight(\Temperature)
    \TemperedMarginalPrior(\Model)
    \TemperedUntarget(\Param\mid\Model)
    }
    {
    \sum_{\AltModel\in\ModelSet}
    \AltStabWeight(\Temperature)
    \TemperedMarginalPrior(\AltModel)
    \AltTemperedEvidence
    },
    \label{eq:stabilised-target}
\end{equation}
where $\StabWeight(\Temperature)$ denote model-specific stabilising weights to modify the marginal model path while preserving the within-model geometric conditionals. Choosing \(\StabWeight(\Temperature)=\TemperedEvidence^{-1}\ModelEvidence(1)^{\Temperature}\) recovers the optimised mass-stabilised path in \eqref{eq:ideal-marginal-path-density} while \(\StabWeight(\Temperature)=1\) recovers standard tempering.

\begin{example}[Gaussian endpoint conditionals]
\label{ex:gaussian-mass-stabilisation}
Suppose that, for every \(\Model\in\ModelSet\), the initial and final
conditional distributions are known Gaussians, $\InitialTarget(\Param\given\Model)
    =\Normal(\ReferenceMean,\ReferenceCovariance),$ and $
    \FinalTarget(\Param\given\Model)
    =
    \Normal(\TargetMean,\TargetCovariance)$. 
The final endpoint conditional is also normalised in this example, so 
\(\ModelEvidenceAt{\Model}{0}=\ModelEvidenceAt{\Model}{1}=1\).
The tempered evidence is the Gaussian overlap
\[
    \ModelEvidenceAt{\Model}{\Temperature}
    =
    \left[
        \frac{
            |\TargetCovariance|^{1-\Temperature}
            |\ReferenceCovariance|^{\Temperature}
        }{
            |\TemperedCovariance|
        }
    \right]^{1/2}
    \exp\!\left\{
        -\frac{\Temperature(1-\Temperature)}{2}
        \MeanDifference^\top
        \TemperedCovariance^{-1}
        \MeanDifference
    \right\}.
\]
where $\MeanDifference = \TargetMean-\ReferenceMean,$ and $\TemperedCovariance =(1-\Temperature)\TargetCovariance +\Temperature\ReferenceCovariance$. The optimised stabilising weight is available exactly $\StabWeight(\Temperature) =\ModelEvidenceAt{\Model}{\Temperature}^{-1}$. Thus the model marginal follows the optimised geometric interpolation exactly.  If the endpoint model masses agree, they are preserved at every temperature, recovering the Gaussian weight-preserving construction of \citet{tawn_weight-preserving_2020}.  The present formulation also permits different endpoint model masses.
\end{example}

The Gaussian calculation is exact because the endpoint conditionals and their parameters are known, making the intermediate overlap available in closed form. Outside of this case, neither $\TemperedEvidence$ nor $\ModelEvidence(1)$ is generally available in closed form. In sequential Monte Carlo sampler algorithms, Monte Carlo estimates of evidence ratios 
$\widehat{\TemperedEvidence}$
are targeted (under the convention in Section \ref{sec:tempering-transdimensional}), 
motivating the below sequential construction which replaces \(\ModelEvidence(1)\) by a local tangent/secant extrapolation from a locally available evidence ratio estimate.

\begin{definition}[Tangent mass-stabilised path]
\label{def:tangent-mass-stabilised}
For \(0\leq\PrevTemperature<\Temperature\leq\NextTemperature\leq1\), let $\log\underrightarrow{{\ModelEvidence^{(\PrevTemperature,\NextTemperature)}}}(1)$ be the secant extrapolation of $\log \ModelEvidence$ through $\PrevTemperature$ and $\NextTemperature$ to $\Temperature = 1$
\begin{equation}
\log{\underrightarrow{\ModelEvidence^{(\PrevTemperature,\NextTemperature)}}}(1) = \log \ModelEvidenceAt{m}{l} + (1-l)\frac{\log \ModelEvidenceAt{m}{u} - \log \ModelEvidenceAt{m}{l}}{u-l}
    \label{eq:log-evidence-extrap}
\end{equation}
and define the stabilising weight 
\begin{equation}
    \StabWeightInterval(\Temperature)
    =
    \TemperedEvidence^{-1}\underrightarrow{\ModelEvidence^{(\PrevTemperature,\NextTemperature)}}(1)^{\Temperature}.
    \label{eq:stabilising-weight}
\end{equation}
For a temperature sequence \(\TemperatureSeq\), the tangent mass-stabilised path is the family in \eqref{eq:stabilised-target} evaluated at \(\Temperature=\CurrentTemperature\), using local anchors \(\SecantLowerAt,\SecantUpperAt\) satisfying
\(
    \PreviousTemperature
    \leq
    \SecantLowerAt
    <
    \CurrentTemperature
    \leq
    \SecantUpperAt
    \leq
    1.
\)
The default local choice is \(\SecantLowerAt=\PreviousTemperature\) and \(\SecantUpperAt=\CurrentTemperature\) for which
\begin{align*}
    \mathcal{W}^{(\SecantLowerAt, \SecantUpperAt)}(\CurrentTemperature)
    =
    \ModelEvidence(\CurrentTemperature)^{\frac{\PreviousTemperature(1-\CurrentTemperature)}{\CurrentTemperature-\PreviousTemperature}} \ModelEvidence(\PreviousTemperature)^{-\frac{\CurrentTemperature(1-\CurrentTemperature)}{\CurrentTemperature-\PreviousTemperature}},
\end{align*} but the definition itself is not restricted to this choice.
\end{definition}

\begin{remark}[Endpoint checks]\label{rem:endpoint-checks}
Since \(\ModelEvidence(0)=1\), setting \(\PrevTemperature=0\) and \(\NextTemperature=\Temperature\) in \eqref{eq:stabilising-weight} gives \(\StabWeightInterval(\Temperature)=1\), so the standard joint geometric path is recovered.
Setting \(\NextTemperature=1\) gives \(\StabWeightInterval(\Temperature)=\TemperedEvidence^{-1}\ModelEvidence(1)^{\Temperature}\), so the optimised mass-stabilised path in \eqref{eq:ideal-marginal-path-density} is recovered.
\end{remark}

The following results shows that the tangent mass-stabilising weights in Definition \ref{def:tangent-mass-stabilised} provide a lower bound to the optimal weights $\StabWeight$ (see Appendix \ref{app:proofs} for a proof).

\begin{proposition}[Lower bound on the optimised stabilising weight]
\label{prop:stabilising-weight-lower-bound}
For \(0\leq\PrevTemperature<\Temperature\leq\NextTemperature\leq1\),
\begin{equation}
    \StabWeightInterval(\Temperature)
    \leq
    \TemperedEvidence^{-1}\ModelEvidence(1)^{\Temperature}.
    \label{eq:stabilising-weight-lower-bound}
\end{equation}
\end{proposition}
The tangent path therefore re-weights the geometric path 
but each model-wise tangent weight is bounded above by its optimised weight.

We consider a specific limiting case for the error in the marginal log-odds of the proposed weight-stabilised path. Marginalising \eqref{eq:stabilised-target} with the weights in \eqref{eq:stabilising-weight} cancels the tempered evidence for each model. Expanding \(\TemperedMarginalPrior\) then gives
\[  
    \log
    \frac{\StabilisedTarget(\Model)}{\StabilisedTarget(\AltModel)}
    =
    (1-\Temperature)\GeometricLogOdds(0)
    +   
    \Temperature\log
    \frac{
        \Prior(\Model) 
        \underrightarrow{\ModelEvidence^{(\PrevTemperature,\NextTemperature)}}(1)
    }{
        \Prior(\AltModel)
        \underrightarrow{\AltModelEvidence^{(\PrevTemperature,\NextTemperature)}}(1)
    }.
\]  
This has the same form as \eqref{eq:opt-log-odds}, with the final model
evidences replaced by their secant predictions.
    
To analyse the dense limit, consider \(\PrevTemperature,\NextTemperature\to\Temperature\) for \(0<\Temperature<1\). The secant extrapolation of the log evidence in \eqref{eq:log-evidence-extrap} becomes the tangent extrapolation
\[
    \log\ModelEvidenceAt{\Model}{\Temperature} 
    +
    (1-\Temperature)
    \frac{\dd}{\dd\Temperature}
    \log\ModelEvidenceAt{\Model}{\Temperature},
\]  
and likewise for \(\AltModel\). The log ratio of the tempered model weights is affine in \(\Temperature\), so its tangent extrapolation to temperature one gives the exact log prior odds. Combining this with the difference of the two log-evidence extrapolations gives the tangent extrapolation of the geometric log-odds. Writing \(\TangentLogOdds(\Temperature)\) for the marginal log-odds of the dense-anchor limit, we obtain
\begin{equation}
      \TangentLogOdds(\Temperature)
      =
      (1-\Temperature)\GeometricLogOdds(0)
      +
      \Temperature
      \bigg[
          \GeometricLogOdds(\Temperature)
          +
          (1-\Temperature)
          \frac{\dd}{\dd\Temperature}
          \GeometricLogOdds(\Temperature)
      \bigg].
  \label{eq:dense-stabilised-log-odds}
\end{equation}
The bracket in the second term approximates the endpoint \(\GeometricLogOdds(1)\) using the tangent at the current temperature. Thus the initial log-odds in \eqref{eq:opt-log-odds} are unchanged, and only the final log-odds are replaced by their tangent prediction.
The following Proposition, whose proof is given in Appendix \ref{app:proofs}, quantifies the resulting excess integrated squared marginal log-odds velocity.

\begin{proposition}[Dense-regime marginal log-odds]
\label{prop:dense-regime-log-odds}
Assume that $\GeometricLogOdds$ is twice continuously differentiable on \([0,1]\).
Then
\begin{equation}
    \int_{0}^{1}
    \left(
    \frac{\dd}{\dd\Temperature}
    \TangentLogOdds(\Temperature)
    \right)^2
    \dd\Temperature
    =
    (\Delta \ell_{m,m'})^2
    +
    \underbrace{\int_{0}^{1}
    \Temperature^2(1-\Temperature)^2
    \left(
    \frac{\dd^2}{\dd\Temperature^2}
    \GeometricLogOdds(\Temperature)
    \right)^2
    \dd\Temperature}_{\text{''curvature penalty''}}. 
    \label{eq:dense-stabilised-integrated-rate}
\end{equation}
\end{proposition}

The first term on the right-hand side of \eqref{eq:dense-stabilised-integrated-rate} is the minimum integrated squared log-odds velocity identified in Lemma~\ref{lem:log-odds-energy-bound} and attained by the optimised marginal path. The second, non-negative term is the excess integrated squared velocity of the dense tangent path. It depends on the curvature of the standard geometric marginal log-odds path and vanishes when $\frac{\dd^2}{\dd\Temperature^2} \GeometricLogOdds(\Temperature) = 0$.
The factor $\Temperature^2(1-\Temperature)^2$ suppresses the contribution of geometric-path curvature to the integrated penalty near the endpoints.

Even in the dense regime, local tangent information need not accurately determine the endpoint model-odds direction because each model log evidence is convex but their difference need not be convex.
This structural discrepancy remains even if the local evidences and their derivatives are evaluated without Monte Carlo error. In practice, as the next example shows, the correction can still be substantial.

\begin{example}[Sparse normal means illustration of dense-limit tangent mass-stabilisation]
\label{ex:sparse-normal-means}

\begin{figure}[t]
    \centering
    \includegraphics[width=\textwidth]{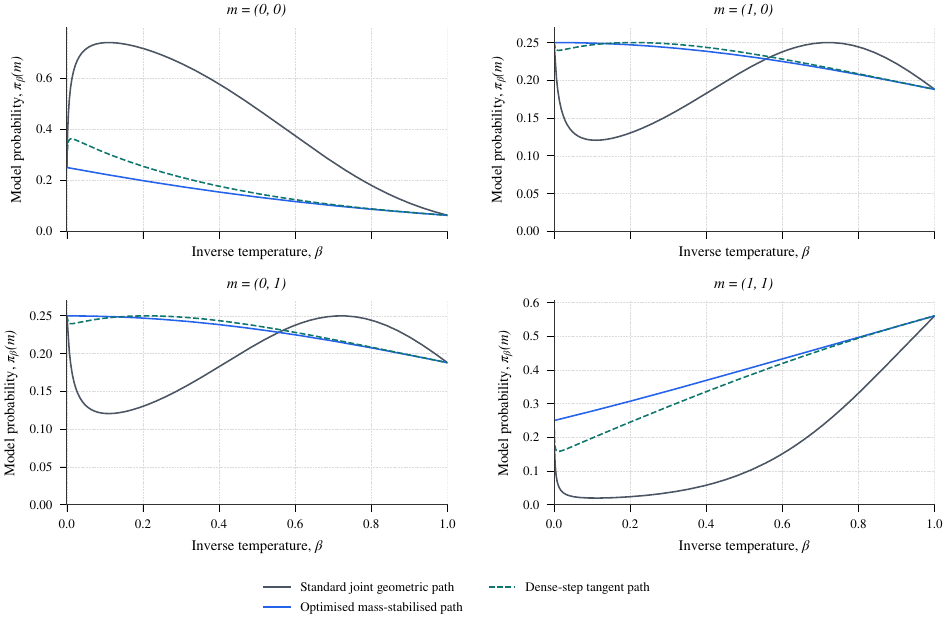}
    \caption{Exact marginal model-probability paths for the sparse normal means example with \(\Data=(3,3)\), \(\SNMZeroProb=1/2\), and \(\SNMSlabSd=30\). The standard joint geometric path exhibits severe full-model dropout; the optimised mass-stabilised path avoids dropout; and the dense-step tangent limit substantially reduces dropout while preserving the target endpoint.}
    \label{fig:sparse-normal-means-paths}
\end{figure}
The sparse normal means model provides a small example where every marginal model probability is available in closed form.
Assume data \(\Data=(\DataEntry)_{i=1}^{\DataDim}\in\mathbb{R}^\DataDim\) 
is conditionally
  independent given the parameter
      $\DataEntry\mid\MeanEntry\sim\Normal(\MeanEntry,1)$.
  It is assumed that the mean vector $\MeanVector=(\MeanEntry)_{i=1}^\DataDim$ is sparse, 
and that there is interest in determining which sparse solutions are supported by the posterior. This corresponds to identifying the number of non-zero means. The sparse normal means problem has been extensively studied in the Bayesian literature \citep{castillo_needles_2012,vanderpas_conditions_2016,erven_fast_2021}. Related Bayesian sparse estimation and shrinkage methods have applications in wavelet-based signal de-noising \citep{chipman_adaptive_1997,johnstone_empirical_2005} and the detection of differential gene expression \citep{newton_differential_2001,kendziorski_parametric_2003}.

In this setting, the model indicator is
  \(\SNMModel\in\{0,1\}^{\DataDim}\).
  A coordinate is inactive when \(\SNMModelEntry=0\), in which case
  \(\MeanEntry\) is fixed at zero, and active when \(\SNMModelEntry=1\), in
  which case \(\MeanEntry\) is assigned a Gaussian slab:
  \begin{equation*}
      \MeanEntry\mid\SNMModelEntry
      \sim
      \begin{cases}
          \DiracZero, & \SNMModelEntry=0,\\
          \Normal(0,\SNMSlabSd^2), & \SNMModelEntry=1.
      \end{cases}
  \end{equation*}
  The likelihood is
  \begin{equation*}
      \Likelihood
      =
      \prod_{\CoordinateIndex=1}^{\DataDim}
      \Normal(\DataEntry\mid\MeanEntry,1),
  \end{equation*}
where \(\MeanEntry=0\) whenever \(\SNMModelEntry=0\).
  The indicators are independent with prior $\SNMModelEntry
  \overset{\mathrm{ind}}{\sim}
  \mathrm{Bernoulli}(\SNMZeroProb)$.

For likelihood annealing \eqref{eq:likelihood-annealed-path}, the tempered evidence for model $m$ is
  \begin{equation*}
      \ModelEvidenceAt{\SNMModel}{\Temperature}
      =
      \int_{\ParamSpace}
      \Likelihood^{\Temperature}
      \Prior(\Param\mid\SNMModel)
      \,\dd\Param.
  \end{equation*}
  Independence across coordinates gives the closed-form tempered evidence
  \begin{equation*}
      \ModelEvidenceAt{\SNMModel}{\Temperature}
      =
      (2\pi)^{-\Temperature\DataDim/2}
      \left(1+\Temperature\SNMSlabSd^2\right)^{
          -\frac{1}{2}
          \sum_{\CoordinateIndex=1}^{\DataDim}\SNMModelEntry
      }
      \exp\left\{
          -\frac{\Temperature}{2}
          \sum_{\CoordinateIndex=1}^{\DataDim}
          \DataEntry^2
          \left(
              1-\SNMModelEntry
              +
              \frac{\SNMModelEntry}
              {1+\Temperature\SNMSlabSd^2}
          \right)
      \right\}.
  \end{equation*}

For the illustrative setting \(\Data=(3,3)\), \(\SNMZeroProb=1/2\), and \(\SNMSlabSd=30\), the posterior favours the full model \(\SNMFullModel=(1,1)\).
However, under the standard joint geometric path, the marginal probability of \(\SNMFullModel\) drops close to zero for a substantial portion of the path before increasing at the final target.
Figure~\ref{fig:sparse-normal-means-paths} compares the standard joint path, the optimised mass-stabilised path, and the dense-step tangent limit.

\end{example}

\section{Sequential Monte Carlo approximation}

We now describe a sequential Monte Carlo (SMC; \citet{del_moral_sequential_2006}) sampler that approximates the weight stabilised tempering sequence $\{\pi_{\beta_t}^{\mathcal{W}}\}_{t=0}^T$ with stabilising weights are given in Definition~\ref{def:tangent-mass-stabilised}.

\subsection{The idealised algorithm}

We start by considering the idealised algorithm, obtained when the stabilising weights~\eqref{eq:stabilising-weight} can be computed analytically. While this is only possible in a limited number of models (e.g. the sparse normal means model in Example~\ref{ex:sparse-normal-means}), the idealised algorithm is a useful step towards developing our practical algorithm in the next section.

Let \(\TemperatureSeq\) be a fixed deterministic sequence satisfying \(0=\Temperature_0<\cdots<\Temperature_{\NumTemps}=1\) and \(\{\SecantLowerAt,\SecantUpperAt\}_{t=0}^T\) be a local-anchor sequence satisfying \(
    \PreviousTemperature
    \leq
    \SecantLowerAt
    <
    \CurrentTemperature
    \leq
    \SecantUpperAt
    \leq
    1.
\).
The algorithm proceeds by propagating a population of $N$ particles $\{\mathbf{x}_t^{(i)}\}_{i=1}^N$ where $\mathbf{x}_t^{(i)} = (m_t^{(i)}, \theta_{m, t}^{(i)} )$ through the sequence of distributions $\{\pi_{\beta_t}^{\mathcal{W}}\}_{t=0}^T$.
At each time step $t$, the algorithm performs three operations: an \textit{importance weighting} step in which the particles at time $t-1$, $\{\mathbf{x}_{t-1}^{(i)}\}_{i=1}^N$,  approximating $\pi^\mathcal{W}_{\beta_{t-1}}$ are assigned weights 
\begin{equation}
    \WeightFunction\ParticleState
    \propto 
    \frac{
    \pi^\mathcal{W}_{\beta_{t}}\ParticleState
    }
    {
    \pi^\mathcal{W}_{\beta_{t-1}}\ParticleState
    }     =
    \frac{
    \StabWeightIntervalFor{\Model}{\CurrentTemperature}{\SecantLowerAt}{\SecantUpperAt}
    }
    {
    \StabWeightIntervalFor{\Model}{\PreviousTemperature}{\PreviousSecantLowerAt}{\PreviousSecantUpperAt}
    }
    \frac
        {\TemperedMarginalPriorAt{\CurrentTemperature}(\Model)}
        {\TemperedMarginalPriorAt{\PreviousTemperature}(\Model)}
    \frac{
    \UntargetAt{\Temperature_{\TempIndex}}(\Param\mid\Model)
    }
    {
    \UntargetAt{\Temperature_{\TempIndex-1}}(\Param\mid\Model)
    }.
    \label{eq:stabilised-incremental-potential}
\end{equation}
The resulting weighted particle set $\{\mathbf{x}_{t-1}^{(i)}, \NormalisedWeight\}_{i=1}^N$ provides an approximation to $\pi^\mathcal{W}_{\beta_{t}}$. After weighting the particles are \textit{resampled}. A resampling scheme is a selection mechanism which given a set of weighted samples $\{\mathbf{x}_{t-1}^{(i)}, \NormalisedWeight\}_{i=1}^N$  outputs a sequence of equally weighted samples $\lbrace \ResampledParticleAt\rbrace_{i=1}^N$ in which $\ResampledParticleAt = \mathbf{x}_{t-1}^{(j)}$ with probability $\overline{W}_t^{(j)}$.
Finally, $R$ steps of a Markov kernel $M_t$ leaving $\pi^\mathcal{W}_{\beta_{t}}$ invariant are applied to each $\ResampledParticleAt$ to obtain the \textit{mutated} particle ensemble at time $t$, \(\{\ParticleAt\}_{\ParticleIndex=1}^{\NumParticles}\).
The resulting procedure is summarised in Algorithm~\ref{alg:optimised-ms-smc}.

\begin{algorithm}[H]
\small
\caption{Idealised tangent mass-stabilised SMC}
\label{alg:optimised-ms-smc}
\DontPrintSemicolon
\KwIn{Initial distribution \(\InitialTarget\), temperature sequence \(\TemperatureSeq\) and local-anchor \(\{\SecantLowerAt,\SecantUpperAt\}_{t=0}^T\) sequence,  exact stabilising weights \(\{\StabWeightIntervalFor{\Model}{\Temperature_{\TempIndex}}{\SecantLowerAt}{\SecantUpperAt}:\Model\in\ModelSet,0\leq\TempIndex\leq\NumTemps\}\), number of particles \(\NumParticles\), number of MCMC steps \(\NumMutations\).}
\KwOut{Equally weighted particles \(\{\FinalParticleAt\}_{\ParticleIndex=1}^{\NumParticles}\).}
\For{\(\ParticleIndex=1,\ldots,\NumParticles\)}{
    Sample \(\InitialParticleAt\sim\InitialTarget\) and set \(\InitialParticleWeight=1/\NumParticles\).\;
}
\For{\(\TempIndex=1,\ldots,\NumTemps\)}{
    \For{\(\ParticleIndex=1,\ldots,\NumParticles\)}{
        Compute \(\ParticleWeight\gets\WeightFunction(\PreviousParticleAt)\) using \eqref{eq:stabilised-incremental-potential}.\;
    }
    Normalise \(\{\ParticleWeight\}_{\ParticleIndex=1}^{\NumParticles}\) to obtain \(\{\NormalisedWeight\}_{\ParticleIndex=1}^{\NumParticles}\).\;
    \For{\(\ParticleIndex=1,\ldots,\NumParticles\)}{
        (Re)sample \(\ResampledParticleAt\) from \(\{\PreviousParticleAt\}_{\ParticleIndex=1}^{\NumParticles}\) with probabilities \(\{\NormalisedWeight\}_{\ParticleIndex=1}^{\NumParticles}\).\;
        Set \(\ParticleAt\gets\ResampledParticleAt\).\;
        \For{\(\MutationIndex=1,\ldots,\NumMutations\)}{
            Sample \(\ParticleAt\sim\MarkovKernel(\ParticleAt,\cdot)\).\;
        }
    }
}
\end{algorithm}

\subsection{A practical algorithm}

Algorithm~\ref{alg:optimised-ms-smc} is a classical SMC sampler, but requires knowledge of the exact stabilising weights $\StabWeightInterval(\Temperature)$ for each temperature $\beta$.
In most cases, the exact stabilising weights are not available because the model evidences $Z_m(\beta)$ are not available. We propose a practical SMC sampler which approximates the stabilising weights using the particle system.

First, we observe that for any required temperature \(a\in\{\SecantLowerAt,\CurrentTemperature,\SecantUpperAt\}\) with \(a\geq\PreviousTemperature\), the within-model evidence ratio is
\begin{equation}
    \frac{\ModelEvidenceAt{\Model}{a}}
    {\ModelEvidenceAt{\Model}{\PreviousTemperature}}
    = \frac{\int_{\ParamSpace}
    \UntargetAt{a}(\Param\mid\Model)
    d\Param}{\int_{\ParamSpace}
    \UntargetAt{\PreviousTemperature}(\Param\mid\Model)
    d\Param} = 
    \int_{\ParamSpace}
    \frac{
    \UntargetAt{a}(\Param\mid\Model)
    }
    {
    \UntargetAt{\PreviousTemperature}(\Param\mid\Model)
    }
    \PreviousStabilisedTargetAt(\Param\mid\Model)\dd \Param
    \label{eq:evidence-ratio-conditional-expectation}
\end{equation}
where $\PreviousStabilisedTargetAt(\Param\mid\Model)=\PreviousStabilisedTargetAt(\Model, \Param)/\PreviousStabilisedTargetAt(\Model)$. Let us denote by $\Indicator_{A}$ the indicator function of set $A$.
Then~\eqref{eq:evidence-ratio-conditional-expectation} can be written as an expectation under the previous joint stabilised target,
\begin{equation}
    \frac{\ModelEvidenceAt{\Model}{a}}
    {\ModelEvidenceAt{\Model}{\PreviousTemperature}}
    =
    \frac{
    \int_{\StateSpace}
    \Indicator_{\{\AltModel=\Model\}}
    \dfrac{
    \UntargetAt{a}(\AltParam\mid\AltModel)
    }{
    \UntargetAt{\PreviousTemperature}(\AltParam\mid\AltModel)
    }
    \PreviousStabilisedTargetAt(\AltModel,\AltParam)\dd (\AltModel,\AltParam)
    }
    {
    \int_{\StateSpace}
    \Indicator_{\{\AltModel=\Model\}}
    \PreviousStabilisedTargetAt(\AltModel,\AltParam)
    \dd (\AltModel,\AltParam)}.
    \label{eq:evidence-ratio-identity}
\end{equation}

Given particles \(\{\VectorParticle_{\TempIndex-1}^{(\ParticleIndex)}\}_{\ParticleIndex=1}^{\NumParticles}\) approximating \(\PreviousStabilisedTargetAt\), the ratio in \eqref{eq:evidence-ratio-identity} is estimated by
\begin{equation}
    \EvidenceRatioEstimate(a)
    =
    \frac{
    \sum_{\ParticleIndex=1}^{\NumParticles}
    \Indicator\{\ParticleModelFor{\ParticleIndex}_{t-1}=\Model\}
    \dfrac{
    \UntargetAt{a}(\PreviousParamFor{\ParticleIndex}\mid\Model)
    }{
    \UntargetAt{\PreviousTemperature}(\PreviousParamFor{\ParticleIndex}\mid\Model)
    }
    }
    {
    \sum_{\ParticleIndex=1}^{\NumParticles}
    \Indicator\{\ParticleModelFor{\ParticleIndex}_{t-1}=\Model\}
    }.
    \label{eq:evidence-ratio-estimate}
\end{equation}
This gives the recursive evidence estimate
\begin{equation}
    \ModelEvidenceEstimateAt{\Model}{a}
    =
    \ModelEvidenceEstimateAt{\Model}{\PreviousTemperature}
    \EvidenceRatioEstimate(a).
    \label{eq:recursive-evidence-estimate}
\end{equation}
Since this estimate holds for all $a\geq \beta_{t-1}$, we can estimate the tangent mass-stabilised weight~\eqref{eq:stabilising-weight} with
\begin{equation}
    \StabWeightIntervalEstimateFor{\Model}{\CurrentTemperature}{\SecantLowerAt}{\SecantUpperAt}
    =
    \ModelEvidenceEstimateAt{\Model}{\CurrentTemperature}^{-1}
    \ModelEvidenceEstimateAt{\Model}{\SecantLowerAt}^{\CurrentTemperature}
    \left[
    \frac{
    \ModelEvidenceEstimateAt{\Model}{\SecantUpperAt}
    }
    {
    \ModelEvidenceEstimateAt{\Model}{\SecantLowerAt}
    }
    \right]^{
    \CurrentTemperature(1-\SecantLowerAt)/
    (\SecantUpperAt-\SecantLowerAt)
    }.
    \label{eq:estimated-stabilising-weight}
\end{equation}
At temperature \(\Temperature_{\TempIndex}\), write \(\MutationTargetAt\) for the current normalised target used by the algorithm (i.e. \eqref{eq:stabilised-target} with stabilising weights approximated by \eqref{eq:estimated-stabilising-weight}). 
The estimated incremental weight is therefore
\begin{equation}
    \WeightFunctionEstimate(\Model,\Param)\propto 
    \frac{
    \MutationTargetAt\ParticleState
    }
    {
    \pi^\textrm{alg}_{\beta_{t-1}}\ParticleState
    }  
    =
    \frac{
    \StabWeightIntervalEstimateFor{\Model}{\CurrentTemperature}{\SecantLowerAt}{\SecantUpperAt}
    }
    {
    \StabWeightIntervalEstimateFor{\Model}{\PreviousTemperature}{\PreviousSecantLowerAt}{\PreviousSecantUpperAt}
    }
    \frac
    {\TemperedMarginalPriorAt{\CurrentTemperature}(\Model)}
    {\TemperedMarginalPriorAt{\PreviousTemperature}(\Model)}
    \frac{
    \UntargetAt{\Temperature_{\TempIndex}}(\Param\mid\Model)
    }
    {
    \UntargetAt{\Temperature_{\TempIndex-1}}(\Param\mid\Model)
    }.
    \label{eq:practical-incremental-potential}
\end{equation}
The Markov kernels $\AdaptedMarkovKernel$ that leave $\MutationTargetAt$ invariant 
are Metropolis--Hastings kernels with proposal density for proposing \(\StateValue=\ParticleState\) from \(\ProposedStateValue=(\AltModel,\AltParam)\) given by \(Q_t(\StateValue,\ProposedStateValue)\). While $Q_t$ does not depend on the particle system, the target $\MutationTargetAt$ involves the estimated stabilising weights and thus the resulting mutation kernel $\AdaptedMarkovKernel$ depends on the particle system.

The resulting procedure is summarized in 
Algorithm~\ref{alg:tangent-ms-smc}. Unless otherwise specified, the experiments use the local anchor choice \(\SecantLowerAt=\PreviousTemperature\) and \(\SecantUpperAt=\CurrentTemperature\).
This choice is not optimal (the optimal choice being $\SecantUpperAt=1$) but is a pragmatic which empirically leads to good results. In fact, picking $\SecantUpperAt=1$ would require estimating \(\ModelEvidence(1)\) with particles from lower temperatures, leading to unstable importance weights.

\begin{algorithm}[!ht]
\small
\caption{Tangent mass-stabilised SMC}
\label{alg:tangent-ms-smc}
\DontPrintSemicolon
\KwIn{Initial distribution \(\InitialTarget\), temperature sequence \(\TemperatureSeq\) and local-anchor \(\{\SecantLowerAt,\SecantUpperAt\}_{t=0}^T\) sequence, number of particles \(\NumParticles\), number of MCMC steps \(\NumMutations\).}
\KwOut{Equally weighted particles \(\{\FinalParticleAt\}_{\ParticleIndex=1}^{\NumParticles}\).}
\For{\(\ParticleIndex=1,\ldots,\NumParticles\)}{
    Sample \(\InitialParticleAt\sim\InitialTarget\) and set \(\InitialParticleWeight=1/\NumParticles\).\;
}
\For{\(\Model\in\ModelSet\)}{
    Set \(\ModelEvidenceEstimateAt{\Model}{0}\gets1\) and \(\StabWeightRoot_{\Model}^{\NumParticles}(0)\gets1\).\;
}
\For{\(\TempIndex=1,\ldots,\NumTemps\)}{
    \For{\(\Model\in\ModelSet\)}{
        For each required temperature \(\RequiredProbeTemperature\in\{\SecantLowerAt,\CurrentTemperature,\SecantUpperAt\}\), estimate \(\ModelEvidenceEstimateAt{\Model}{\RequiredProbeTemperature}\) using \eqref{eq:evidence-ratio-estimate}--\eqref{eq:recursive-evidence-estimate}.\;
        Compute \(\StabWeightIntervalEstimateFor{\Model}{\CurrentTemperature}{\SecantLowerAt}{\SecantUpperAt}\) from the tangent functional in \eqref{eq:estimated-stabilising-weight}.\;
    }
    \For{\(\ParticleIndex=1,\ldots,\NumParticles\)}{
        Compute \(\ParticleWeight\gets\WeightFunctionEstimate(\PreviousParticleAt)\) using \eqref{eq:practical-incremental-potential}.\;
    }
    Normalise \(\{\ParticleWeight\}_{\ParticleIndex=1}^{\NumParticles}\) to obtain \(\{\NormalisedWeight\}_{\ParticleIndex=1}^{\NumParticles}\).\;
    \For{\(\ParticleIndex=1,\ldots,\NumParticles\)}{
        (Re)sample \(\ResampledParticleAt\) from \(\{\mathbf{x}_{t-1}^{(j)}\}_{j=1}^{\NumParticles}\) with probabilities \(\{\overline{W}_t^{(j)}\}_{j=1}^{\NumParticles}\).\;
        Set \(\ParticleAt\gets\ResampledParticleAt\).\;
        \For{\(\MutationIndex=1,\ldots,\NumMutations\)}{
            Sample \(\ParticleAt\sim\AdaptedMarkovKernel(\ParticleAt,\cdot)\).\;
        }
    }
}
\end{algorithm}

Algorithm~\ref{alg:tangent-ms-smc} is not a standard SMC sampler, as the stabilising weights \eqref{eq:stabilising-weight} need to be estimated at each temperature $\CurrentTemperature$. As a result, the sequence of targets $\MutationTargetAt$  is random, as are the mutation kernels $\AdaptedMarkovKernel$ and the incremental weights \eqref{eq:practical-incremental-potential}. 
We now show that the tangent mass-stabilised SMC in Algorithm~\ref{alg:tangent-ms-smc} provides consistent estimators.
For simplicity, we focus on the case of measurable bounded test functions $\TestFunction:\StateSpace\to\mathbb{R}$ with $\Vert\TestFunction\Vert_\infty:=\sup_{(m, \theta_m)\in \StateSpace}\vert\TestFunction(m, \theta_m)\vert<\infty$, a set we denote by $ \BoundedFunctions$. 
The proof of the following result is given in Appendix~\ref{app:practical-smc-consistency-proof} and follows an inductive strategy similar to that of \citet{douc2007limit} and \citet[Theorem 9.4.5]{cappe2005inference}. We combine well-known arguments with two results (Lemma \ref{lem:evidence-potential-comparison}, \ref{lem:practical-mutation-consistency}) which control the contribution of the approximate weights~\eqref{eq:practical-incremental-potential}.

In Algorithm \ref{alg:tangent-ms-smc} the mutation step performs $R$ applications of the Markov kernel $\AdaptedMarkovKernel$ which leaves $\MutationTargetAt$ invariant. For simplicity, in the proof we consider only the case $R=1$ and assume multinomial resampling \citep{smc:methodology:GSS93} is performed at every iteration. We assume that both prior and initial distribution put positive mass on all models, that the stabilising weights are well-defined and that the within-model  ratio between target and initial distribution is bounded, a classical assumption in the SMC literature.
\begin{proposition}[Consistency of tangent mass-stabilised SMC]
\label{prop:practical-smc-consistency}
Assume that 
\begin{enumerate}
    \item the model set \(\ModelSet\) is finite;
    \item the initial distribution $\InitialTarget$ and the prior $\Prior$ satisfy $\InitialTarget(\Model)>0$ and $\Prior(\Model)>0$ for all $\Model\in\ModelSet$;
    \item  the temperature sequence \(\TemperatureSeq\) and local-anchor \(\{\SecantLowerAt,\SecantUpperAt\}_{t=0}^T\) sequence are fixed;
    \item there exists $B<\infty$ such that $0< \FinalUntarget(\cdot\mid m)/\InitialTarget(\cdot\mid m)\leq B<\infty$ for all $\Model\in\ModelSet$;
    \item the exact stabilising weights~\eqref{eq:stabilising-weight} are such that $0<\StabWeightInterval(\Temperature)<\Vert \StabWeightInterval\Vert_{\infty}<\infty$ for each $m\in \ModelSet$ and $0<l\leq u\leq 1$;
\end{enumerate}
Then, for each fixed \(\TempIndex\) and \(\TestFunction\in\BoundedFunctions\), $\frac{1}{\NumParticles}\sum_{i=1}^\NumParticles \TestFunction(\mathbf{x}_{t}^{(i)})
    \ConvergesProb
    \int_{\StateSpace}\TestFunction(\Model, \Param)\StabilisedTargetAt(\Model, \Param) \dd(\Model, \Param)$ as $\NumParticles\to\infty$.
\end{proposition}

\subsection{Online evidence recycling for tangent-ratio estimation}
\label{sec:online-particle-recycling}
The tangent mass-stabilised setup relies on the available model evidence to compute \eqref{eq:stabilising-weight}. In a SMC algorithm, this quantity can be estimated only with the available particles at that step. Ideally, there are enough particles to compute it with low variance. However, in cases where the curvature-induced bias of the tangent-stabilised log-odds in \eqref{eq:dense-stabilised-integrated-rate} becomes large, early $\StabWeightIntervalEstimateFor{\Model}{\CurrentTemperature}{\SecantLowerAt}{\SecantUpperAt}$ may not sufficiently stabilise the path of distributions and particle starvation may still occur, leading to poor estimates of model evidence in \eqref{eq:stabilising-weight} and Monte Carlo error starts to dominate the computation of successive $\StabWeightIntervalEstimateFor{\Model}{\CurrentTemperature}{\SecantLowerAt}{\SecantUpperAt}$.

We propose online evidence recycling (OER), which reuses historical weighted-particle contributions to estimate local evidence ratios for tangent mass stabilisation.
Previous particle systems are used only for estimation, where the active SMC population, resampling step, and mutation kernels are otherwise unchanged.
This estimator takes the same multiple-importance-sampling principle used in safe mixture importance sampling \citep{owen_safe_2000}, adaptive multiple importance sampling \citep{cornuet_adaptive_2012}, and deterministic mixture of power-posteriors (DeMIX) recycling for SMC output \citep{south_sequential_2019}.

We now derive the OER estimator to be combined with the SMC implementation in Algorithm~\ref{alg:tangent-ms-smc}. At the beginning of step \(\TempIndex\), let \(\RecyclingArchiveAt\) contain the particle systems from previous temperatures and their model labels.
It also records each temperature \(\ArchiveTemperatureAt\) and recursive model-evidence estimate \(\ModelEvidenceEstimateAt{\Model}{\ArchiveTemperatureAt}\).
Fix a model \(\Model\) and an SMC step \(\TempIndex\).
For every \(\ArchiveIndex<\TempIndex\), let  \(\ArchiveModelParticleCount\)  denote the number of particles with model index \(\Model\).
Let
\[
    \RecyclingIndexSetAt
    =
    \{\ArchiveIndex<\TempIndex:\ArchiveModelParticleCount>0\},
    \qquad
    \RecyclingComponentCount
    =
    \lvert\RecyclingIndexSetAt\rvert,
\]
so \(\RecyclingIndexSetAt\) indexes the earlier stages at which model \(\Model\) is represented and \(\RecyclingComponentCount\) is their number.
For every \(\ArchiveIndex\in\RecyclingIndexSetAt\), the archive contains \(\ArchiveModelParticleCount\) model-\(\Model\) particles
\(
\{\ArchiveModelParticleAt\}_{\ParticleIndex=1}^{\ArchiveModelParticleCount}
\)
from temperature \(\ArchiveTemperatureAt\), together with their SMC weights.
The corresponding normalised within-model distribution is
\begin{equation*}
    \Target_{\ArchiveTemperatureAt}(\Param\mid\Model)
    =
    \frac{
    \UntargetAt{\ArchiveTemperatureAt}(\Param\mid\Model)
    }{
    \ModelEvidenceAt{\Model}{\ArchiveTemperatureAt}
    }
\end{equation*}
The archived system provides a weighted empirical approximation to this distribution.
Writing \(\ArchiveParticleWeightAt\) for its SMC weights, define the normalised within-model weights by
\begin{equation}
    \ArchiveModelNormalisedWeightAt
    =
    \ArchiveParticleWeightAt
    /\left(
    \displaystyle
    \sum_{\ParticleIndex'=1}^{\ArchiveModelParticleCount}
    \ArchiveParticleWeightFor{\ParticleIndex'}
    \right).
    \label{eq:opr-archive-within-model-weight}
\end{equation}

We now derive the OER approximation to the model evidence ratio \eqref{eq:evidence-ratio-conditional-expectation}, this provides a more numerically stable alternative to \eqref{eq:evidence-ratio-estimate}.
The derivation first treats the model evidences as known; the SMC implementation subsequently replaces them by their recursive estimates.

Assign equal weight to each of the \(\RecyclingComponentCount\) represented archive stages, irrespective of \(\ArchiveModelParticleCount\), and define the mixture proposal 
\begin{equation}
    \ExactRecyclingProposal(\Param)
    =
    \frac{1}{\RecyclingComponentCount}
    \sum_{\ArchiveIndex\in\RecyclingIndexSetAt}
    \Target_{\ArchiveTemperatureAt}(\Param\mid\Model)
    =
    \frac{1}{\RecyclingComponentCount}
    \sum_{\ArchiveIndex\in\RecyclingIndexSetAt}
    \frac{
    \UntargetAt{\ArchiveTemperatureAt}(\Param\mid\Model)
    }{
    \ModelEvidenceAt{\Model}{\ArchiveTemperatureAt}
    }.
    \label{eq:opr-exact-deterministic-mixture}
\end{equation}
The importance-sampling identity below requires this mixture to be positive wherever the probe density is positive.
Equal component weights do not imply equal particle weights across the pooled archive.
Stratification by source stage assigns stage \(\ArchiveIndex\) total weight \(1/\RecyclingComponentCount\), within which particles retain the conditional weights in \eqref{eq:opr-archive-within-model-weight}.

For a probe temperature \(\RequiredProbeTemperature\), the desired model evidence is
    $\ModelEvidenceAt{\Model}{\RequiredProbeTemperature}
    =
    \int_{\ParamSpace}
    \UntargetAt{\RequiredProbeTemperature}(\Param\mid\Model)
    \dd\Param$.
Multiplying and dividing the integrand by \(\ExactRecyclingProposal\), then expanding the mixture in \eqref{eq:opr-exact-deterministic-mixture}, gives
\begin{align}
    \ModelEvidenceAt{\Model}{\RequiredProbeTemperature}
    &=
    \int_{\ParamSpace}
    \frac{
    \UntargetAt{\RequiredProbeTemperature}(\Param\mid\Model)
    }{
    \ExactRecyclingProposal(\Param)
    }
    \ExactRecyclingProposal(\Param)
    \dd\Param
    \notag\\
    &=
    \frac{1}{\RecyclingComponentCount}
    \sum_{\ArchiveIndex\in\RecyclingIndexSetAt}
    \int_{\ParamSpace}
    \frac{
    \UntargetAt{\RequiredProbeTemperature}(\Param\mid\Model)
    }{
    \ExactRecyclingProposal(\Param)
    }
    \Target_{\ArchiveTemperatureAt}(\Param\mid\Model)
    \dd\Param
    \notag\\
    &=
    \frac{1}{\RecyclingComponentCount}
    \sum_{\ArchiveIndex\in\RecyclingIndexSetAt}
    \Expect_{\Target_{\ArchiveTemperatureAt}(\cdot\mid\Model)}
    \left[
    \frac{
    \UntargetAt{\RequiredProbeTemperature}(\Param\mid\Model)
    }{
    \ExactRecyclingProposal(\Param)
    }
    \right].
    \label{eq:opr-stratified-importance-identity}
\end{align}
Thus the archive supplies a stratified Monte Carlo approximation to an ordinary deterministic importance-sampling identity \citep{elvira2015efficient}.
If the component normalising constants in \eqref{eq:opr-exact-deterministic-mixture} were known, the corresponding estimator would be
\begin{equation}
    \IdealRecycledEvidenceEstimateAt{\RequiredProbeTemperature}
    =
    \frac{1}{\RecyclingComponentCount}
    \sum_{\ArchiveIndex\in\RecyclingIndexSetAt}
    \sum_{\ParticleIndex=1}^{\ArchiveModelParticleCount}
    \ArchiveModelNormalisedWeightAt
    \frac{
    \UntargetAt{\RequiredProbeTemperature}(\ArchiveModelParticleAt\mid\Model)
    }{
    \ExactRecyclingProposal(\ArchiveModelParticleAt)
    }.
    \label{eq:opr-ideal-stratified-estimator}
\end{equation}
This display separates the two levels of weighting: \(1/\RecyclingComponentCount\) averages archive components, while \(\ArchiveModelNormalisedWeightAt\) integrates against the weighted within-model empirical distribution at stage \(\ArchiveIndex\).
After a resampling step these conditional weights are all \(1/\ArchiveModelParticleCount\); when resampling is skipped they generally are not.

The exact component evidences in \eqref{eq:opr-exact-deterministic-mixture} are unavailable.
At SMC step \(\TempIndex\), we substitute the recursive estimates already constructed by Algorithm~\ref{alg:tangent-ms-smc}, giving
\begin{equation}
    \RecyclingProposal(\Param)
    =
    \frac{1}{\RecyclingComponentCount}
    \sum_{\ArchiveIndex\in\RecyclingIndexSetAt}
    \frac{
    \UntargetAt{\ArchiveTemperatureAt}(\Param\mid\Model)
    }{
    \ModelEvidenceEstimateAt{\Model}{\ArchiveTemperatureAt}
    }.
    \label{eq:opr-plugin-mixture}
\end{equation}
Substitution of \(\RecyclingProposal\) for \(\ExactRecyclingProposal\) in \eqref{eq:opr-ideal-stratified-estimator} yields the implementable plug-in estimate
\begin{equation*}
    \RecycledEvidenceEstimateAt{\RequiredProbeTemperature}
    =
    \frac{1}{\RecyclingComponentCount}
    \sum_{\ArchiveIndex\in\RecyclingIndexSetAt}
    \sum_{\ParticleIndex=1}^{\ArchiveModelParticleCount}
    \ArchiveModelNormalisedWeightAt
    \frac{
    \UntargetAt{\RequiredProbeTemperature}(\ArchiveModelParticleAt\mid\Model)
    }{
    \RecyclingProposal(\ArchiveModelParticleAt)
    }.
\end{equation*}

Thus, the OER approximation to \eqref{eq:evidence-ratio-estimate} is given by
\begin{equation}
    \RecycledRatioEstimateInterval{\SecantLowerAt}{\RequiredProbeTemperature}
    =
    \frac{
    \RecycledEvidenceEstimateAt{\RequiredProbeTemperature}
    }{
    \RecycledEvidenceEstimateAt{\SecantLowerAt}
    }.
    \label{eq:opr-derived-ratio}
\end{equation}

The final algorithm amounts to using \eqref{eq:opr-derived-ratio} for \(\RequiredProbeTemperature\in\{\CurrentTemperature,\SecantUpperAt\}\) instead of \eqref{eq:evidence-ratio-estimate} in Algorithm \ref{alg:tangent-ms-smc}; the recursive evidence and tangent-weight updates are otherwise unchanged.
The algorithm caches \(\RecyclingProposal\) recursively as archive stages are added, so a previously accumulated component sum need not be recomputed at every probe temperature.

The final estimator introduces three approximations.  First, $\Target_{\ArchiveTemperatureAt}$ is approximated using the weighted ensemble with weights \eqref{eq:opr-archive-within-model-weight}.
Second, the unknown component evidences in \eqref{eq:opr-exact-deterministic-mixture} are replaced by recursive estimates, so the proposal in \eqref{eq:opr-plugin-mixture} is itself a random plug-in mixture constructed from the archive.
Third, \eqref{eq:opr-derived-ratio} divides two recycled evidence estimates.
All estimators use the same archive,  so their dependence can cancel common multiplicative error and reduce variability.
Consequently, OER is used as a variance-reduction plug-in.

Equal archive-component weights are a separate design choice: they give each represented temperature total weight \(1/\RecyclingComponentCount\), while the particles within that stage retain the conditional weights in \eqref{eq:opr-archive-within-model-weight}.
This stage-level stratification prevents temperatures with more model particles from acquiring greater mixture weight solely through their particle counts, although other component-weighting choices could have different finite-sample variance.
Finally, the derivation requires \(\RecyclingIndexSetAt\neq\varnothing\).
If model \(\Model\) is absent from the active population but represented in the archive, \eqref{eq:opr-derived-ratio} remains available, but an RJMCMC transition is required to reintroduce that model into the active population.
Once reintroduced, the archived correction can help its particles retain appropriate mass through subsequent selection.
If the model is absent from the archive, no recycled estimate is available; full-history recycling can prevent this estimator-coverage failure when the initial archived population is deliberately stratified across the finite model space.
Such coverage alone does not ensure good overlap between the archived conditional distributions and the probe distribution.

\section{Numerical experiments}

In this section, we compare the proposed tangent mass-stabilised SMC sampler targeting the weight-stabilised path \eqref{eq:stabilised-target} with the OER variant and the classical tempered SMC sampler which uses the sequence of distributions \eqref{eq:joint-geometric-path}.
We evaluate the quality of the results comparing our estimates with those obtained by high computational benchmarks (to be specified for each experiment).
Unless stated otherwise, endpoint model probabilities are computed from the final post-mutation empirical model counts.

The performance metrics for each experiment are described below. For a single sampler run, let
  \begin{equation}
      \widehat{\Target}_{\NumTemps}(\Model)
      =
      \frac{1}{\NumParticles}
      \sum_{\ParticleIndex=1}^{\NumParticles}
      \Indicator
      \left\{
          \Model_{\NumTemps}^{(\ParticleIndex)}=\Model
      \right\}
  \end{equation}
  denote the final empirical model probability, and let
  \(\Target_{\mathrm{ref}}(\Model)\) denote the corresponding reference
  probability (usually computed using the mean evidence or posterior of large particle SMC runs).  We measure endpoint error using
  \begin{equation*}
      \MSE
      =
      \frac{1}{\lvert\ModelSet\rvert}
      \sum_{\Model\in\ModelSet}
      \left[
          \widehat{\Target}_{\NumTemps}(\Model)
          -
          \Target_{\mathrm{ref}}(\Model)
      \right]^2,
      \qquad
      \Lone
      =
      \sum_{\Model\in\ModelSet}
      \left|
          \widehat{\Target}_{\NumTemps}(\Model)
          -
          \Target_{\mathrm{ref}}(\Model)
      \right|.
  \end{equation*}
  Reported values are the arithmetic means of these run-level errors over
  the independent sampler runs.

  Immediately after weighting and before any resampling at temperature
  index \(\TempIndex\), the effective sample size is
  \begin{equation}
      \ESS(\TempIndex)
      =
      \left[
          \sum_{\ParticleIndex=1}^{\NumParticles}
          \left(\NormalisedWeight\right)^2
      \right]^{-1},
      \qquad
      1\leq\ESS(\TempIndex)\leq\NumParticles.
  \end{equation}
  For each run, the minimum effective sample size is
  \(\min_{0\leq\TempIndex\leq\NumTemps}\ESS(\TempIndex)\).
  Where a table reports ``min \(\ESS\)'', it gives the arithmetic mean of
  these run-level minima.

  The online repository \mbox{\url{https://github.com/daviesl/stabilised-tempering}} will contain code for all numerical experiments.

\subsection{Robust variable selection}

The robust variable-selection experiment uses a six-dimensional robust-regression data set.
For observation \(\RobustObservationIndex\), the working regression model is
\begin{equation}
    \RobustResponse
    =
    \RobustCoeff{0}
    +\RobustCoeff{1}\RobustCovariate{1}
    +\RobustCoeff{2}\RobustCovariate{2}
    +\RobustCoeff{3}\RobustCovariate{3}
    +\RobustCoeff{4}\RobustCovariate{4}
    +\RobustCoeff{5}\RobustCovariate{5}
    +\RobustNoise,\qquad\RobustNoise\overset{\mathrm{iid}}{\sim} \Normal(0,5^2),
    \label{eq:robust-vs-regression}
\end{equation}
where $(\RobustCoeff{0},...,\RobustCoeff{5})$ is the vector of unknown regression parameters.
Let $(1,\RobustInclusion{1},\RobustInclusion{2},\RobustInclusion{2},\RobustInclusion{3},\RobustInclusion{3})$ be an indicator vector where the $i$th position equals 1 if the variable $X_i$ is included and 0 otherwise.
The intercept is always included and \(\RobustInclusion{1},\RobustInclusion{2},\RobustInclusion{3}\in\{0,1\}\).
The model space therefore contains eight group-variable-selection models $m = (1, m_1, m_2, m_3)$; \(\RobustInclusion{1}\) controls the first non-intercept coefficient and \(\RobustInclusion{2}\) and \(\RobustInclusion{3}\) include or exclude coefficient pairs, as in grouped variable selection \citep{xu_bayesian_2015}.
The priors for inclusion indicators and active regression coefficients are
\begin{align*}
    \Model_i &\sim \mathrm{Bernoulli}(\sfrac{1}{2}),\,\, &&i\in\{1,2,3\},\quad\text{and}\\
    \RobustCoeff{j}&\sim\Normal(0,10^2),\,\, &&j\in\{0,1,2,3,4,5\}.
\end{align*}
We consider simulated data consisting of 80 observations. The covariates of the model are simulated independently from $\Normal(0,1)$. The data is deliberately misspecified and was simulated from the model $\Model=(1,1,0,0)$ where the first half was generated using $\RobustCoeff{0} = 1, \RobustCoeff{1}= 1$, the second half was simulated using $\RobustCoeff{0} = 6,\RobustCoeff{1}= 1$, and the residuals were simulated from a normal distribution with mean zero and variance 25.
The fitted sampling distribution is a two-component Gaussian contamination
  model, which is deliberately misspecified with respect to the data generating process. Conditional on \(\Model\) and the regression coefficients,
  \begin{equation}
      \Likelihood
      =
      \prod_{\RobustObservationIndex=1}^{80}
      \frac{1}{2\sqrt{2\pi}}
      \left[
          \exp\left\{-\frac{\RobustResidual^2}{2}\right\}
          +
          \frac{1}{10}
          \exp\left\{-\frac{\RobustResidual^2}{2(10^2)}\right\}
      \right],
      \qquad
    \RobustResidual
    =
    \RobustResponse
    -
    \sum_{\RobustCoeffIndex=0}^{5}\RobustCoeff{\RobustCoeffIndex}\RobustCovariate{\RobustCoeffIndex},
      \label{eq:robust-vs-likelihood}
  \end{equation}
  where \(\RobustCovariate{0}=1\), and coefficients excluded by
  \(\Model\) are fixed at zero.
This construction induces a challenging multimodal posterior.

The samplers were run with \(\NumParticles=4000\) for 100 independent runs, using the fixed 33-point temperature schedule in Appendix~\ref{app:smc-configuration}, $R=20$ mutation steps at each temperature and $\pi_0(m)=p(m)$.
Within-model mutation uses a component-wise Metropolis-within-Gibbs random-walk proposal.
The proposal directions are based on the eigendecomposition of an empirical Gaussian approximation to the current model-conditional target.
Cross-model mutation uses affine transport reversible-jump proposals of the type described by \citet{davies_transport_2023} (see Appendix \ref{app:robust-vs-mutation-kernel} for details).
Our benchmark model probabilities and parameter estimates are obtained by running 40 independent standard SMC samplers for each of the eight models with $\NumParticles=100000$, the same temperature schedule, and $\NumMutations=20$ mutation steps at each temperature.
The optimised path \eqref{eq:ideal-marginal-path-density} is obtained using the model evidence estimates given by these SMC samplers.  

\begin{figure}[!tbp]
    \centering
    \includegraphics[width=\textwidth]{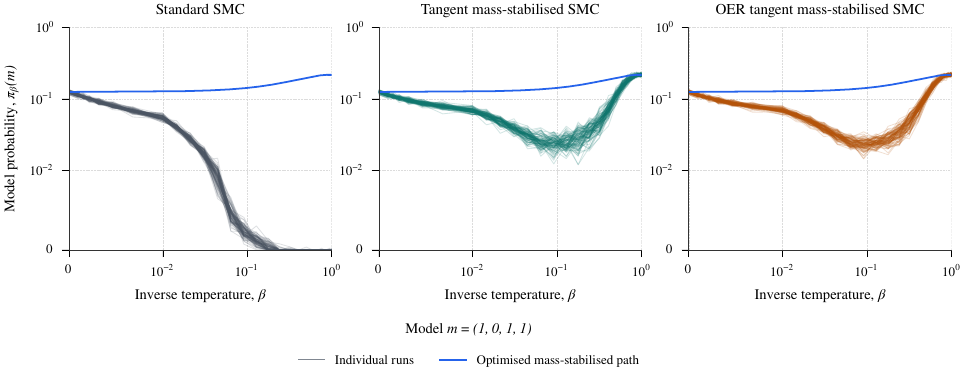}
    \includegraphics[width=\textwidth]{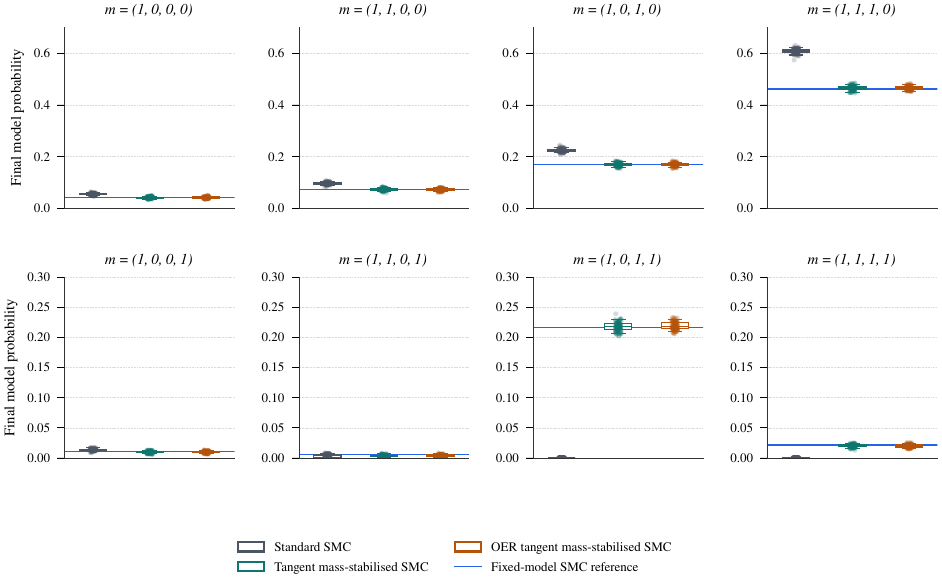}
    \caption{Robust variable-selection experiment results. Top: Intermediate model-probability paths for \(\Model=\RobustVSModelOfInterest\) over 100 runs with \(\NumParticles=4000\). Panels compare standard SMC, tangent mass-stabilised SMC, and OER tangent mass-stabilised SMC. Individual runs use the colour of the corresponding method, and the blue curve is the optimised mass-stabilised path determined by the fixed-model reference endpoint. Bottom: Final empirical model probabilities for the same three methods. Boxes show the central run-to-run variation, points show individual runs, and blue horizontal lines show the fixed-model SMC reference probabilities.}
    \label{fig:robust-vs-combined}
\end{figure}

Figure~\ref{fig:robust-vs-combined} (top) shows the intermediate model-probability paths for \(\Model=\RobustVSModelOfInterest\).
Under standard SMC the model probability drops by several orders of magnitude and is not recovered by the final target.
The tangent mass-stabilised sampler follows the same initial decrease but retains enough particles in the model to recover the final probability.
The OER tangent mass-stabilised variant gives a visually similar path in this example.
Figure~\ref{fig:robust-vs-combined} (bottom) gives the corresponding final empirical model probabilities for all eight models.
Standard SMC concentrates on model $\Model=(1,1,1,0)$ and altogether loses mass in models $\Model=(1,0,1,1)$ and $\Model=(1,1,1,1)$, whereas the tangent mass-stabilised samplers track the fixed-model reference across the model space.
Aggregate endpoint errors for the three all-models-at-once SMC variants are reported in Table~\ref{tab:experiment-summary}.
Detailed model-wise probabilities are reported in Table~\ref{tab:robust-vs-final-counts} in Appendix~\ref{app:additional_expe}. The OER tangent mass-stabilised algorithm achieves the lowest $\MSE$ and \(\Lone\) error.

\subsection{Gaussian mixture model}

Gaussian mixture models are widely used for density estimation, generative modelling, and classification \citep{murphy_probabilistic_2023}.
They also provide a challenging transdimensional model-choice problem because the number of mixture components is unknown and the component-specific parameters are not identifiable without further restrictions \citep{stephens_dealing_2000}.
For observations \(\Data=(\DataEntry)_{i=1}^{\DataDim}\), the likelihood under a one-dimensional \(\Model\)-component Gaussian mixture model is
\begin{equation}
    \GMMLikelihood(\Data\mid\GMMWeights,\GMMMeans,\GMMScales)
    =
    \prod_{i=1}^{\DataDim}
    \sum_{\GMMComponent=1}^{\Model}
    \GMMWeight
    \Normal(\DataEntry;\GMMMean,\GMMScale^2).
    \label{eq:gmm-likelihood}
\end{equation}
The model index \(\Model\in\ModelSet=\{2,\ldots,20\}\) is the number of mixture components.
To partially suppress label-switching non-identifiability we impose an ordering on the component means. Let $\GMMSpacing$ contain $\Model+1$ positive spacings that sum to one. For $\GMMComponent=1,\ldots,\Model$, define
  \begin{equation}
      \GMMUnitMeans[\GMMComponent]
      =
      \sum_{j=1}^{\GMMComponent}
      \GMMSpacing[j],
      \qquad
      \GMMMeans[\GMMComponent]
      =
      10\sqrt{\frac{\pi}{8}}\,
      \log\left\{
          \frac{\GMMUnitMeans[\GMMComponent]}
          {1-\GMMUnitMeans[\GMMComponent]}
      \right\}.
      \label{eq:gmm-ordered-mean-transform}
  \end{equation}
The final spacing has no associated mixture component and ensures that $\GMMUnitMeans[\Model]<1$. Consequently, the transformed component means are finite and ordered.
For each \(\Model\in\ModelSet\), the priors are
\begin{equation}
    \GMMWeights\sim\Dirichlet(1,\ldots,1),
    \qquad
    \GMMSpacing\sim\Dirichlet(1,\ldots,1),
    \qquad
    \GMMScales\sim\HalfNormal(10).
    \label{eq:gmm-priors}
\end{equation}

The data set contains \(\DataDim=1000\) observations simulated from a \(\GMMTrueModel\)-component mixture.
Figure~\ref{fig:gmm-data-hist} in Appendix~\ref{app:gmm-data-generating-parameters}  shows the observations together with the data-generating component densities and total density; the generating parameters are listed in Appendix~\ref{app:gmm-data-generating-parameters}.
The experiment compares standard SMC, tangent mass-stabilised SMC, and OER tangent mass-stabilised SMC over 100 runs with \(\NumParticles=8000\), using the same inverse-temperature sequence as the robust variable-selection experiment (Appendix~\ref{app:smc-configuration}), $R=20$ mutation steps at each temperature and $\pi_0(m)=p(m)$.
Within-model mutation perturbs \(\GMMScales\) on the log-scale by a component-wise Gaussian random walk.
The simplex-valued vectors \(\GMMWeights\) and \(\GMMSpacing\) are updated by selecting an adjacent pair, preserving its sum, and redrawing the split proportion from a \(\BetaDistribution(1,1)\) proposal.
Transdimensional mutation uses adjacent birth and death moves that split or merge a spacing component and a nearby mixture-weight component, with the birth move drawing the split proportion from \(\BetaDistribution(1,1)\) and the new scale from \(\HalfNormal(10)\).
See Appendix~\ref{app:gmm-mutation-kernels} 
for details.
Reference model probabilities were estimated by averaging final weighted model probabilities from ten independent standard SMC runs with \(\NumParticles=50000\).

\begin{figure}[!p]
    \centering
    \includegraphics[width=0.9\textwidth]{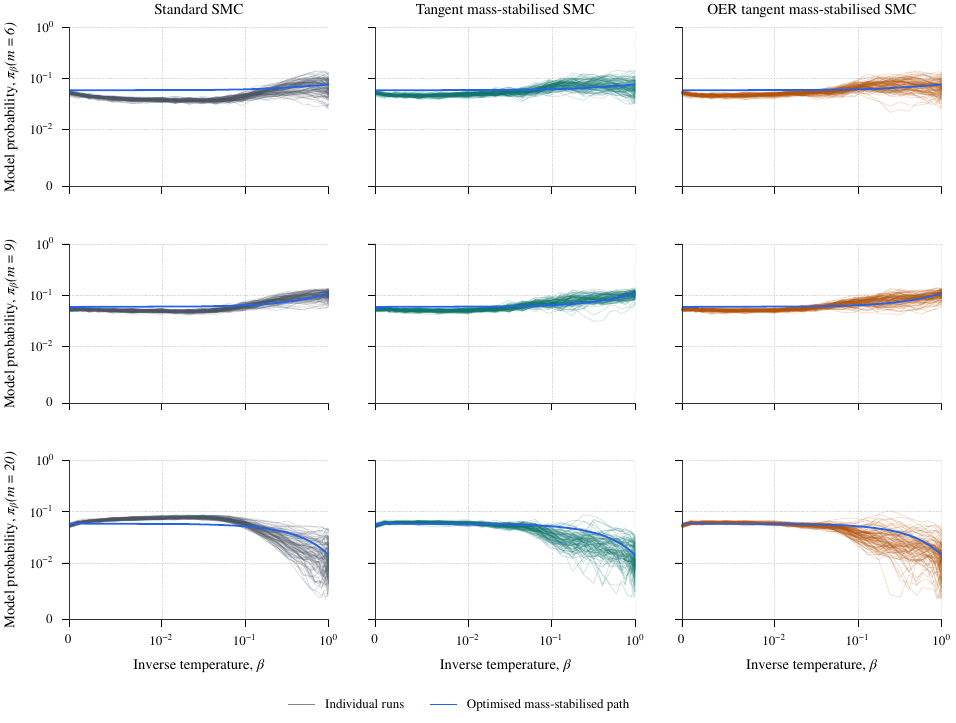}
    \vspace{0.25em}
    \includegraphics[width=\textwidth]{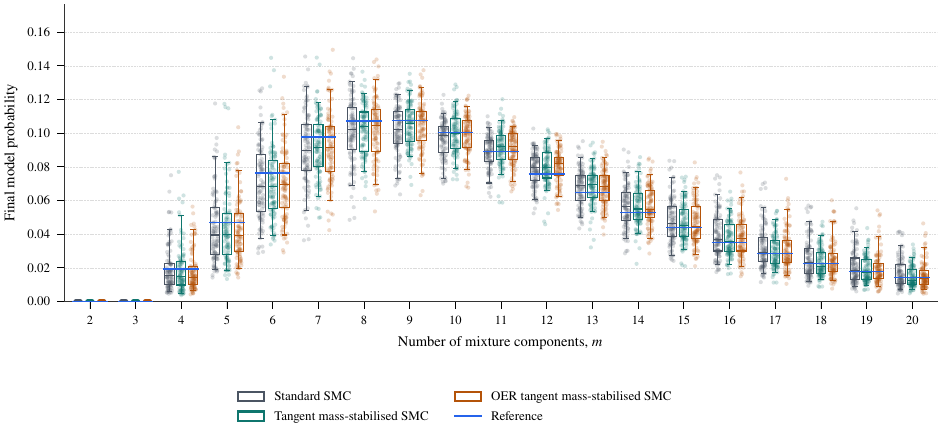}
    \caption{Gaussian mixture model results over 100 runs with \(\NumParticles=8000\). Top: intermediate model-probability paths for selected component counts under standard SMC, tangent mass-stabilised SMC, and OER tangent mass-stabilised SMC, with individual runs in the colour of the corresponding method and blue curves for optimised mass-stabilised paths. Bottom: final empirical model probabilities for the same three methods; boxes show run-to-run variation, points show individual runs, and blue horizontal lines show the fixed-model SMC reference probabilities.}
    \label{fig:gmm-results}
\end{figure}

Figure~\ref{fig:gmm-results} shows the intermediate model-probability paths for the true model \(\Model=6\), an adjacent higher-probability model \(\Model=9\), and a low-probability overfitted model \(\Model=20\), together with the final empirical model probabilities across the full model set.
Table~\ref{tab:gmm-n8000-mse} in Appendix \ref{app:additional_expe} reports the corresponding per-model \(\MSE\) values.
At this particle scale, tangent mass-stabilised SMC has the lowest mean endpoint error.
Aggregate endpoint errors for all three methods are reported in Table~\ref{tab:experiment-summary}.
The paired comparison over 100 replicates gives a mean \(\MSE\) difference of \(-3.85\times10^{-5}\) for tangent mass-stabilised SMC against standard SMC, with standard error \(3.06\times10^{-5}\); tangent mass-stabilised has lower \(\MSE\) on 55 of the 100 matched seeds.
Thus the \(\NumParticles=8000\) comparison favours tangent mass-stabilised SMC in aggregate endpoint \(\MSE\), although its paired seed-level advantage over standard SMC is modest.


\subsection{Gaussian factor analysis}
\label{sec:factor-analysis}

The Gaussian factor analysis model of \citet{lopes_bayesian_2004} provides a Bayesian framework for multivariate data modelling of monthly exchange rates of six currencies relative to the British pound, spanning January 1975 to December 1986 \citep{west_bayesian_1997}. We assume a Gaussian data generating model
\begin{equation}
    \FAObservationFor{\FAObservationIndex}\mid
    \Model,\FALoadings,\FAUniquenessMatrix
    \overset{\mathrm{iid}}{\sim}
    \Normal_6(0,\FACovariance),\qquad\FAObservationFor{\FAObservationIndex}\in\R^6,\label{eq:factor-analysis-observation-model}
\end{equation}
  where \(\FAObservationIndex=1,\ldots,\DataDim\) indexes the \(\DataDim=143\) centred observations. Each model \(\Model\in\ModelSet=\{1,2,3,4\}\) contains \(\Model\) latent factors and has the $6\times 6$ model-specific covariance matrix $\FACovariance=\FALoadings\FALoadings^{\Transpose}+\FAUniquenessMatrix$, where \(\FALoadings\in\R^{6\times\Model}\) is a lower-triangular loading matrix with positive diagonal and $\FAUniquenessMatrix$ is diagonal and positive. The model-specific parameter \(\Param\) consists of the non-zero diagonal $\FALoadingFor{k}{k}$ and off-diagonal $\FALoadingFor{j}{k}$ ($j>k$) entries of \(\FALoadings\) and the six uniqueness entries $\FAUniquenessFor{1},\dots,\FAUniquenessFor{6}$.
Writing \(\FAUniquenessMatrix=\operatorname{diag}(\FAUniquenessFor{1},\ldots,\FAUniquenessFor{6})\), the independent priors are
\begin{equation}
    \Prior(\Model)=\frac{1}{4},
    \qquad
    \FALoadingFor{k}{k}\sim\HalfNormal(1),
    \qquad
    \FALoadingFor{j}{k}\sim\Normal(0,1),
    \qquad
    \FAUniquenessFor{j}\sim\InverseGamma(1.1,0.05),
    \label{eq:factor-analysis-priors}
\end{equation}
for \(1\leq k\leq\Model\), \(k<j\leq6\), and \(j=1,\ldots,6\), respectively, where the inverse-gamma distribution is parameterised by shape and scale. Entries above the loading-matrix diagonal are fixed at zero. The likelihood density is
\begin{equation}
    \Likelihood
    =
    \prod_{\FAObservationIndex=1}^{\DataDim}
    (2\pi)^{-3}
    \lvert\FACovariance\rvert^{-1/2}
    \exp\left\{
        -\frac{1}{2}
        \FAObservationFor{\FAObservationIndex}^{\Transpose}
        \FACovariance^{-1}
        \FAObservationFor{\FAObservationIndex}
    \right\}.
    \label{eq:factor-analysis-likelihood}
\end{equation}

We compare standard SMC, tangent mass-stabilised SMC, and OER tangent mass-stabilised SMC against a set of reference model probabilities $\PopGenReferenceProb$ (discussed below).
Each SMC variant uses the 65-point temperature schedule in Appendix~\ref{app:smc-configuration}, obtained by linearly refining the 33-point schedule used in the preceding experiments. Each method was run for 20 independent seeds with \(\NumParticles=4000\), \(\NumMutations=20\) mutation steps per temperature, and \(\InitialTarget(\Model)=\Prior(\Model)\). All three methods use the same affine within-model and transport reversible-jump mutation kernel described in Appendix~\ref{app:factor-analysis-mutation-kernel}. Reference model probabilities $\PopGenReferenceProb$ were computed from ten independent fixed-model SMC evidence estimates for each model, with \(\NumParticles=50000\), 129 temperatures, and \(\NumMutations=20\).
Table~\ref{tab:factor-analysis-final-probabilities} in Appendix~\ref{app:detailed-endpoint-probabilities} reports the complete endpoint probability vectors and per-model errors.

The maximum a posteriori model in this experiment is $\Model=2$ with $\Target(\Model=2)=0.879$. Under standard SMC, its mean minimum intermediate probability falls to $\Target_{\Temperature\approx 0.012}(\Model=2)\approx 0.048$, before recovering to a mean endpoint probability $\Target_{\Temperature=1}(\Model=2)\approx 0.955$. Tangent and OER tangent stabilisation limit this effect to a mean minimum probability of approximately 0.181. No SMC variant run loses model 2 completely. All methods overestimate $\Target_{\Temperature=1}(\Model=2)$ and underestimate $\Target_{\Temperature=1}(\Model=3)$ and $\Target_{\Temperature=1}(\Model=4)$. Aggregate endpoint errors for all three methods are reported in Table~\ref{tab:experiment-summary}. The improvement in endpoint errors is progressive from standard SMC to the tangent variants, with the lowest mean error coming from OER tangent mass stabilisation. The improvement is modest but useful overall. Strangely, all methods have the same mean minimum global ESS, 2301, despite different intermediate model probability behaviour. This usefully demonstrates that global ESS does not diagnose model-specific particle depletion in this example. Although all three SMC variant methods remain biased towards the maximum a posteriori model at the endpoint, we see that tangent mass stabilisation substantially reduces the intermediate depletion of the two-factor mode and note that, combined with OER, it gives the lowest aggregate error by a modest margin.


\subsection{Population-genetics surrogate}
\label{sec:popgen-surrogate}

Inspired by the population-genetics example of \citet{jasra_interacting_2008}, we formulate a similarly specified example and compare their interacting SMC algorithm with our tangent mass-stabilised SMC and standard SMC. The interacting SMC algorithm of \citet{jasra_interacting_2008} is an alternative that deliberately allocates particles across pre-specified subspaces in individual samplers, where in this case it is each model subspace, and then combines the separate subspace samplers in an all-models-at-once SMC sampler.

We use reproducible biallelic Balding--Nichols surrogate data sets with the reduced dimensions: \(\PopGenNumIndividuals=50\), \(\PopGenNumLoci=10\), and \(\PopGenPloidy=2\).
Synthetic data is generated using two separate random seeds (2011, 2012) each of which produce starkly different posteriors. 

The model index \(\Model\in\ModelSet=\{1,\ldots,7\}\) is the number of latent populations.
For individual \(\PopGenIndividual\), locus \(\PopGenLocus\), and allele copy \(\PopGenAlleleCopy\), the observed allele is \(\PopGenAllele\in\{1,2\}\) and the latent population allocation is \(\PopGenAllocation\in\{1,\ldots,\Model\}\).
Each population-locus allele probability is \(\PopGenAlleleProb_{\PopGenPopulation,\PopGenLocus}\), with implementation coordinate \(\PopGenAlleleLogit_{\PopGenPopulation,\PopGenLocus}=\log\{\PopGenAlleleProb_{\PopGenPopulation,\PopGenLocus}/(1-\PopGenAlleleProb_{\PopGenPopulation,\PopGenLocus})\}\).
The likelihood is
\begin{equation}
    \GMMLikelihood(\Data\mid\Model,\PopGenParam)
    =
    \prod_{\PopGenIndividual=1}^{\PopGenNumIndividuals}
    \prod_{\PopGenLocus=1}^{\PopGenNumLoci}
    \prod_{\PopGenAlleleCopy=1}^{\PopGenPloidy}
    \PopGenAlleleProb_{\PopGenAllocation,\PopGenLocus}^{\Indicator\{\PopGenAllele=2\}}
    \left(1-\PopGenAlleleProb_{\PopGenAllocation,\PopGenLocus}\right)^{\Indicator\{\PopGenAllele=1\}}.
    \label{eq:popgen-likelihood}
\end{equation}

The initial model distribution is uniform on \(\ModelSet\). In the final target, the uniform base model weights are multiplied by the label-symmetry factor \(\Model!\).
Given \(\Model\), the allele probabilities have independent \(\BetaDistribution(1,1)\) priors and the allocations are independent uniform draws over the active populations.
The prior used in the computation also includes the label-symmetry factor \(\Model!\), so that
\begin{equation}
    \Prior(\Model,\PopGenParam)
    \propto
    \frac{1}{7}
    \Model!
    \Model^{-\PopGenNumIndividuals\PopGenNumLoci\PopGenPloidy}
    \prod_{\PopGenPopulation=1}^{\Model}
    \prod_{\PopGenLocus=1}^{\PopGenNumLoci}
    \BetaDistribution(\PopGenAlleleProb_{\PopGenPopulation,\PopGenLocus};1,1),
    \label{eq:popgen-prior}
\end{equation}
with the usual logit-transform Jacobian included when evaluating densities in the unconstrained coordinate \(\PopGenAlleleLogit_{\PopGenPopulation,\PopGenLocus}\).

The all-models-at-once standard and tangent mass-stabilised SMC samplers are initialised from \(\InitialTarget\): \(\Model\) is sampled uniformly on \(\ModelSet\), allele probabilities are sampled from \(\BetaDistribution(1,1)\), and allocations are sampled uniformly over the active populations.
Unlike the final prior \(\Prior\) in \eqref{eq:popgen-prior}, \(\InitialTarget\) omits the model-dependent label-symmetry factor \(\Model!\).
The geometric bridge therefore introduces this factor gradually together with the likelihood, so that the density used at \(\Temperature=0\) matches the distribution from which the initial particles are sampled.
The total particle budget is \(\NumParticles=10500\).
For interacting SMC this budget is split into seven single-$\Model$-restricted samplers with 1500 particles each.
For interacting SMC, the reported effective sample size is on the per-population scale. Before combination it is the mean of the seven restricted-population effective sample sizes, and after combination it is the effective sample size of the 1500 product particles. Its denominator is therefore 1500, despite the total computational particle budget of \(7\times1500=10500\).
Each restricted sampler uses the same within-model prior but is initially restricted to one value of \(\Model\).
The restricted samplers are expanded after 1000 temperature transitions and are combined after the final tempering transition, with the restricted normalising-constant weights carried through the combination step.

The sampler configuration differs from \citet{jasra_interacting_2008} in two further respects.
First, we use a 1201-temperature fixed schedule with 1200 linear tempering transitions from \(\Temperature=0\) to \(\Temperature=1\), followed by 300 final mutation cycles at the target density.
The interacting sampler expands at transition 1000, preserving the relative expansion point \(1000/1200=250/300\) used by \citet{jasra_interacting_2008}.
Thus the final target mutation count and the relative interacting-SMC expansion time mimic their reported setup, while the tempering ramp is four times denser.
Second, all samplers use the same affine transport reversible-jump proposal trained from the current weighted particles before resampling, rather than the full adaptive mixture move of \citet{jasra_interacting_2008}.
The interacting-SMC comparison should therefore be read as an interacting architecture baseline using the same transport kernel, not as a strict reproduction of their algorithm.
All samplers use adaptive systematic resampling with threshold \(\NumParticles/2\).
Following the SMC-sampler convention used by \citet{jasra_interacting_2008}, this threshold controls resampling only: a Markov mutation cycle is applied at every scheduled transition.
Each transition uses $R=3$ mutation steps.

\begin{figure}[!htbp]
    \centering
    \includegraphics[width=\textwidth]{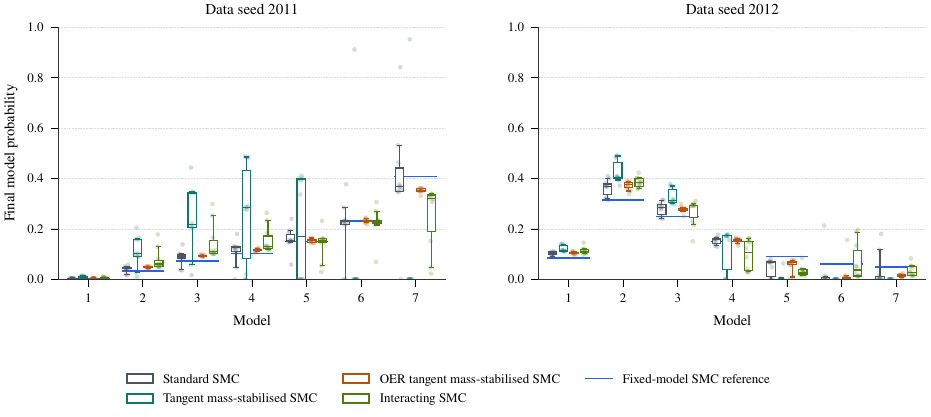}
    \caption{Final empirical model probabilities for population-genetics data seeds 2011 and 2012 over ten runs with \(\NumParticles=10500\). Panels show standard SMC, tangent mass-stabilised SMC, OER tangent mass-stabilised SMC, and interacting SMC. Boxes show central run-to-run variation, points show individual runs, and blue horizontal lines show the seed-specific fixed-model SMC reference probabilities.}
    \label{fig:popgen-final-probabilities}
\end{figure}

Reference probabilities \(\PopGenReferenceProb\) were estimated by independent fixed-model SMC runs at the same particle count, using five fixed-model seeds for each \(\Model\in\ModelSet\).
Figure~\ref{fig:popgen-final-probabilities} and Table~\ref{tab:experiment-summary} report the two generated data sets, each with ten sampler seeds; Tables~\ref{tab:popgen-1200300-2011} and~\ref{tab:popgen-1200300-2012} in Appendix \ref{app:additional_expe} give the complete model-probability vectors.
OER tangent mass-stabilised SMC gives the lowest mean endpoint \(\MSE\) and \(\Lone\) error for both data sets and retains all seven models in every run.
For data seed 2011, standard SMC is accurate in most runs but has several large-error runs, while plain tangent mass stabilisation systematically underrepresents the high-index models.
For data seed 2012, OER tangent mass stabilisation also improves on standard and interacting SMC, whereas plain tangent mass stabilisation loses models 6 and 7 at the endpoint.
The intermediate paths indicate that recycling stabilises the estimated corrections sufficiently for the existing transdimensional mutations to repopulate and retain models after low-count stages; OER does not introduce archived particles into the active population.
Thus this experiment demonstrates both the sensitivity of the tangent correction to local estimation noise and the practical benefit of OER in a higher-dimensional transdimensional example.

\FloatBarrier

\begin{figure}[!tbp]
    \centering
    \includegraphics[width=\textwidth]{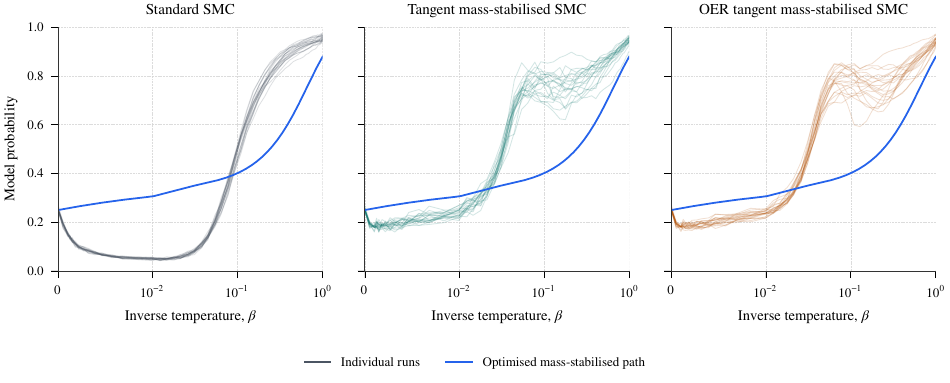}
    \caption{Intermediate probability of the two-factor model in the Gaussian factor-analysis experiment over 20 runs with \(\NumParticles=4000\). Panels show standard SMC, tangent mass-stabilised SMC, and OER tangent mass-stabilised SMC. Coloured curves are individual runs and the blue curve is the optimised mass-stabilised path determined by the fixed-model SMC reference probabilities.}
    \label{fig:factor-analysis-model-two-paths}
\end{figure}

\begin{figure}[!tbp]
    \centering
    \includegraphics[width=\textwidth]{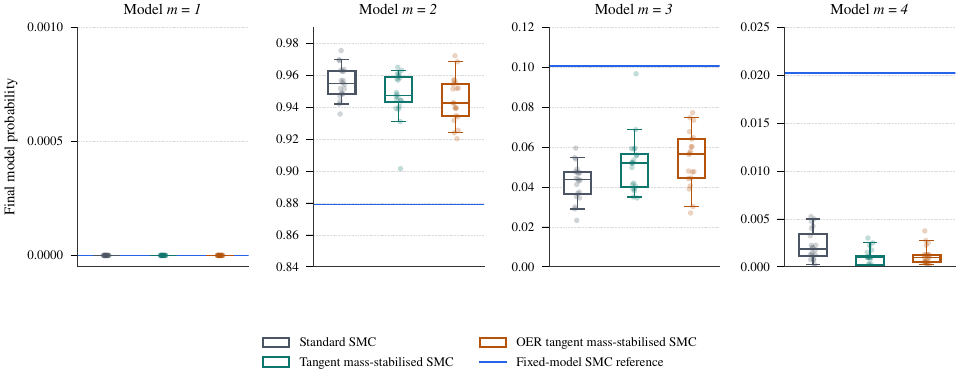}
    \caption{Final empirical model probabilities in the Gaussian factor-analysis experiment over 20 runs with \(\NumParticles=4000\). Boxes show run-to-run variation, points show individual runs, and blue horizontal lines show the fixed-model SMC reference probabilities.}
    \label{fig:factor-analysis-final-probabilities}
\end{figure}

\begin{figure}[!htbp]
    \centering
    \includegraphics[width=\textwidth, trim=0 1cm 0 0, clip]{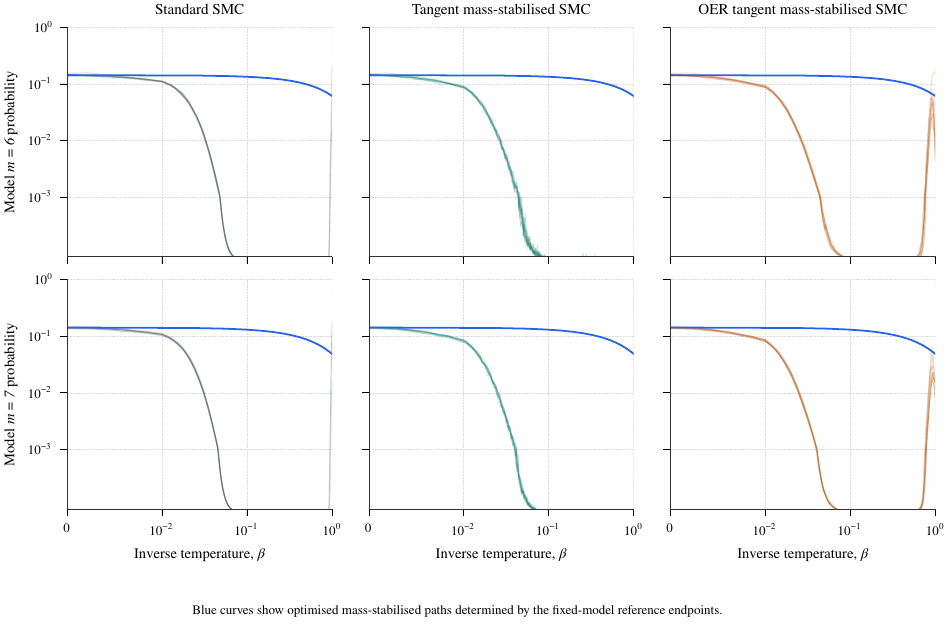}
    \caption{Population-genetics data seed 2012 intermediate model-probability paths for models 6 and 7 over ten runs with \(\NumParticles=10500\). Panels compare standard SMC, tangent mass-stabilised SMC, and OER tangent mass-stabilised SMC on the same 1200-transition tempering ramp. 
    Blue curves are optimised mass-stabilised paths determined by the fixed-model reference endpoints.}
    \label{fig:popgen-seed2012-dropout-paths}
\end{figure}

\FloatBarrier

\begin{table}[p]
    \centering
    \scriptsize
    \setlength{\tabcolsep}{3pt}
    \renewcommand{\arraystretch}{1.05}
    \caption{Aggregate endpoint model-probability errors and mean run-level minimum effective sample sizes for all four experiments. Robust variable selection and the Gaussian mixture use 100 runs, Gaussian factor analysis uses 20 runs, and each population-genetics data set uses ten runs. Errors are relative to the corresponding fixed-model references, and the best error values within each experiment are in bold. For interacting SMC, the effective sample size has denominator 1500 rather than the total computational budget of 10500, as described in Section~\ref{sec:popgen-surrogate}.}
    \label{tab:experiment-summary}
    \begin{tabular}{@{}llrrrr@{}}
        \toprule
        Experiment & Method & \(\NumParticles\) & \(\MSE\) & \(\Lone\) & Mean min.\ \(\ESS\) \\
        \midrule
        Robust variable selection & Standard SMC & 4000 & \(9.10\times10^{-3}\) & 0.4829 & 3522.4 \\
        & Tangent mass-stabilised SMC & 4000 & \(3.03\times10^{-5}\) & 0.0319 & 3208.3 \\
        & OER tangent mass-stabilised SMC & 4000 & \(\mathbf{2.58\times10^{-5}}\) & \textbf{0.0297} & 3254.0 \\
        \addlinespace
        Gaussian mixture & Standard SMC & 8000 & \(2.07\times10^{-4}\) & 0.1941 & 4513.9 \\
        & Tangent mass-stabilised SMC & 8000 & \(\mathbf{1.68\times10^{-4}}\) & \textbf{0.1743} & 4417.0 \\
        & OER tangent mass-stabilised SMC & 8000 & \(1.79\times10^{-4}\) & 0.1801 & 4458.7 \\
        \addlinespace
        Gaussian factor analysis & Standard SMC & 4000 & \(2.43\times10^{-3}\) & 0.1525 & 2301.0 \\
        & Tangent mass-stabilised SMC & 4000 & \(1.98\times10^{-3}\) & 0.1375 & 2301.0 \\
        & OER tangent mass-stabilised SMC & 4000 & \(\mathbf{1.80\times10^{-3}}\) & \textbf{0.1311} & 2301.0 \\
        \addlinespace
        Population genetics (2011) & Standard SMC & 10500 & \(8.2\times10^{-3}\) & 0.3093 & 5043.5 \\
        & Tangent mass-stabilised SMC & 10500 & \(6.10\times10^{-2}\) & 1.3795 & 1975.2 \\
        & OER tangent mass-stabilised SMC & 10500 & \(\mathbf{5.94\times10^{-4}}\) & \textbf{0.1197} & 5084.6 \\
        & Interacting SMC & \(7\times1500\) & \(9.2\times10^{-3}\) & 0.3977 & 768.7 \\
        \addlinespace
        Population genetics (2012) & Standard SMC & 10500 & \(2.54\times10^{-3}\) & 0.2812 & 5024.8 \\
        & Tangent mass-stabilised SMC & 10500 & \(6.17\times10^{-3}\) & 0.4788 & 3050.5 \\
        & OER tangent mass-stabilised SMC & 10500 & \(\mathbf{1.66\times10^{-3}}\) & \textbf{0.2410} & 5131.6 \\
        & Interacting SMC & \(7\times1500\) & \(3.49\times10^{-3}\) & 0.3441 & 770.7 \\
        \bottomrule
    \end{tabular}
\end{table}

\FloatBarrier

\section{Discussion}

In this paper, we develop a new framing for the problem of mass teleportation along geometric paths between transdimensional distributions and introduce an approach for stabilising the marginal model path. 
The examples show that standard geometric tempering can fail in transdimensional Monte Carlo because the marginal model path itself can be unstable, independently of within-model mixing difficulty. If an intermediate target assigns very small probability to a model that is important at the final target, a finite SMC population can lose that model before the endpoint is reached. The two-model-Gaussian and sparse-normal-means calculations isolate this path effect exactly, while the robust variable-selection experiment demonstrates its finite-particle consequence when the final maximum a posteriori model experiences particle drop-out before the final temperature.

Tangent mass stabilisation approximates the ideal KL-geometric marginal path using local model-mass information. Its practical error has two conceptually distinct components. First, local model-mass ratios must be estimated from a finite and potentially small within-model particle population. OER can be used to address this estimator variability by reusing historical weighted-particle contributions from the same model. Second, even with exact local model-mass information, Proposition~\ref{prop:dense-regime-log-odds} shows that the tangent extrapolation can differ from the ideal endpoint direction when relative log masses have non-negligible curvature.

The Gaussian-mixture, Gaussian factor-analysis, and population-genetics examples extend the comparison to increasingly structured transdimensional targets. In the factor-analysis experiment, tangent mass stabilisation substantially attenuates the intermediate depletion of the two-factor model despite similar global $\ESS$ values across all SMC variants. These experiments also reinforce that tangent mass stabilisation does not remove the need for effective transdimensional mutation. It can give accurate endpoint probabilities when the local extrapolation is reliable, but it cannot itself introduce particles into a model that is absent from the current population. OER supports particle recovery only indirectly, when archived particles contribute to estimation of the tangent-based correction, but are not injected into the active particle population. If an absent model remains represented in the archive, its estimated correction remains available when the transdimensional mutation kernel proposes a particle jump to that model, helping the proposed particle to be accepted and the model to regain probability mass. This indirect recovery mechanism was observed in the
population-genetics experiment.

Proposition \ref{prop:practical-smc-consistency} shows that tangent mass-stabilised SMC provides consistent estimators. While this result does not cover the OER estimators in Section \ref{sec:online-particle-recycling}, we expect similar consistency guarantees to follow using similar arguments to those in the proof of Proposition \ref{prop:practical-smc-consistency} combined with strong induction.
In our experiments we also use adaptive proposal kernels $\AdaptedMarkovKernel$ and adaptive resampling strategies; these are not directly covered by our consistency result, but we anticipate that similar guarantees could be obtained using the techniques of \citep{delmoral2012adaptive, 10.1214/15-AAP1113}.

It should be noted that the mass teleportation framing on an existing marginal of models might have potential to be extended to other marginal formulations that are not necessarily transdimensional. An example of such scenarios is a fixed-dimensional target distribution with strong multimodality where a partition of the state space into modal regions is possible. Treating modal region labels as an auxiliary discrete index defines regional marginal probabilities, to which the same marginal log-odds and mass-teleportation
  analysis could be applied without involving models of differing dimension.
  Whether the proposed tangent mass stabilisation approach could be applied, or some other derivation of the same constant marginal log-odds derivative framing, could be the subject of future work. There could also be research potential in developing a method that does not rely on some kind of prediction of terminal masses. 
Future work could also examine the tempered-posterior extrapolation methods of \citet{xi_extrapolation_2025} as an alternative online evidence-estimation strategy, and compare it directly with OER in terms of variance reduction, computational cost, and robustness when within-model particle counts are small.
Other future work could examine 
improved support-aware adaptation, and direct comparisons with interacting or stratified SMC schemes. The same path-design principle may also extend to regional or within-model stabilisation, where the correction acts on a coarser partition of the state space rather than only on \(\Model\).
\FloatBarrier

\section{Acknowledgements}
This research includes computations using the computational cluster Katana supported by Research Technology Services at UNSW Sydney. The authors are supported by the Australian Research Council through the Discovery Project program (DP260101134). MS additionally acknowledges support from the Australian Research Council under the grant DE250101447.

\FloatBarrier

\bibliographystyle{plainnat}
\bibliography{references}

\newpage
\appendix
\section{Proof of Lemma~\ref{lem:log-odds-energy-bound}}
\label{app:cauchyschwarzequality}
\begin{proof}
First, multiplying by the squared norm of the constant function on the unit interval gives
\begin{align*}
    \int_0^1
    \left(
    \frac{\dd}{\dd\Temperature}
    \GenericLogOdds(\Temperature)
    \right)^2
    \dd\Temperature
    &=
    \left[
    \int_0^1
    \left(
    \frac{\dd}{\dd\Temperature}
    \GenericLogOdds(\Temperature)
    \right)^2
    \dd\Temperature
    \right]
    \underbrace{
    \left[
    \int_0^1 1^2\dd\Temperature
    \right]
    }_{=1}
    \\
    &\geq
    \left[
    \int_0^1
    \frac{\dd}{\dd\Temperature}
    \GenericLogOdds(\Temperature)
    \cdot 1
    \dd\Temperature
    \right]^2,
    \qquad\text{by the Cauchy--Schwarz inequality,}
    \\
    &=
    \left[
    \GenericLogOdds(1)-\GenericLogOdds(0)
    \right]^2.
\end{align*}
The final equality follows from the fundamental theorem of calculus, using the assumed absolute continuity of \(\GenericLogOdds\). At the two endpoints,
\begin{align*}
    \GenericLogOdds(1)
    &=
    \log
    \frac{
        \Prior(\Model)\ModelEvidenceAt{\Model}{1}
    }{
        \Prior(\AltModel)\ModelEvidenceAt{\AltModel}{1}
    },
    \\
    \GenericLogOdds(0)
    &=
    \log
    \frac{
        \InitialTarget(\Model)
    }{
        \InitialTarget(\AltModel)
    }.
\end{align*}
Consequently,
\begin{equation*}
    \GenericLogOdds(1)-\GenericLogOdds(0)
    =
    \log
    \frac{
        \InitialTarget(\AltModel)
        \Prior(\Model)
        \ModelEvidenceAt{\Model}{1}
    }{
        \InitialTarget(\Model)
        \Prior(\AltModel)
        \ModelEvidenceAt{\AltModel}{1}
    },
\end{equation*}
which gives the right-hand side of~\eqref{eq:log-odds-energy-bound}.

Equality in the Cauchy--Schwarz step holds if and only if
\(\frac{\dd}{\dd\Temperature}\GenericLogOdds(\Temperature)\)
is proportional to the constant function almost everywhere. Hence equality in~\eqref{eq:log-odds-energy-bound} holds if and only if the marginal log-odds derivative is constant almost everywhere. If \(\GenericLogOdds\) is continuously differentiable, the derivative is constant throughout the interval.

It remains to verify that the optimised marginal path~\eqref{eq:ideal-marginal-path} satisfies this equality condition. Its marginal log-odds are
\begin{align*}
    \GenericLogOdds(\Temperature)
    &=
    \log
    \frac{
        \TemperedMarginalPrior(\Model)
        \ModelEvidenceAt{\Model}{1}^{\Temperature}
    }{
        \TemperedMarginalPrior(\AltModel)
        \ModelEvidenceAt{\AltModel}{1}^{\Temperature}
    }
    \\
    &=
    (1-\Temperature)
    \log
    \frac{
        \InitialTarget(\Model)
    }{
        \InitialTarget(\AltModel)
    }
    +
    \Temperature
    \log
    \frac{
        \Prior(\Model)\ModelEvidenceAt{\Model}{1}
    }{
        \Prior(\AltModel)\ModelEvidenceAt{\AltModel}{1}
    }
    \\
    &=
    (1-\Temperature)\GenericLogOdds(0)
    +
    \Temperature\GenericLogOdds(1).
\end{align*}
Differentiating gives
\begin{equation*}
    \frac{\dd}{\dd\Temperature}
    \GenericLogOdds(\Temperature)
    =
    \GenericLogOdds(1)-\GenericLogOdds(0),
\end{equation*}
which is constant in \(\Temperature\). Therefore,
\begin{align*}
    \int_0^1
    \left(
    \frac{\dd}{\dd\Temperature}
    \GenericLogOdds(\Temperature)
    \right)^2
    \dd\Temperature
    &=
    \int_0^1
    \left[
    \GenericLogOdds(1)-\GenericLogOdds(0)
    \right]^2
    \dd\Temperature
    \\
    &=
    \left[
    \Temperature
    \left(
    \GenericLogOdds(1)-\GenericLogOdds(0)
    \right)^2
    \right]_0^1
    \\
    &=
    \left[
    \GenericLogOdds(1)-\GenericLogOdds(0)
    \right]^2.
\end{align*}
Thus the optimised marginal path attains equality in~\eqref{eq:log-odds-energy-bound}.
\end{proof}
\section{Proofs of Section~\ref{sec:optimised-and-tangent-mass-stabilised-tempering}}
\label{app:proofs}
\begin{proof}[Proof of Proposition~\ref{prop:stabilising-weight-lower-bound}]
Define 
\[\LogEvidence(\Temperature)
    :=
    \log\frac{\TemperedMarginalPrior(\Model)\TemperedEvidence}{\InitialTarget(\Model)}.
\]
Since
  \[
      \LogEvidence(\Temperature)
      =
      \log\TemperedEvidence
      +
      \Temperature
      \log
      \frac{
          \Prior(\Model)
      }{
          \InitialTarget(\Model)
      },
  \]
  $\LogEvidence$ is convex, because \(\log\TemperedEvidence\) is convex and the second term is
  affine in \(\Temperature\). Hence, for
  \(0\leq\PrevTemperature<\NextTemperature\leq1\),
\[
    \LogEvidence(1)
    \geq
    \LogEvidence(\PrevTemperature)
    +
    (1-\PrevTemperature)
    \frac{
    \LogEvidence(\NextTemperature)-\LogEvidence(\PrevTemperature)
    }
    {\NextTemperature-\PrevTemperature}.
\]
Multiplying by \(\Temperature\), subtracting
  \(\LogEvidence(\Temperature)\), and exponentiating gives
  \[
  \begin{aligned}
      &\exp\left\{
          -\LogEvidence(\Temperature)
          +
          \Temperature\LogEvidence(\PrevTemperature)
          +
          \frac{
              \Temperature(1-\PrevTemperature)
          }{
              \NextTemperature-\PrevTemperature
          }
          \left[
              \LogEvidence(\NextTemperature)
              -
              \LogEvidence(\PrevTemperature)
          \right]
      \right\}\leq
      \exp\left\{
          -\LogEvidence(\Temperature)
          +
          \Temperature\LogEvidence(1)
      \right\}.
  \end{aligned}
  \]
  Using
  \[
      \frac{\TemperedMarginalPrior(\Model)}
           {\InitialTarget(\Model)}
      =
      \left[
          \frac{\Prior(\Model)}
               {\InitialTarget(\Model)}
      \right]^{\Temperature},
  \]
  the model-marginal terms cancel on both sides.  The left-hand side is
  \(\StabWeightInterval(\Temperature)\), while the right-hand side is
  \[
      \TemperedEvidence^{-1}
      \ModelEvidenceAt{\Model}{1}^{\Temperature}.
  \]
  This proves \eqref{eq:stabilising-weight-lower-bound}.
\end{proof}

  \begin{proof}[Proof of Proposition~\ref{prop:dense-regime-log-odds}]
  Define the centred standard-geometric marginal log-odds displacement by
  \begin{align}
      \LogEvidenceDiff(\Temperature)
      &:=
      \LogEvidence(\Temperature)
      -
      \AltLogEvidence(\Temperature)
      =
      \log
      \frac{
          \TemperedMarginalPrior(\Model)
          \TemperedEvidence
      }{
          \TemperedMarginalPrior(\AltModel)
          \AltTemperedEvidence
      }
      -
      \log
      \frac{
          \InitialTarget(\Model)
      }{
          \InitialTarget(\AltModel)
      }.
      \label{eq:pairwise-bridge-displacement}
  \end{align}
  Since
  \(\ModelEvidenceAt{\Model}{0}
  =\ModelEvidenceAt{\AltModel}{0}=1\) under the convention of Section~\ref{sec:tempering-transdimensional},
  this is equivalently
  \begin{equation}
      \LogEvidenceDiff(\Temperature)
      =
      \GeometricLogOdds(\Temperature)
      -
      \GeometricLogOdds(0).
      \label{eq:centred-geometric-log-odds}
  \end{equation}
  Thus \(\LogEvidenceDiff\) is centred standard-geometric log-odds.  For finite anchors
  \(0\leq\PrevTemperature<\Temperature
  \leq\NextTemperature\leq1\),
  the tangent mass-stabilised marginal log-odds satisfy
  \begin{align*}
      \log
      \frac{
          \StabilisedTarget(\Model)
      }{
          \StabilisedTarget(\AltModel)
      }
      =
      \GeometricLogOdds(0)
      +
      \Temperature
      \bigg[
          \LogEvidenceDiff(\PrevTemperature)
          +
          (1-\PrevTemperature)
          \frac{
              \LogEvidenceDiff(\NextTemperature)
              -
              \LogEvidenceDiff(\PrevTemperature)
          }{
              \NextTemperature-\PrevTemperature
          }
      \bigg].
  \end{align*}
  Taking
  \(\PrevTemperature,\NextTemperature\to\Temperature\)
  gives \eqref{eq:dense-stabilised-log-odds}.
  For the remainder of the proof, define the first-order tangent extrapolated displacement
  \begin{equation}
      \DenseLogOddsAux(\Temperature)
      :=
      \LogEvidenceDiff(\Temperature)
      +
      (1-\Temperature)
      \frac{\dd}{\dd\Temperature}
      \LogEvidenceDiff(\Temperature).
      \label{eq:dense-extrapolated-displacement}
  \end{equation}
  Differentiating \eqref{eq:dense-extrapolated-displacement} gives
  \begin{equation}
      \frac{\dd}{\dd\Temperature}
      \DenseLogOddsAux(\Temperature)
      =
      (1-\Temperature)
      \frac{\dd^2}{\dd\Temperature^2}
      \LogEvidenceDiff(\Temperature).
      \label{eq:dense-extrapolated-displacement-derivative}
  \end{equation}
  By \eqref{eq:dense-stabilised-log-odds} and \eqref{eq:centred-geometric-log-odds},
  \[
      \TangentLogOdds(\Temperature)
      =
      \GeometricLogOdds(0)
      +
      \Temperature\DenseLogOddsAux(\Temperature).
  \]
  Applying the product rule therefore gives
  \begin{align*}
      \frac{\dd}{\dd\Temperature}
      \TangentLogOdds(\Temperature)
      &=
      \DenseLogOddsAux(\Temperature)
      +
      \Temperature
      \frac{\dd}{\dd\Temperature}
      \DenseLogOddsAux(\Temperature)
      \\
      &=
      \DenseLogOddsAux(\Temperature)
      +
      \Temperature(1-\Temperature)
      \frac{\dd^2}{\dd\Temperature^2}
      \LogEvidenceDiff(\Temperature),
  \end{align*}
  Squaring and expanding gives
  \begin{align*}
      \left(
          \frac{\dd}{\dd\Temperature}
          \TangentLogOdds(\Temperature)
      \right)^2
      =
      \DenseLogOddsAux(\Temperature)^2
      +
      2\Temperature
      \DenseLogOddsAux(\Temperature)
      (1-\Temperature)
      \frac{\dd^2}{\dd\Temperature^2}
      \LogEvidenceDiff(\Temperature)
      +
      \left[
          \Temperature(1-\Temperature)
          \frac{\dd^2}{\dd\Temperature^2}
          \LogEvidenceDiff(\Temperature)
      \right]^2.
  \end{align*}
  By \eqref{eq:dense-extrapolated-displacement-derivative}, the first two
  terms satisfy
  \begin{align*}
      \frac{\dd}{\dd\Temperature}
      \left[
          \Temperature
          \DenseLogOddsAux(\Temperature)^2
      \right]
      =
      \DenseLogOddsAux(\Temperature)^2
      +
      2\Temperature
      \DenseLogOddsAux(\Temperature)
      (1-\Temperature)
      \frac{\dd^2}{\dd\Temperature^2}
      \LogEvidenceDiff(\Temperature).
  \end{align*}
  It follows that
  \begin{align*}
      \int_0^1
      \left(
          \frac{\dd}{\dd\Temperature}
          \TangentLogOdds(\Temperature)
      \right)^2
      \dd\Temperature
      =
      \left[
          \Temperature
          \DenseLogOddsAux(\Temperature)^2
      \right]_0^1
      +
      \int_0^1
      \left[
          \Temperature(1-\Temperature)
          \frac{\dd^2}{\dd\Temperature^2}
          \LogEvidenceDiff(\Temperature)
      \right]^2
      \dd\Temperature.
  \end{align*}
  At the upper endpoint,
  \begin{align*}
      \DenseLogOddsAux(1)
      &=
      \LogEvidenceDiff(1)
      \\
      &=
      \GeometricLogOdds(1)-\GeometricLogOdds(0)
      \\
      &=
      \GenericLogOdds(1)-\GenericLogOdds(0),
  \end{align*}
  where the final equality follows because all admissible paths have the
  same endpoint model marginals. The lower boundary contribution vanishes
  because it is multiplied by \(\Temperature=0\).

  Finally, \eqref{eq:centred-geometric-log-odds} gives
  \[
      \frac{\dd^2}{\dd\Temperature^2}
      \LogEvidenceDiff(\Temperature)
      =
      \frac{\dd^2}{\dd\Temperature^2}
      \GeometricLogOdds(\Temperature).
  \]
  Substitution yields
  \eqref{eq:dense-stabilised-integrated-rate}.
  \end{proof}

\input{convergence}

\section{Experiment Details}

\subsection{Temperature schedules}
\label{app:smc-configuration}

The experiments use experiment-specific temperature schedules and initial model distributions.
The robust variable-selection and Gaussian mixture model experiments use the fixed inverse-temperature sequence \(\TemperatureSeq\) in Table~\ref{tab:temperatures}.
This sequence is a skew-modified sigmoid schedule following \citet{grosse_annealing_2013}, with
\begin{equation}
    \Temperature_{\TempIndex}
    =
    \SigmoidFunction
    \left[
    -6.9
    +11.5\frac{\TempIndex-1}{\NumTemps-2}
    \right],
    \qquad
    1\leq\TempIndex<\NumTemps,
    \label{eq:fixed-temperature-schedule}
\end{equation}
and endpoints \(\Temperature_0=0\) and \(\Temperature_{\NumTemps}=1\).
Here \(\NumTemps=32\), giving 33 temperatures.

\begin{table}[!htbp]
    \centering
    \caption{Fixed inverse-temperature schedule for the robust variable-selection and Gaussian mixture model experiments. Entries are ordered from left to right and then from top to bottom.}
    \label{tab:temperatures}
    \begingroup
    \scriptsize
    \setlength{\tabcolsep}{3pt}
    \renewcommand{\arraystretch}{0.95}
    \begin{tabular}{@{}cccc@{}}
        \hline
        \(\Temperature_{0}=0.00000000\) &
        \(\Temperature_{1}=0.00100677\) &
        \(\Temperature_{2}=0.00147641\) &
        \(\Temperature_{3}=0.00216464\) \\
        \(\Temperature_{4}=0.00317268\) &
        \(\Temperature_{5}=0.00464797\) &
        \(\Temperature_{6}=0.00680457\) &
        \(\Temperature_{7}=0.00995180\) \\
        \(\Temperature_{8}=0.01453339\) &
        \(\Temperature_{9}=0.02117911\) &
        \(\Temperature_{10}=0.03076886\) &
        \(\Temperature_{11}=0.04450336\) \\
        \(\Temperature_{12}=0.06396401\) &
        \(\Temperature_{13}=0.09112296\) &
        \(\Temperature_{14}=0.12823374\) &
        \(\Temperature_{15}=0.17750650\) \\
        \(\Temperature_{16}=0.24048908\) &
        \(\Temperature_{17}=0.31720061\) &
        \(\Temperature_{18}=0.40532319\) &
        \(\Temperature_{19}=0.50000000\) \\
        \(\Temperature_{20}=0.59467681\) &
        \(\Temperature_{21}=0.68279939\) &
        \(\Temperature_{22}=0.75951092\) &
        \(\Temperature_{23}=0.82249350\) \\
        \(\Temperature_{24}=0.87176626\) &
        \(\Temperature_{25}=0.90887704\) &
        \(\Temperature_{26}=0.93603599\) &
        \(\Temperature_{27}=0.95549664\) \\
        \(\Temperature_{28}=0.96923114\) &
        \(\Temperature_{29}=0.97882089\) &
        \(\Temperature_{30}=0.98546661\) &
        \(\Temperature_{31}=0.99004820\) \\
        \(\Temperature_{32}=1.00000000\) & & & \\
        \hline
    \end{tabular}
    \endgroup
\end{table}

The Gaussian factor-analysis variants insert the midpoint of each interval in this schedule, giving 65 temperatures. Their fixed-model reference runs apply this midpoint refinement twice, equivalently dividing every original interval into four equal subintervals and giving 129 temperatures.
\begin{table}[!htbp]
      \centering
      \caption{
          Fixed inverse-temperature schedule used by the Gaussian factor-analysis
          SMC variants. Entries are ordered from left to right and then from
          top to bottom.
      }
      \label{tab:factor-analysis-variant-temperatures}
      \begingroup
      \scriptsize
      \setlength{\tabcolsep}{3pt}
      \renewcommand{\arraystretch}{0.95}
      \begin{tabular}{@{}cccc@{}}
          \hline
          \(\Temperature_{0}=0.00000000\) &
          \(\Temperature_{1}=0.00050339\) &
          \(\Temperature_{2}=0.00100677\) &
          \(\Temperature_{3}=0.00124159\) \\
          \(\Temperature_{4}=0.00147641\) &
          \(\Temperature_{5}=0.00182052\) &
          \(\Temperature_{6}=0.00216464\) &
          \(\Temperature_{7}=0.00266866\) \\
          \(\Temperature_{8}=0.00317268\) &
          \(\Temperature_{9}=0.00391032\) &
          \(\Temperature_{10}=0.00464797\) &
          \(\Temperature_{11}=0.00572627\) \\
          \(\Temperature_{12}=0.00680457\) &
          \(\Temperature_{13}=0.00837818\) &
          \(\Temperature_{14}=0.00995180\) &
          \(\Temperature_{15}=0.01224259\) \\
          \(\Temperature_{16}=0.01453339\) &
          \(\Temperature_{17}=0.01785625\) &
          \(\Temperature_{18}=0.02117911\) &
          \(\Temperature_{19}=0.02597398\) \\
          \(\Temperature_{20}=0.03076886\) &
          \(\Temperature_{21}=0.03763611\) &
          \(\Temperature_{22}=0.04450336\) &
          \(\Temperature_{23}=0.05423368\) \\
          \(\Temperature_{24}=0.06396401\) &
          \(\Temperature_{25}=0.07754349\) &
          \(\Temperature_{26}=0.09112296\) &
          \(\Temperature_{27}=0.10967835\) \\
          \(\Temperature_{28}=0.12823374\) &
          \(\Temperature_{29}=0.15287012\) &
          \(\Temperature_{30}=0.17750650\) &
          \(\Temperature_{31}=0.20899779\) \\
          \(\Temperature_{32}=0.24048908\) &
          \(\Temperature_{33}=0.27884485\) &
          \(\Temperature_{34}=0.31720061\) &
          \(\Temperature_{35}=0.36126190\) \\
          \(\Temperature_{36}=0.40532319\) &
          \(\Temperature_{37}=0.45266159\) &
          \(\Temperature_{38}=0.50000000\) &
          \(\Temperature_{39}=0.54733841\) \\
          \(\Temperature_{40}=0.59467681\) &
          \(\Temperature_{41}=0.63873810\) &
          \(\Temperature_{42}=0.68279939\) &
          \(\Temperature_{43}=0.72115515\) \\
          \(\Temperature_{44}=0.75951092\) &
          \(\Temperature_{45}=0.79100221\) &
          \(\Temperature_{46}=0.82249350\) &
          \(\Temperature_{47}=0.84712988\) \\
          \(\Temperature_{48}=0.87176626\) &
          \(\Temperature_{49}=0.89032165\) &
          \(\Temperature_{50}=0.90887704\) &
          \(\Temperature_{51}=0.92245651\) \\
          \(\Temperature_{52}=0.93603599\) &
          \(\Temperature_{53}=0.94576632\) &
          \(\Temperature_{54}=0.95549664\) &
          \(\Temperature_{55}=0.96236389\) \\
          \(\Temperature_{56}=0.96923114\) &
          \(\Temperature_{57}=0.97402602\) &
          \(\Temperature_{58}=0.97882089\) &
          \(\Temperature_{59}=0.98214375\) \\
          \(\Temperature_{60}=0.98546661\) &
          \(\Temperature_{61}=0.98775741\) &
          \(\Temperature_{62}=0.99004820\) &
          \(\Temperature_{63}=0.99502410\) \\
          \(\Temperature_{64}=1.00000000\) & & & \\
          \hline
      \end{tabular}
      \endgroup
  \end{table}

  \begin{table}[p]
      \centering
      \caption{
          Fixed inverse-temperature schedule used by the Gaussian factor-analysis
          fixed-model reference runs. Entries are ordered from left to right
          and then from top to bottom.
      }
      \label{tab:factor-analysis-reference-temperatures}
      \begingroup
      \scriptsize
      \setlength{\tabcolsep}{3pt}
      \renewcommand{\arraystretch}{0.92}
      \begin{tabular}{@{}cccc@{}}
          \hline
          \(\Temperature_{0}=0.00000000\) &
          \(\Temperature_{1}=0.00025169\) &
          \(\Temperature_{2}=0.00050339\) &
          \(\Temperature_{3}=0.00075508\) \\
          \(\Temperature_{4}=0.00100677\) &
          \(\Temperature_{5}=0.00112418\) &
          \(\Temperature_{6}=0.00124159\) &
          \(\Temperature_{7}=0.00135900\) \\
          \(\Temperature_{8}=0.00147641\) &
          \(\Temperature_{9}=0.00164847\) &
          \(\Temperature_{10}=0.00182052\) &
          \(\Temperature_{11}=0.00199258\) \\
          \(\Temperature_{12}=0.00216464\) &
          \(\Temperature_{13}=0.00241665\) &
          \(\Temperature_{14}=0.00266866\) &
          \(\Temperature_{15}=0.00292067\) \\
          \(\Temperature_{16}=0.00317268\) &
          \(\Temperature_{17}=0.00354150\) &
          \(\Temperature_{18}=0.00391032\) &
          \(\Temperature_{19}=0.00427915\) \\
          \(\Temperature_{20}=0.00464797\) &
          \(\Temperature_{21}=0.00518712\) &
          \(\Temperature_{22}=0.00572627\) &
          \(\Temperature_{23}=0.00626542\) \\
          \(\Temperature_{24}=0.00680457\) &
          \(\Temperature_{25}=0.00759138\) &
          \(\Temperature_{26}=0.00837818\) &
          \(\Temperature_{27}=0.00916499\) \\
          \(\Temperature_{28}=0.00995180\) &
          \(\Temperature_{29}=0.01109720\) &
          \(\Temperature_{30}=0.01224259\) &
          \(\Temperature_{31}=0.01338799\) \\
          \(\Temperature_{32}=0.01453339\) &
          \(\Temperature_{33}=0.01619482\) &
          \(\Temperature_{34}=0.01785625\) &
          \(\Temperature_{35}=0.01951768\) \\
          \(\Temperature_{36}=0.02117911\) &
          \(\Temperature_{37}=0.02357655\) &
          \(\Temperature_{38}=0.02597398\) &
          \(\Temperature_{39}=0.02837142\) \\
          \(\Temperature_{40}=0.03076886\) &
          \(\Temperature_{41}=0.03420248\) &
          \(\Temperature_{42}=0.03763611\) &
          \(\Temperature_{43}=0.04106973\) \\
          \(\Temperature_{44}=0.04450336\) &
          \(\Temperature_{45}=0.04936852\) &
          \(\Temperature_{46}=0.05423368\) &
          \(\Temperature_{47}=0.05909885\) \\
          \(\Temperature_{48}=0.06396401\) &
          \(\Temperature_{49}=0.07075375\) &
          \(\Temperature_{50}=0.07754349\) &
          \(\Temperature_{51}=0.08433322\) \\
          \(\Temperature_{52}=0.09112296\) &
          \(\Temperature_{53}=0.10040066\) &
          \(\Temperature_{54}=0.10967835\) &
          \(\Temperature_{55}=0.11895604\) \\
          \(\Temperature_{56}=0.12823374\) &
          \(\Temperature_{57}=0.14055193\) &
          \(\Temperature_{58}=0.15287012\) &
          \(\Temperature_{59}=0.16518831\) \\
          \(\Temperature_{60}=0.17750650\) &
          \(\Temperature_{61}=0.19325215\) &
          \(\Temperature_{62}=0.20899779\) &
          \(\Temperature_{63}=0.22474344\) \\
          \(\Temperature_{64}=0.24048908\) &
          \(\Temperature_{65}=0.25966697\) &
          \(\Temperature_{66}=0.27884485\) &
          \(\Temperature_{67}=0.29802273\) \\
          \(\Temperature_{68}=0.31720061\) &
          \(\Temperature_{69}=0.33923126\) &
          \(\Temperature_{70}=0.36126190\) &
          \(\Temperature_{71}=0.38329255\) \\
          \(\Temperature_{72}=0.40532319\) &
          \(\Temperature_{73}=0.42899239\) &
          \(\Temperature_{74}=0.45266159\) &
          \(\Temperature_{75}=0.47633080\) \\
          \(\Temperature_{76}=0.50000000\) &
          \(\Temperature_{77}=0.52366920\) &
          \(\Temperature_{78}=0.54733841\) &
          \(\Temperature_{79}=0.57100761\) \\
          \(\Temperature_{80}=0.59467681\) &
          \(\Temperature_{81}=0.61670745\) &
          \(\Temperature_{82}=0.63873810\) &
          \(\Temperature_{83}=0.66076874\) \\
          \(\Temperature_{84}=0.68279939\) &
          \(\Temperature_{85}=0.70197727\) &
          \(\Temperature_{86}=0.72115515\) &
          \(\Temperature_{87}=0.74033303\) \\
          \(\Temperature_{88}=0.75951092\) &
          \(\Temperature_{89}=0.77525656\) &
          \(\Temperature_{90}=0.79100221\) &
          \(\Temperature_{91}=0.80674785\) \\
          \(\Temperature_{92}=0.82249350\) &
          \(\Temperature_{93}=0.83481169\) &
          \(\Temperature_{94}=0.84712988\) &
          \(\Temperature_{95}=0.85944807\) \\
          \(\Temperature_{96}=0.87176626\) &
          \(\Temperature_{97}=0.88104396\) &
          \(\Temperature_{98}=0.89032165\) &
          \(\Temperature_{99}=0.89959934\) \\
          \(\Temperature_{100}=0.90887704\) &
          \(\Temperature_{101}=0.91566678\) &
          \(\Temperature_{102}=0.92245651\) &
          \(\Temperature_{103}=0.92924625\) \\
          \(\Temperature_{104}=0.93603599\) &
          \(\Temperature_{105}=0.94090115\) &
          \(\Temperature_{106}=0.94576632\) &
          \(\Temperature_{107}=0.95063148\) \\
          \(\Temperature_{108}=0.95549664\) &
          \(\Temperature_{109}=0.95893027\) &
          \(\Temperature_{110}=0.96236389\) &
          \(\Temperature_{111}=0.96579752\) \\
          \(\Temperature_{112}=0.96923114\) &
          \(\Temperature_{113}=0.97162858\) &
          \(\Temperature_{114}=0.97402602\) &
          \(\Temperature_{115}=0.97642345\) \\
          \(\Temperature_{116}=0.97882089\) &
          \(\Temperature_{117}=0.98048232\) &
          \(\Temperature_{118}=0.98214375\) &
          \(\Temperature_{119}=0.98380518\) \\
          \(\Temperature_{120}=0.98546661\) &
          \(\Temperature_{121}=0.98661201\) &
          \(\Temperature_{122}=0.98775741\) &
          \(\Temperature_{123}=0.98890280\) \\
          \(\Temperature_{124}=0.99004820\) &
          \(\Temperature_{125}=0.99253615\) &
          \(\Temperature_{126}=0.99502410\) &
          \(\Temperature_{127}=0.99751205\) \\
          \(\Temperature_{128}=1.00000000\) & & & \\
          \hline
      \end{tabular}
      \endgroup
  \end{table}

The fixed-schedule population-genetics variants use a 1201-temperature schedule.
The first 1200 transitions are linear from \(\Temperature=0\) to \(\Temperature=1\), followed by 300 final mutation cycles at the target density.
All all-models-at-once SMC variants use \(\NumParticles=10500\), prior model initialisation, ten sampler seeds per generated data set, and the same affine transport reversible-jump kernel.
The interacting SMC run uses seven restricted samplers with 1500 particles each, initially one per value of \(\Model\), expands at transition 1000, and combines after transition 1200 before the 300 final mutation cycles.
Systematic resampling is triggered below half the particle count of the active all-models-at-once or restricted sampler.
Three mutation sweeps are applied at every fixed or accepted adaptive transition and during each of the 300 terminal mutation cycles.
The fixed-model references use five fixed-model seeds for each \(\Model\in\ModelSet\) at the same particle count.

\subsection{Gaussian Mixture Data-Generating Parameters}
\label{app:gmm-data-generating-parameters}

\begin{table}[!htbp]
    \centering
    \caption{Data-generating parameters for the Gaussian mixture model experiment.}
    \label{tab:gmm-data-generating-parameters}
    \begin{tabular}{c|rrr}
        \hline
        Component & Weight & Mean & Standard deviation \\
        \hline
        1 & 0.23309520 & -15.21045353 & 4.06946001 \\
        2 & 0.09750808 & 2.79749701 & 1.00167973 \\
        3 & 0.05086249 & 6.35194559 & 7.10665572 \\
        4 & 0.29926440 & 7.20490296 & 6.50309509 \\
        5 & 0.14797761 & 8.37028272 & 6.24619806 \\
        6 & 0.17129221 & 10.53314714 & 17.57288374 \\
        \hline
    \end{tabular}
\end{table}

\begin{figure}[!htbp]
    \centering
    \includegraphics[width=\textwidth]{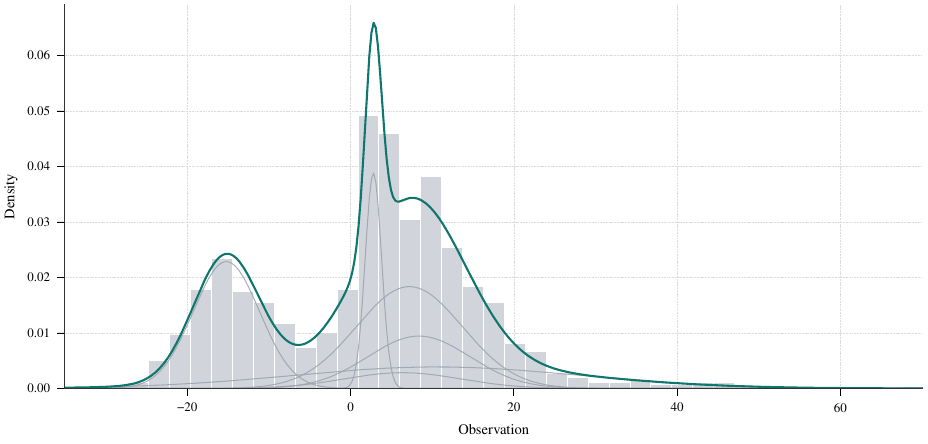}
    \caption{Histogram of the data used in the Gaussian mixture model experiment, with the data-generating component densities and total density overlaid.}
    \label{fig:gmm-data-hist}
\end{figure}

\FloatBarrier

\section{Additional Experimental Results}
\label{app:additional_expe}
\input{experiment_detailed_tables}

\newpage
\input{experiment_mutation_kernels}

\end{document}

%% file: macros/macros.tex
\newcommand{\R}{\mathbb{R}}

\newcommand{\Prob}{\mathbb{P}}
\newcommand{\Expect}{\mathbb{E}}

\newcommand{\Indicator}{\mathbf{1}}

\newcommand{\StateSpace}{\mathcal{X}}
\newcommand{\ModelSet}{\mathcal{M}}
\newcommand{\Model}{m}
\newcommand{\AltModel}{m'}
\newcommand{\ModelDim}{d_{\Model}}
\newcommand{\Dimension}{d}
\newcommand{\ParamSpace}{\Theta_{\Model}}

\newcommand{\Param}{\theta_{\Model}}
\newcommand{\AltParam}{\theta_{\AltModel}}
\newcommand{\ParamForModel}[1]{\theta_{\Model=#1}}
\newcommand{\EgTargetScale}{\varsigma}

\newcommand{\StateValue}{x}

\newcommand{\Data}{\mathbf{y}}

\newcommand{\DataDim}{n}
\newcommand{\DataEntry}{Y_i}
\newcommand{\MeanVector}{\theta}
\newcommand{\MeanEntry}{\MeanVector_i}

\newcommand{\Target}{\pi}
\newcommand{\Untarget}{\eta}
\newcommand{\Prior}{p}

\newcommand{\FinalUntarget}{\Untarget_1}
\newcommand{\InitialTarget}{\Target_0}
\newcommand{\FinalTarget}{\Target_1}
\newcommand{\TemperedMarginalPriorAt}[1]{\Prior_{#1}}
\newcommand{\TemperedMarginalPrior}{\TemperedMarginalPriorAt{\Temperature}}
\newcommand{\TemperedTarget}{\Target_{\Temperature}}

\newcommand{\IdealMarginalTargetAt}[1]{\Target^{\mathrm{opt}}_{#1}}
\newcommand{\IdealMarginalTarget}{\IdealMarginalTargetAt{\Temperature}}
\newcommand{\StabWeightRoot}{\mathcal{W}}
\newcommand{\StabWeight}{\StabWeightRoot_{\Model}}
\newcommand{\StabilisedTarget}{\Target^{\StabWeightRoot}_{\Temperature}}
\newcommand{\StabilisedTargetAt}{\Target^{\StabWeightRoot}_{\Temperature_{\TempIndex}}}
\newcommand{\PreviousStabilisedTargetAt}{\Target^{\StabWeightRoot}_{\Temperature_{\TempIndex-1}}}

\newcommand{\TemperedUntarget}{\Untarget_{\Temperature}}
\newcommand{\UntargetAt}[1]{\Untarget_{#1}}
\newcommand{\Evidence}{Z}
\newcommand{\ModelEvidence}{\Evidence_{\Model}}
\newcommand{\AltModelEvidence}{\Evidence_{\AltModel}}
\newcommand{\TemperedEvidence}{\Evidence_{\Model}(\Temperature)}
\newcommand{\AltTemperedEvidence}{\Evidence_{\AltModel}(\Temperature)}

\newcommand{\ModelEvidenceAt}[2]{\Evidence_{#1}(#2)}
\newcommand{\ModelEvidenceEstimateAt}[2]{\Evidence_{#1}^{\NumParticles}(#2)}
\newcommand{\EvidenceRatioEstimate}{\widehat{R}_{\TempIndex,\Model}^{\NumParticles}}

\newcommand{\Likelihood}{p(\Data\given\Model,\Param)}
\newcommand{\GMMLikelihood}{p} 

\newcommand{\Temperature}{\beta}
\newcommand{\PrevTemperature}{l}
\newcommand{\NextTemperature}{u}
\newcommand{\SecantLowerAt}{l_{\TempIndex}}
\newcommand{\SecantUpperAt}{u_{\TempIndex}}
\newcommand{\PreviousSecantLowerAt}{l_{\TempIndex-1}}
\newcommand{\PreviousSecantUpperAt}{u_{\TempIndex-1}}

\newcommand{\RequiredProbeTemperature}{a}
\newcommand{\CurrentTemperature}{\Temperature_{\TempIndex}}
\newcommand{\PreviousTemperature}{\Temperature_{\TempIndex-1}}

\newcommand{\TempIndex}{t}
\newcommand{\NumTemps}{T}
\newcommand{\TemperatureSeq}{\{\Temperature_{\TempIndex}\}_{\TempIndex=0}^{\NumTemps}}

\newcommand{\GenericPath}{q}

\newcommand{\GeometricLogOdds}{\ell_{\Model,\AltModel}^{\mathrm{geo}}}
\newcommand{\OptimisedLogOdds}{\ell_{\Model,\AltModel}^{\mathrm{opt}}}
\newcommand{\TangentLogOdds}{\ell_{\Model,\AltModel}^{\mathrm{tan}}}
\newcommand{\GenericLogOdds}{\ell_{\Model,\AltModel}^{\GenericPath}}

\newcommand{\LogEvBase}{\zeta}
\newcommand{\LogEvidence}{\LogEvBase_{\Model}}
\newcommand{\AltLogEvidence}{\LogEvBase_{\AltModel}}
\newcommand{\LogEvidenceDiff}{\LogEvBase_{\Model,\AltModel}} 
\newcommand{\DenseLogOddsAux}{\LogEvBase_{\Model,\AltModel}^{\mathrm{tan}}} 
\newcommand{\AltStabWeight}{\StabWeightRoot_{\AltModel}}
\newcommand{\StabWeightInterval}{\StabWeightRoot_{\Model}^{(\PrevTemperature,\NextTemperature)}}
\newcommand{\StabWeightIntervalFor}[4]{\StabWeightRoot_{#1}^{(#3,#4)}(#2)}

\newcommand{\StabWeightIntervalEstimateFor}[4]{\StabWeightRoot_{#1}^{\NumParticles,(#3,#4)}(#2)}

\newcommand{\KL}{D_{\mathrm{KL}}}
\newcommand{\ProbMeasures}{\mathcal{P}}
\newcommand{\ModelMeasure}{r}
\newcommand{\ConditionalMeasure}{q}
\newcommand{\BoundedFunctions}{\mathcal{B}_{b}(\StateSpace)}
\newcommand{\SupNorm}[1]{\left\lVert #1 \right\rVert_{\infty}}

\newcommand{\ConvergesProb}{\overset{\Prob}{\longrightarrow}}

\newcommand{\NumParticles}{N}
\newcommand{\ParticleIndex}{i}

\newcommand{\ParticleState}{(\Model,\Param)}
\newcommand{\VectorParticle}{\mathbf{x}}
\newcommand{\ParticleAt}{\VectorParticle_{\TempIndex}^{(\ParticleIndex)}}
\newcommand{\InitialParticleAt}{\VectorParticle_{0}^{(\ParticleIndex)}}
\newcommand{\FinalParticleAt}{\VectorParticle_{\NumTemps}^{(\ParticleIndex)}}
\newcommand{\PreviousParticleAt}{\VectorParticle_{\TempIndex-1}^{(\ParticleIndex)}}
\newcommand{\PreviousParamFor}[1]{\theta_{\TempIndex-1}^{(#1)}}
\newcommand{\ResampledParticleAt}{\widetilde{\VectorParticle}_{\TempIndex-1}^{(\ParticleIndex)}}
\newcommand{\ParticleWeight}{W_{\TempIndex}^{(\ParticleIndex)}}
\newcommand{\InitialParticleWeight}{W_{0}^{(\ParticleIndex)}}
\newcommand{\NormalisedWeight}{\overline{W}_{\TempIndex}^{(\ParticleIndex)}}
\newcommand{\NormalisedWeightFor}[1]{\overline{W}_{\TempIndex}^{(#1)}}

\newcommand{\WeightFunction}{w_{\TempIndex}}
\newcommand{\WeightFunctionEstimate}{w_{\TempIndex}^{\NumParticles}}

\newcommand{\ESS}{\mathrm{ESS}}

\newcommand{\ParticleModelFor}[1]{\Model^{(#1)}}

\newcommand{\RecyclingArchive}{\mathcal{A}}
\newcommand{\RecyclingArchiveAt}{\RecyclingArchive_{\TempIndex}^{\NumParticles}}
\newcommand{\ArchiveIndex}{r}
\newcommand{\RecyclingIndexSetAt}{\mathcal{A}_{\TempIndex,\Model}^{+}}
\newcommand{\ArchiveTemperatureAt}{\Temperature_{\ArchiveIndex}}
\newcommand{\ArchiveModelParticleAt}{\theta_{\ArchiveIndex,\Model}^{(\ParticleIndex)}}
\newcommand{\ArchiveModelParticleCount}{N_{\ArchiveIndex,\Model}}
\newcommand{\ArchiveParticleWeightFor}[1]{\omega_{\ArchiveIndex}^{(#1)}}
\newcommand{\ArchiveParticleWeightAt}{\ArchiveParticleWeightFor{\ParticleIndex}}
\newcommand{\ArchiveModelNormalisedWeightAt}{\overline{\omega}_{\ArchiveIndex,\Model}^{(\ParticleIndex)}}
\newcommand{\RecyclingComponentCount}{K_{\TempIndex,\Model}}
\newcommand{\ExactRecyclingProposal}{q_{\TempIndex,\Model}}
\newcommand{\RecyclingProposal}{\widehat{q}_{\TempIndex,\Model}^{\NumParticles}}

\newcommand{\IdealRecycledEvidenceEstimateAt}[1]{\widetilde{\Evidence}_{\TempIndex,\Model}^{\mathrm{OER}}(#1)}
\newcommand{\RecycledEvidenceEstimateAt}[1]{\widehat{\Evidence}_{\TempIndex,\Model}^{\mathrm{OER}}(#1)}

\newcommand{\RecycledRatioEstimateInterval}[2]{\widehat{R}_{\TempIndex,\Model}^{\mathrm{OER}}(#1,#2)}

\newcommand{\MutationIndex}{r}
\newcommand{\MSE}{\mathrm{MSE}}
\newcommand{\Lone}{\ell^1}
\newcommand{\RobustVSModelOfInterest}{(1,0,1,1)}
\newcommand{\RobustObservationIndex}{i}
\newcommand{\RobustCoeffIndex}{j}
\newcommand{\RobustResponse}{Y_{\RobustObservationIndex}}
\newcommand{\RobustCovariate}[1]{X_{\RobustObservationIndex,#1}}
\newcommand{\RobustCoeff}[1]{\theta_{#1}}
\newcommand{\RobustNoise}{\epsilon_{\RobustObservationIndex}}
\newcommand{\RobustResidual}{r_{\RobustObservationIndex}}
\newcommand{\RobustInclusion}[1]{\Model_{#1}}
\newcommand{\FAObservationIndex}{r}
\newcommand{\FAObservationFor}[1]{\mathbf{Y}_{#1}}
\newcommand{\FALoadings}{\Lambda_{\Model}}
\newcommand{\FALoadingFor}[2]{\lambda_{#1,#2}}
\newcommand{\FAUniquenessMatrix}{\Psi}
\newcommand{\FAUniquenessFor}[1]{\psi_{#1}}
\newcommand{\FACovariance}{\Omega_{\Model}}
\newcommand{\InverseGamma}{\mathrm{Inv\mbox{-}Gamma}}
\newcommand{\ComponentIndex}{c}

\newcommand{\GMMComponent}{\ComponentIndex}
\newcommand{\GMMWeights}{\mathbf{p}_{\Model}}
\newcommand{\GMMWeightFor}[1]{p_{#1}}
\newcommand{\GMMWeight}{\GMMWeightFor{\GMMComponent}}
\newcommand{\GMMMeans}{\boldsymbol{\mu}_{\Model}}
\newcommand{\GMMMean}{\mu_{\GMMComponent}}
\newcommand{\GMMUnitMeans}{\boldsymbol{\mu}_{\Model}^{\mathcal{U}}}
\newcommand{\GMMScales}{\boldsymbol{\sigma}_{\Model}}
\newcommand{\GMMScaleFor}[1]{\sigma_{#1}}
\newcommand{\GMMScale}{\GMMScaleFor{\GMMComponent}}
\newcommand{\GMMSpacing}{\boldsymbol{\nu}_{\Model}}
\newcommand{\GMMTrueModel}{6}
\newcommand{\EmpiricalMeasure}{\mu_{\TempIndex}^{\NumParticles}}
\newcommand{\PreviousEmpiricalMeasure}{\mu_{\TempIndex-1}^{\NumParticles}}

\newcommand{\TestFunction}{\varphi}

\newcommand{\MarkovKernel}{M_{\TempIndex}}
\newcommand{\NumMutations}{R}

\newcommand{\TargetMean}{\mu_{1,\Model}}
\newcommand{\ReferenceMean}{\mu_{0,\Model}}
\newcommand{\MeanDifference}{\Delta\mu_{\Model}}

\newcommand{\TargetCovariance}{\Sigma_{1,\Model}}
\newcommand{\ReferenceCovariance}{\Sigma_{0,\Model}}
\newcommand{\TemperedCovariance}{\Sigma_{\Temperature,\Model}}
\newcommand{\IdentityMatrix}{I}

\newcommand{\SNMSlabSd}{\sigma_p}
\newcommand{\SNMZeroProb}{w}
\newcommand{\SNMModel}{\Model}
\newcommand{\SNMModelEntry}{\SNMModel_{\CoordinateIndex}}

\newcommand{\SNMFullModel}{\mathbf{1}}

\newcommand{\DiracZero}{\delta_0}
\newcommand{\CoordinateIndex}{i}

\newcommand{\PopGenIndividual}{a}
\newcommand{\PopGenLocus}{b}
\newcommand{\PopGenAlleleCopy}{h}
\newcommand{\PopGenPopulation}{\ComponentIndex}
\newcommand{\PopGenNumIndividuals}{n_{\mathrm{ind}}}
\newcommand{\PopGenNumLoci}{n_{\mathrm{loc}}}
\newcommand{\PopGenPloidy}{n_{\mathrm{ploidy}}}
\newcommand{\PopGenAllele}{Y_{\PopGenIndividual,\PopGenLocus,\PopGenAlleleCopy}}
\newcommand{\PopGenAllocation}{\mathsf{Z}_{\PopGenIndividual,\PopGenLocus,\PopGenAlleleCopy}}
\newcommand{\PopGenAlleleProb}{p}
\newcommand{\PopGenAlleleLogit}{\vartheta^{\mathrm{PG}}}
\newcommand{\PopGenParam}{(\PopGenAlleleLogit,\PopGenAllocation)}
\newcommand{\PopGenReferenceProb}{\Target_{\mathrm{ref}}(\Model\given\Data)}

\newcommand{\Normal}{\mathcal{N}}
\newcommand{\Dirichlet}{\mathrm{Dirichlet}}
\newcommand{\HalfNormal}{\mathrm{HalfNormal}}

\newcommand{\BetaDistribution}{\mathrm{Beta}}
\newcommand{\SigmoidFunction}{\mathrm{Sigmoid}}
\newcommand{\dd}{\mathrm{d}}
\newcommand{\given}{\,|\,}

\newcommand{\argmin}{\operatorname*{arg\,min}}

\newcommand{\DiracMeasure}{\delta}

\newcommand{\AdaptedMarkovKernel}{M_{\TempIndex}^{\NumParticles}}
\newcommand{\WeightedEmpiricalMeasureCurrent}{\widehat{\mu}_{\TempIndex}^{\NumParticles,\mathrm{w}}}
\newcommand{\ResampledEmpiricalMeasureCurrent}{\widehat{\mu}_{\TempIndex}^{\NumParticles,\mathrm{r}}}
\newcommand{\InitialEmpiricalMeasure}{\mu_{0}^{\NumParticles}}

\newcommand{\MutationSigmaField}{\mathcal{G}_{\TempIndex}^{\NumParticles}}
\newcommand{\ModelIndicator}{\Indicator_{\{\cdot=\Model\}}}

\newcommand{\ReferenceCoordinate}{z}
\newcommand{\AltReferenceCoordinate}{z'}
\newcommand{\AuxiliaryVariable}{u}
\newcommand{\ReverseAuxiliaryVariable}{u'}
\newcommand{\ReferenceDensity}{\mathsf{n}}
\newcommand{\ModelProposalProbFor}[2]{\mathsf{q}^{\mathrm{model}}_{#1\to #2}}

\newcommand{\AcceptanceProbability}{\alpha}

\newcommand{\AbsoluteDeterminant}[1]{\left|\det #1\right|}
\newcommand{\Transpose}{\mathsf{T}}

\newcommand{\MutationTargetAt}{\Target_{\Temperature_{\TempIndex}}^{\mathrm{alg}}}
\newcommand{\ProposedStateValue}{\StateValue'}
\newcommand{\KernelComponentLabel}{\mathsf{a}}
\newcommand{\KernelComponent}[1]{K_{\TempIndex,#1}}
\newcommand{\KernelProposal}[1]{Q_{\TempIndex,#1}}
\newcommand{\KernelAcceptanceProbability}[1]{\operatorname{acc}_{\TempIndex,#1}}
\newcommand{\KernelModelProposalMassFor}[1]{\widehat{\varpi}_{\TempIndex,#1}^{\NumParticles}}
\newcommand{\KernelModelProposalMass}{\KernelModelProposalMassFor{\Model}}
\newcommand{\AltParticleIndex}{i'}
\newcommand{\KernelConditionalWeightFor}[1]{\overline{W}_{\TempIndex,\Model}^{(#1)}}
\newcommand{\KernelConditionalWeight}{\KernelConditionalWeightFor{\ParticleIndex}}
\newcommand{\KernelLocationFor}[1]{\widehat{\mu}_{\TempIndex,#1}^{\NumParticles,\mathrm{aff}}}
\newcommand{\KernelLocation}{\KernelLocationFor{\Model}}
\newcommand{\KernelCovariance}{\widehat{\Sigma}_{\TempIndex,\Model}^{\NumParticles,\mathrm{aff}}}
\newcommand{\KernelCholeskyFor}[1]{\widehat{\mathsf{L}}_{\TempIndex,#1}^{\NumParticles,\mathrm{aff}}}
\newcommand{\KernelCholesky}{\KernelCholeskyFor{\Model}}
\newcommand{\ActiveCoordinateSetFor}[1]{\mathcal{I}_{#1}}
\newcommand{\RobustSelectedCoordinate}{c_{\theta}}
\newcommand{\CoordinateBasisVectorFor}[1]{\mathbf{e}_{#1}}
\newcommand{\UniformDistribution}{\mathrm{Unif}}
\newcommand{\ProposalNoise}{\varepsilon}
\newcommand{\VectorProposalNoiseFor}[1]{\boldsymbol{\varepsilon}_{#1}}
\newcommand{\SimplexValue}{\boldsymbol{\xi}}
\newcommand{\ProposedSimplexValue}{\boldsymbol{\xi}^{\star}}
\newcommand{\SimplexCoordinate}{\mathbf{r}}
\newcommand{\ProposedSimplexCoordinate}{\mathbf{r}^{\star}}
\newcommand{\SimplexCoordinateIndex}{k}
\newcommand{\SimplexCoordinateEntryFor}[1]{r_{#1}}
\newcommand{\SimplexEntryFor}[1]{\xi^{#1}}
\newcommand{\ProposedSimplexEntryFor}[1]{\xi^{#1,\star}}
\newcommand{\SoftmaxFunction}{\operatorname{softmax}}
\newcommand{\SimplexChart}[1]{\operatorname{clr}_{#1}}
\newcommand{\SimplexInverseChart}[1]{\operatorname{clr}_{#1}^{-1}}
\newcommand{\SimplexInverseLogJacobian}[1]{\operatorname{ljac}_{#1}^{\mathrm{clr}}}
\newcommand{\GMMAdjacentComponent}{\GMMComponent+1}
\newcommand{\GMMSpacingIntervalIndex}{c_{\nu}}
\newcommand{\GMMSplitFraction}{U}
\newcommand{\GMMWeightSplitFraction}{U_{p}}
\newcommand{\GMMSpacingSplitLocation}{U_{\nu}}
\newcommand{\GMMWeightCoordinate}{\mathbf{r}_{p}}
\newcommand{\GMMSpacingCoordinate}{\mathbf{r}_{\nu}}
\newcommand{\GMMLogScaleProposalDensity}{g_{\sigma}^{\mathrm{GMM}}}

\newcommand{\KernelGMMWeight}{\KernelComponent{\mathrm{weight}}}
\newcommand{\KernelGMMSpacing}{\KernelComponent{\mathrm{spacing}}}
\newcommand{\KernelGMMScale}{\KernelComponent{\mathrm{scale}}}
\newcommand{\KernelWithin}{\KernelComponent{\mathrm{within}}}
\newcommand{\KernelBetween}{\KernelComponent{\mathrm{between}}}
\newcommand{\KernelAffineWithin}{\KernelComponent{\mathrm{affine\mbox{-}within}}}
\newcommand{\KernelAffineRJ}{\KernelComponent{\mathrm{affine\mbox{-}RJ}}}
\newcommand{\KernelAllocation}{\KernelComponent{\mathrm{allocation}}}
\newcommand{\KernelAllele}{\KernelComponent{\mathrm{allele}}}
\newcommand{\KernelTransport}{\KernelComponent{\mathrm{transport}}}

\newcommand{\KernelRJ}{\KernelComponent{\mathrm{RJ}}}
\newcommand{\KernelSimplexPairProposal}{\KernelProposal{\mathrm{simplex}}}
\newcommand{\KernelRJProposal}{\KernelProposal{\mathrm{RJ}}}
\newcommand{\KernelAffineWithinProposal}{\KernelProposal{\mathrm{affine\mbox{-}within}}}
\newcommand{\KernelAffineRJProposal}{\KernelProposal{\mathrm{affine\mbox{-}RJ}}}
\newcommand{\KernelAllocationProposal}{\KernelProposal{\mathrm{allocation}}}
\newcommand{\PopGenAffineNoise}{\VectorProposalNoiseFor{\mathrm{affine}}}

\newcommand{\PopGenAlleleProbFor}[2]{\PopGenAlleleProb_{#1,#2}}
\newcommand{\PopGenAlleleLogitFor}[2]{\PopGenAlleleLogit_{#1,#2}}
\newcommand{\PopGenAlleleCountFor}[3]{n_{#1,#2,#3}}

\newcommand{\GenericModelMassAt}[2]{\mathcal{Z}_{#1}(#2)}

\newcommand{\GenericModelMassEstimateAt}[2]{\mathcal{Z}_{#1}^{\NumParticles}(#2)}

\newcommand{\PathModelMassAt}[2]{%
    \ifGenericPathFormulation
        \GenericModelMassAt{#1}{#2}%
    \else
        \ModelEvidenceAt{#1}{#2}%
    \fi
}
\newcommand{\PathModelMassEstimateAt}[2]{%
    \ifGenericPathFormulation
        \GenericModelMassEstimateAt{#1}{#2}%
    \else
        \ModelEvidenceEstimateAt{#1}{#2}%
    \fi
}
\newcommand{\PathUntargetAtFor}[3]{%
    \ifGenericPathFormulation
        \UntargetAt{#1}(#2,#3)%
    \else
        \UntargetAt{#1}(#3\given#2)%
    \fi
}

%% file: convergence.tex
\section{Consistency Proof}
\label{app:practical-smc-consistency-proof}
This appendix proves Proposition~\ref{prop:practical-smc-consistency} for the tangent mass-stabilised sampler in Algorithm~\ref{alg:tangent-ms-smc}, with a fixed deterministic temperature sequence and fixed local-anchor sequence  in \eqref{eq:estimated-stabilising-weight} satisfying \(\PreviousTemperature\leq\SecantLowerAt<\CurrentTemperature\leq\SecantUpperAt\leq1\).

Following Algorithm~\ref{alg:tangent-ms-smc}, at time \(\TempIndex\), let
\[
    \PreviousEmpiricalMeasure
    =
    \frac{1}{\NumParticles}
    \sum_{\ParticleIndex=1}^{\NumParticles}
    \DiracMeasure_{\PreviousParticleAt}
\]
be the empirical measure after mutation at the previous temperature.
The importance weighted and resampled empirical measures are
\begin{align*}
    \WeightedEmpiricalMeasureCurrent
    &=\sum_{\ParticleIndex=1}^{\NumParticles} \NormalisedWeight\DiracMeasure_{\PreviousParticleAt} = \sum_{\ParticleIndex=1}^{\NumParticles} \frac{\ParticleWeight}{\sum_{j=1}^N W_t^{(j)}}\DiracMeasure_{\PreviousParticleAt}
    \\
    \ResampledEmpiricalMeasureCurrent
    &=
    \frac{1}{\NumParticles}
    \sum_{\ParticleIndex=1}^{\NumParticles}
    \DiracMeasure_{\ResampledParticleAt}.
\end{align*}
The exact and estimated incremental potentials are \(\WeightFunction\) and \(\WeightFunctionEstimate\), defined in \eqref{eq:stabilised-incremental-potential} and \eqref{eq:practical-incremental-potential}.
For any bounded measurable function \(\TestFunction\in\BoundedFunctions\), we write $\pi_{\beta_{t-1}}^{\mathcal{W}}(\TestFunction) := \int \TestFunction(\Model, \Param) \pi_{\beta_{t-1}}^{\mathcal{W}}(\Model, \Param)\dd(\Model, \Param)$,  $\PreviousEmpiricalMeasure(\TestFunction) := \frac{1}{\NumParticles}
    \sum_{\ParticleIndex=1}^{\NumParticles}
    \TestFunction(\PreviousParticleAt)$ and similarly for $\WeightedEmpiricalMeasureCurrent,\ResampledEmpiricalMeasureCurrent $.

We recall that the mutation kernels used in Algorithm \ref{alg:tangent-ms-smc} are Markov kernels which leave $\MutationTargetAt$ invariant. In particular, let \(\ProposedStateValue=(\AltModel,\AltParam)\) be the current state of the particle and \(\StateValue=\ParticleState\) a new state obtained from proposal \(Q_t(\StateValue,\ProposedStateValue)\). The new state is accepted with probability
\begin{equation*}
    \AcceptanceProbability^N_t
    (\StateValue,\ProposedStateValue)
    =
    1\wedge
    \frac{
        \MutationTargetAt(\ProposedStateValue)
        Q_t(\ProposedStateValue,\StateValue)
    }{
        \MutationTargetAt(\StateValue)
        Q_t(\StateValue,\ProposedStateValue)
    }.
\end{equation*}
As the target $\MutationTargetAt$ involves the estimated stabilising weights, the resulting mutation kernel $\AdaptedMarkovKernel$ depends on the particle system and can be written as
\begin{equation*}
\AdaptedMarkovKernel(\StateValue,\dd \ProposedStateValue) = Q_t(\StateValue, \ProposedStateValue)\AcceptanceProbability^N_t
    (\StateValue,\ProposedStateValue)\dd \ProposedStateValue + \left[1-\int_\StateSpace  Q_t(\StateValue,\dd z)\AcceptanceProbability^N_t
    (\StateValue,z)\right]\DiracMeasure_{\StateValue}(\dd \ProposedStateValue).
\end{equation*}

We denote by $\MarkovKernel$ the Markov kernel of the idealised algorithm which uses proposal $Q_t$ but leaves invariant the idealised stabilised distribution $\pi^\mathcal{W}_{\beta_{t}}$ using the exact stabilising weights~\eqref{eq:stabilising-weight}. In this case the acceptance probability is 
\begin{equation*}
    \AcceptanceProbability_t
    (\StateValue,\ProposedStateValue)
    =
    1\wedge
    \frac{
        \pi^\mathcal{W}_{\beta_{t}}(\ProposedStateValue)
        Q_t(\ProposedStateValue,\StateValue)
    }{
        \pi^\mathcal{W}_{\beta_{t}}(\StateValue)
        Q_t(\StateValue,\ProposedStateValue)
    }.
\end{equation*}

\subsection{Auxiliary results}

We start by stating a simple consequence of our assumptions.
\begin{lemma}[Boundedness conditions]
\label{lem:bounded}
Under the assumptions of Proposition~\ref{prop:practical-smc-consistency}, there exists $B>0$ such that $B^{-1}\leq p(\Model)/\InitialTarget(\Model)\le B <\infty$ and $B^{-1}\leq\InitialTarget(\Model)\le B$ for all $\Model \in \ModelSet$.
    
\end{lemma}

\begin{lemma}[Marginal model likelihood and stabilising weights comparison]
\label{lem:evidence-potential-comparison}
Assume that for every \(\TestFunction\in\BoundedFunctions\) and for every \(\Model\in\ModelSet\)
\begin{enumerate}
    \item $\PreviousEmpiricalMeasure(\TestFunction)
    \ConvergesProb
    \PreviousStabilisedTargetAt(\TestFunction)$;
    \item $\PathModelMassEstimateAt{\Model}{\Temperature_{\TempIndex-1}}\ConvergesProb\PathModelMassAt{\Model}{\Temperature_{\TempIndex-1}}$;
    \item $ \StabWeightIntervalEstimateFor{\Model}{\PreviousTemperature}{\PreviousSecantLowerAt}{\PreviousSecantUpperAt}
    \ConvergesProb
    \StabWeightIntervalFor{\Model}{\PreviousTemperature}{\PreviousSecantLowerAt}{\PreviousSecantUpperAt}$.
\end{enumerate}
Then, for every \(\Model\in\ModelSet\), every fixed temperature \(a\in[\PreviousTemperature,1]\) and for every \(\TestFunction\in\BoundedFunctions\)
\begin{enumerate}
    \item $\PathModelMassEstimateAt{\Model}{a}
    \ConvergesProb
    \PathModelMassAt{\Model}{a}$;
    \item $ \StabWeightIntervalEstimateFor{\Model}{\CurrentTemperature}{\SecantLowerAt}{\SecantUpperAt}
    \ConvergesProb
    \StabWeightIntervalFor{\Model}{\CurrentTemperature}{\SecantLowerAt}{\SecantUpperAt}$;
    \item $\PreviousEmpiricalMeasure(\WeightFunctionEstimate\TestFunction)
    \ConvergesProb
    \PreviousStabilisedTargetAt(\WeightFunction\TestFunction)$.
\end{enumerate}
\end{lemma}

\begin{proof}
\begin{enumerate}
    \item For fixed \(a\in[\PreviousTemperature,1]\), define
\[
    h_{\Model,a}(\AltModel,\AltParam)
    =
    \Indicator_{\{\AltModel=\Model\}}
    \frac{
    \PathUntargetAtFor{a}{\AltModel}{\AltParam}
    }{
    \PathUntargetAtFor{\PreviousTemperature}{\AltModel}{\AltParam}
    } = \Indicator_{\{\AltModel=\Model\}}\left(\frac{\eta_1(\AltParam\mid\AltModel)}{\InitialTarget(\AltParam\mid\AltModel)}\right)^{a-\beta_{t-1}}.
\]
Under our assumptions, \(h_{\Model,a}\in\BoundedFunctions\).
By the induction hypothesis,
\[
    \PreviousEmpiricalMeasure(h_{\Model,a})
    \ConvergesProb
    \PreviousStabilisedTargetAt(h_{\Model,a}),
    \qquad
    \PreviousEmpiricalMeasure(\ModelIndicator)
    \ConvergesProb
    \PreviousStabilisedTargetAt(\ModelIndicator).
\]
The limiting denominator is positive, so the continuous mapping theorem gives
\[
    \EvidenceRatioEstimate(a)
    \ConvergesProb
    \frac{
    \PreviousStabilisedTargetAt(h_{\Model,a})
    }{
    \PreviousStabilisedTargetAt(\ModelIndicator)
    } =  \frac{\ModelEvidenceAt{\Model}{a}}
    {\ModelEvidenceAt{\Model}{\PreviousTemperature}}.
\]
Combining this with the recursive definition \eqref{eq:recursive-evidence-estimate} and the hypothesis gives
\(
    \PathModelMassEstimateAt{\Model}{a}
    \ConvergesProb
    \PathModelMassAt{\Model}{a}.
\)
    \item Recall that \begin{equation*}
    \StabWeightIntervalEstimateFor{\Model}{\CurrentTemperature}{\SecantLowerAt}{\SecantUpperAt}
    =
    \PathModelMassEstimateAt{\Model}{\CurrentTemperature}^{-1}
    \PathModelMassEstimateAt{\Model}{\SecantLowerAt}^{\CurrentTemperature}
    \left[
    \frac{
   \PathModelMassEstimateAt{\Model}{\SecantUpperAt}
    }
    {
    \PathModelMassEstimateAt{\Model}{\SecantLowerAt}
    }
    \right]^{
    \CurrentTemperature(1-\SecantLowerAt)/
    (\SecantUpperAt-\SecantLowerAt)
    }.
\end{equation*}
Using the convergence of $\PathModelMassEstimateAt{\Model}{a}$ established at the previous point and the continuous mapping theorem we obtain the result.
    \item Consider the decomposition $\PreviousEmpiricalMeasure(\WeightFunctionEstimate\TestFunction)-\PreviousStabilisedTargetAt(\WeightFunction\TestFunction)= 
    \PreviousEmpiricalMeasure(\WeightFunctionEstimate\TestFunction)
    -
    \PreviousEmpiricalMeasure(\WeightFunction\TestFunction)
    +\PreviousEmpiricalMeasure(\WeightFunction\TestFunction)-\PreviousStabilisedTargetAt(\WeightFunction\TestFunction)$. We will treat the two terms separately.
    For the first term we have
\begin{align*}
    \left|
    \PreviousEmpiricalMeasure(\WeightFunctionEstimate\TestFunction)
    -
    \PreviousEmpiricalMeasure(\WeightFunction\TestFunction)
    \right|
    &\leq \frac{\SupNorm{\TestFunction}}{N}\sum_{i=1}^N\left|\WeightFunctionEstimate(\mathbf{x}_{t-1}^{(i)})
    -\WeightFunction(\mathbf{x}_{t-1}^{(i)})\right|\\
    &\leq
    \frac{\SupNorm{\TestFunction}B^{2(\beta_t-\beta_{t-1})}}{N}
   \sum_{i=1}^N
    \left|
    \frac{
    \StabWeightIntervalEstimateFor{\Model_{t-1}^{(i)}}{\CurrentTemperature}{\SecantLowerAt}{\SecantUpperAt}
    }
    {
    \StabWeightIntervalEstimateFor{\Model_{t-1}^{(i)}}{\PreviousTemperature}{\PreviousSecantLowerAt}{\PreviousSecantUpperAt}
    }
    -
    \frac{
    \StabWeightIntervalFor{\Model_{t-1}^{(i)}}{\CurrentTemperature}{\SecantLowerAt}{\SecantUpperAt}
    }
    {
    \StabWeightIntervalFor{\Model_{t-1}^{(i)}}{\PreviousTemperature}{\PreviousSecantLowerAt}{\PreviousSecantUpperAt}
    }
    \right|,
\end{align*}
where we used the definition of $\WeightFunction, \WeightFunctionEstimate$ in~\eqref{eq:stabilised-incremental-potential} and~\eqref{eq:practical-incremental-potential}, Lemma \ref{lem:bounded} and the fact that
\begin{align*}
    \frac
    {\TemperedMarginalPriorAt{\CurrentTemperature}(\Model)}
    {\TemperedMarginalPriorAt{\PreviousTemperature}(\Model)}
    \frac{
    \UntargetAt{\Temperature_{\TempIndex}}(\Param\mid\Model)
    }
    {
    \UntargetAt{\Temperature_{\TempIndex-1}}(\Param\mid\Model)
    } = \left(\frac{p(m)}{\pi_0(m)}\cdot \frac{\eta_1(\Param\mid\Model)}{\InitialTarget(\Param\mid\Model)}\right)^{\beta_t-\beta_{t-1}} \leq B^{2(\beta_t-\beta_{t-1})}.
\end{align*}
Let us denote by $0\leq \kappa_m^{N}\leq N$ the number of particles with model index $m$, $\kappa_m^{N}:=\#\{i=1, \dots, N: m_{t-1}^{(i)}=m\}$. Then,
\begin{align*}
    &\frac{1}{N}
   \sum_{i=1}^N
    \left|
    \frac{
    \StabWeightIntervalEstimateFor{\Model_{t-1}^{(i)}}{\CurrentTemperature}{\SecantLowerAt}{\SecantUpperAt}
    }
    {
    \StabWeightIntervalEstimateFor{\Model_{t-1}^{(i)}}{\PreviousTemperature}{\PreviousSecantLowerAt}{\PreviousSecantUpperAt}
    }
    -
    \frac{
    \StabWeightIntervalFor{\Model_{t-1}^{(i)}}{\CurrentTemperature}{\SecantLowerAt}{\SecantUpperAt}
    }
    {
    \StabWeightIntervalFor{\Model_{t-1}^{(i)}}{\PreviousTemperature}{\PreviousSecantLowerAt}{\PreviousSecantUpperAt}
    }
    \right|\\
    &\qquad\qquad= \sum_{\Model\in\ModelSet}\frac{\kappa_m^N}{N}\left|
    \frac{
    \StabWeightIntervalEstimateFor{\Model}{\CurrentTemperature}{\SecantLowerAt}{\SecantUpperAt}
    }
    {
    \StabWeightIntervalEstimateFor{\Model}{\PreviousTemperature}{\PreviousSecantLowerAt}{\PreviousSecantUpperAt}
    }
    -
    \frac{
    \StabWeightIntervalFor{\Model}{\CurrentTemperature}{\SecantLowerAt}{\SecantUpperAt}
    }
    {
    \StabWeightIntervalFor{\Model}{\PreviousTemperature}{\PreviousSecantLowerAt}{\PreviousSecantUpperAt}
    }
    \right| \\
    &\qquad\qquad\leq \sum_{\Model\in\ModelSet}\left|
    \frac{
    \StabWeightIntervalEstimateFor{\Model}{\CurrentTemperature}{\SecantLowerAt}{\SecantUpperAt}
    }
    {
    \StabWeightIntervalEstimateFor{\Model}{\PreviousTemperature}{\PreviousSecantLowerAt}{\PreviousSecantUpperAt}
    }
    -
    \frac{
    \StabWeightIntervalFor{\Model}{\CurrentTemperature}{\SecantLowerAt}{\SecantUpperAt}
    }
    {
    \StabWeightIntervalFor{\Model}{\PreviousTemperature}{\PreviousSecantLowerAt}{\PreviousSecantUpperAt}
    }
    \right|.
\end{align*}
Since $\mathcal{M}$ is finite, the convergence established in point 2 for each $m\in \mathcal{M}$ implies $\PreviousEmpiricalMeasure(\WeightFunctionEstimate\TestFunction)
    -
    \PreviousEmpiricalMeasure(\WeightFunction\TestFunction)\ConvergesProb0
$.
The induction hypothesis also gives
\(
    \PreviousEmpiricalMeasure(\WeightFunction\TestFunction)
    \ConvergesProb
    \PreviousStabilisedTargetAt(\WeightFunction\TestFunction),
\)
because \(\WeightFunction\TestFunction\) is bounded. Combining these two results yields 3.
\end{enumerate}

\end{proof}

\begin{lemma}[Reweighting]
\label{lem:practical-reweighting-consistency}
Under the assumptions of Lemma~\ref{lem:evidence-potential-comparison},
we have
\[
    \WeightedEmpiricalMeasureCurrent(\TestFunction)
    \ConvergesProb
    \StabilisedTargetAt(\TestFunction)
    \qquad
    \text{for every }\TestFunction\in\BoundedFunctions.
\]
\end{lemma}

\begin{proof}
By definition,
\[
    \WeightedEmpiricalMeasureCurrent(\TestFunction)
    =
    \frac{
    \PreviousEmpiricalMeasure(\WeightFunctionEstimate\TestFunction)
    }{
    \PreviousEmpiricalMeasure(\WeightFunctionEstimate)
    }.
\]
Lemma~\ref{lem:evidence-potential-comparison} applied to \(\TestFunction\) and to the constant function \(1\) gives $\PreviousEmpiricalMeasure(\WeightFunctionEstimate\TestFunction)\ConvergesProb
    \PreviousStabilisedTargetAt(\WeightFunction\TestFunction) $ and $\PreviousEmpiricalMeasure(\WeightFunctionEstimate) \ConvergesProb
    \PreviousStabilisedTargetAt(\WeightFunction)$.
Since \(\WeightFunction\) is positive,
\(
    \PreviousStabilisedTargetAt(\WeightFunction)>0\).
The continuous mapping theorem gives
\[
    \WeightedEmpiricalMeasureCurrent(\TestFunction)
    \ConvergesProb
    \frac{
    \PreviousStabilisedTargetAt(\WeightFunction\TestFunction)
    }{
    \PreviousStabilisedTargetAt(\WeightFunction)
    }= \StabilisedTargetAt(\TestFunction),
\]
where the last equality follows since 
the exact incremental weight \eqref{eq:stabilised-incremental-potential} is the Radon--Nikodym derivative between the two consecutive stabilised targets, up to normalisation.
\end{proof}

The following result controls the multinomial resampling step and is classical in the SMC literature. We provide the statement and refer to \citet[Theorem 3]{douc2007limit} for a proof.
\begin{lemma}[Multinomial resampling]
\label{lem:practical-resampling-consistency}
If \(\WeightedEmpiricalMeasureCurrent(\TestFunction)\ConvergesProb\StabilisedTargetAt(\TestFunction)\) for every \(\TestFunction\in\BoundedFunctions\), then
\[
    \ResampledEmpiricalMeasureCurrent(\TestFunction)
    \ConvergesProb
    \StabilisedTargetAt(\TestFunction)
    \qquad
    \text{for every }\TestFunction\in\BoundedFunctions.
\]
\end{lemma}


The next result controls the error induced by the mutation step. 
Recall that $\MarkovKernel$ denotes the Markov kernel which leaves the idealised $\StabilisedTargetAt$ obtained using the exact stabilising weights~\eqref{eq:stabilising-weight} invariant.

\begin{lemma}[Mutation]
\label{lem:practical-mutation-consistency}
If \(\ResampledEmpiricalMeasureCurrent(\TestFunction)\ConvergesProb\StabilisedTargetAt(\TestFunction)\) for every \(\TestFunction\in\BoundedFunctions\), then
\[
    \EmpiricalMeasure(\TestFunction)
    \ConvergesProb
    \StabilisedTargetAt(\TestFunction)
    \qquad
    \text{for every }\TestFunction\in\BoundedFunctions.
\]
\end{lemma}
\begin{proof}

Consider the decomposition
\begin{align*}
    \EmpiricalMeasure(\TestFunction)-\StabilisedTargetAt(\TestFunction) &=\EmpiricalMeasure(\TestFunction)-\ResampledEmpiricalMeasureCurrent(\AdaptedMarkovKernel\TestFunction)+\ResampledEmpiricalMeasureCurrent(\AdaptedMarkovKernel\TestFunction)
    - \ResampledEmpiricalMeasureCurrent(\MarkovKernel\TestFunction)+ \ResampledEmpiricalMeasureCurrent(\MarkovKernel\TestFunction)-\StabilisedTargetAt(\TestFunction).
\end{align*}
The hypothesis and the invariance properties of $\MarkovKernel$ give $\ResampledEmpiricalMeasureCurrent(\MarkovKernel\TestFunction)\ConvergesProb     \StabilisedTargetAt(\MarkovKernel\TestFunction)=\StabilisedTargetAt(\TestFunction)$.

Consider now the first term $\EmpiricalMeasure(\TestFunction)-\ResampledEmpiricalMeasureCurrent(\AdaptedMarkovKernel\TestFunction)$.
Let \(\MutationSigmaField\) be the \(\sigma\)-field generated by the particle system up to the resampling step at time $t$ before the mutation step.
Conditionally on \(\MutationSigmaField\), the mutated particles are independent and have conditional distributions \(\AdaptedMarkovKernel(\ResampledParticleAt,\cdot)\).
Thus
\(
    \Expect[
    \EmpiricalMeasure(\TestFunction)
    \given
    \MutationSigmaField
    ]=\ResampledEmpiricalMeasureCurrent(\AdaptedMarkovKernel\TestFunction)
\)
and
\[
    \Expect\left[
    \left|
    \EmpiricalMeasure(\TestFunction)
    -
    \ResampledEmpiricalMeasureCurrent(\AdaptedMarkovKernel\TestFunction)
    \right|^2
    \given
    \MutationSigmaField
    \right]    = \frac{1}{N}\sum_{i=1}^N\textrm{Var}\left(\TestFunction(\mathbf{x}_t^{(i)}) \given
    \MutationSigmaField\right)
    \leq
    \frac{\SupNorm{\TestFunction}^2}{\NumParticles}.
\]
Markov's inequality gives
\(
    \EmpiricalMeasure(\TestFunction)
    -
    \ResampledEmpiricalMeasureCurrent(\AdaptedMarkovKernel\TestFunction)
    \ConvergesProb 0.
\)
Let us consider the remaining term
\begin{align*}
    \ResampledEmpiricalMeasureCurrent(\AdaptedMarkovKernel\TestFunction)
    - \ResampledEmpiricalMeasureCurrent(\MarkovKernel\TestFunction) &=\frac{1}{N}\sum_{i=1}^N [\AdaptedMarkovKernel-\MarkovKernel]\TestFunction(\widetilde{\mathbf{x}}_{t-1}^{(i)}).
\end{align*}
Expanding the kernels $\MarkovKernel, \AdaptedMarkovKernel$ we find
\begin{align*}
M_t^N \TestFunction(\widetilde{\mathbf{x}}_{t-1}^{(i)}) - M_t \TestFunction(\widetilde{\mathbf{x}}_{t-1}^{(i)})
&= \int_{\StateSpace} Q_t(\widetilde{\mathbf{x}}_{t-1}^{(i)}, \ProposedStateValue)
\left[
\AcceptanceProbability_t^N(\widetilde{\mathbf{x}}_{t-1}^{(i)},\ProposedStateValue)
-\AcceptanceProbability_t(\widetilde{\mathbf{x}}_{t-1}^{(i)},\ProposedStateValue)
\right]
\left[
\TestFunction(\ProposedStateValue)-\TestFunction(\widetilde{\mathbf{x}}_{t-1}^{(i)})
\right]\dd \ProposedStateValue.
\end{align*}
Using the fact that the function $h(u)=1\wedge e^u$ is $1$-Lipschitz on $\mathbb{R}$ and plugging in the expression of $\pi^\mathcal{W}_{\beta_{t}}, \MutationTargetAt$ we have
\begin{align*}
    \left|
\AcceptanceProbability_t^N(\widetilde{\mathbf{x}}_{t-1}^{(i)},\ProposedStateValue)
-\AcceptanceProbability_t(\widetilde{\mathbf{x}}_{t-1}^{(i)},\ProposedStateValue)
\right| &\leq \left\lvert
\log \frac{
        \MutationTargetAt(\ProposedStateValue)
    }{
        \MutationTargetAt(\widetilde{\mathbf{x}}_{t-1}^{(i)})
    } - \log\frac{
        \pi^\mathcal{W}_{\beta_{t}}(\ProposedStateValue)
    }{
        \pi^\mathcal{W}_{\beta_{t}}(\widetilde{\mathbf{x}}_{t-1}^{(i)})
    }
\right\rvert\\
&=
\left|
\log
\frac{
\MutationTargetAt(\ProposedStateValue)
}{
\pi^\mathcal{W}_{\beta_t}(\ProposedStateValue)
}
-
\log
\frac{
\MutationTargetAt(\widetilde{\mathbf{x}}_{t-1}^{(i)})
}{
\pi^\mathcal{W}_{\beta_t}(\widetilde{\mathbf{x}}_{t-1}^{(i)})
}
\right|
\\
&=
\left|
\log
\frac{
\StabWeightIntervalEstimateFor{\Model'}{\CurrentTemperature}
{\SecantLowerAt}{\SecantUpperAt}
}{
\StabWeightIntervalFor{\Model'}{\CurrentTemperature}
{\SecantLowerAt}{\SecantUpperAt}
}
-
\log
\frac{
\StabWeightIntervalEstimateFor{\widetilde{\Model}^{(i)}_{t-1}}
{\CurrentTemperature}{\SecantLowerAt}{\SecantUpperAt}
}{
\StabWeightIntervalFor{\widetilde{\Model}^{(i)}_{t-1}}
{\CurrentTemperature}{\SecantLowerAt}{\SecantUpperAt}
}
\right|.
\end{align*}
Thus,
\begin{align*}
&|M_t^N \TestFunction(\widetilde{\mathbf{x}}_{t-1}^{(i)}) - M_t \TestFunction(\widetilde{\mathbf{x}}_{t-1}^{(i)})|\\
&\qquad\le \sum_{\Model'\in\ModelSet}\left|
\log
\frac{
\StabWeightIntervalEstimateFor{\Model'}{\CurrentTemperature}
{\SecantLowerAt}{\SecantUpperAt}
}{
\StabWeightIntervalFor{\Model'}{\CurrentTemperature}
{\SecantLowerAt}{\SecantUpperAt}
}
-
\log
\frac{
\StabWeightIntervalEstimateFor{\widetilde{\Model}^{(i)}_{t-1}}
{\CurrentTemperature}{\SecantLowerAt}{\SecantUpperAt}
}{
\StabWeightIntervalFor{\widetilde{\Model}^{(i)}_{t-1}}
{\CurrentTemperature}{\SecantLowerAt}{\SecantUpperAt}
}
\right|
\int_{\Theta}Q_t(\widetilde{\mathbf{x}}_{t-1}^{(i)}, (\Model',\theta_{\Model'}))
\left|
\TestFunction(\Model',\theta_{\Model'})-\TestFunction(\widetilde{\mathbf{x}}_{t-1}^{(i)})
\right|
\dd \theta_{\Model'},
\end{align*}
and
\begin{align*}
|\ResampledEmpiricalMeasureCurrent(\AdaptedMarkovKernel\TestFunction)
    - \ResampledEmpiricalMeasureCurrent(\MarkovKernel\TestFunction)| &\leq 2\SupNorm{\TestFunction}\frac{1}{N}\sum_{i=1}^N \sum_{\Model'\in\ModelSet}\left|
\log
\frac{
\StabWeightIntervalEstimateFor{\Model'}{\CurrentTemperature}
{\SecantLowerAt}{\SecantUpperAt}
}{
\StabWeightIntervalFor{\Model'}{\CurrentTemperature}
{\SecantLowerAt}{\SecantUpperAt}
}
-
\log
\frac{
\StabWeightIntervalEstimateFor{\widetilde{\Model}^{(i)}_{t-1}}
{\CurrentTemperature}{\SecantLowerAt}{\SecantUpperAt}
}{
\StabWeightIntervalFor{\widetilde{\Model}^{(i)}_{t-1}}
{\CurrentTemperature}{\SecantLowerAt}{\SecantUpperAt}
}
\right|.
\end{align*}
Using the same argument as in the proof of Lemma \ref{lem:evidence-potential-comparison} item 3 we have the upper bound 
\begin{align*}
|\ResampledEmpiricalMeasureCurrent(\AdaptedMarkovKernel\TestFunction)
    - \ResampledEmpiricalMeasureCurrent(\MarkovKernel\TestFunction)| &\leq 2\SupNorm{\TestFunction}\sum_{\Model\in\ModelSet}\sum_{\Model'\in\ModelSet}\left|
\log
\frac{
\StabWeightIntervalEstimateFor{\Model'}{\CurrentTemperature}
{\SecantLowerAt}{\SecantUpperAt}
}{
\StabWeightIntervalFor{\Model'}{\CurrentTemperature}
{\SecantLowerAt}{\SecantUpperAt}
}
-
\log
\frac{
\StabWeightIntervalEstimateFor{\Model}
{\CurrentTemperature}{\SecantLowerAt}{\SecantUpperAt}
}{
\StabWeightIntervalFor{\Model}
{\CurrentTemperature}{\SecantLowerAt}{\SecantUpperAt}
}
\right|.
\end{align*}
Since $\mathcal{M}$ is finite, using Lemma~\ref{lem:evidence-potential-comparison} we find that $|\ResampledEmpiricalMeasureCurrent(\AdaptedMarkovKernel\TestFunction)
    - \ResampledEmpiricalMeasureCurrent(\MarkovKernel\TestFunction)|\ConvergesProb0$. The result follows.
\end{proof}

\subsection{Proof of Proposition~\ref{prop:practical-smc-consistency}}
The proof is by induction over the fixed temperature index.
At \(\TempIndex=0\), the particles are sampled from \(\pi^{\mathcal{W}}_{\beta_0}=\InitialTarget\), the initial normalising constant $\ModelEvidenceEstimateAt{\Model}{0}=Z_m(0)=1$ and stabilising weight $\StabWeightRoot^{\NumParticles}_{\Model}(0)=\StabWeightRoot(0) = Z_m(0)^{-1}=1$ are known and constant.
Since \(\InitialParticleAt\sim\InitialTarget\) and \(\InitialParticleWeight=1/\NumParticles\), the standard weak law of large numbers for i.i.d. sampling gives
\[
    \InitialEmpiricalMeasure(\TestFunction)
    \ConvergesProb
    \InitialTarget(\TestFunction)
    =
    \pi^{\mathcal{W}}_{\beta_0}(\TestFunction)
    \qquad
    \text{for every }\TestFunction\in\BoundedFunctions.
\]
Assume now that, at time \(\TempIndex-1\), for every \(\TestFunction\in\BoundedFunctions\) and for every \(\Model\in\ModelSet\)
\begin{enumerate}
    \item $\PreviousEmpiricalMeasure(\TestFunction)
    \ConvergesProb
    \PreviousStabilisedTargetAt(\TestFunction)$;
    \item $\PathModelMassEstimateAt{\Model}{\Temperature_{\TempIndex-1}}\ConvergesProb\PathModelMassAt{\Model}{\Temperature_{\TempIndex-1}}$;
    \item $ \StabWeightIntervalEstimateFor{\Model}{\PreviousTemperature}{\PreviousSecantLowerAt}{\PreviousSecantUpperAt}
    \ConvergesProb
    \StabWeightIntervalFor{\Model}{\PreviousTemperature}{\PreviousSecantLowerAt}{\PreviousSecantUpperAt}$.
\end{enumerate}
and that the previous recursive normalising-constant and stabilising-weight estimates are consistent.
By Lemma~\(\ref{lem:evidence-potential-comparison}\), the model-mass estimates and stabilising-weight estimates at temperature \(\Temperature_{\TempIndex}\) are consistent, and the empirical averages of the estimated incremental potentials converge to their exact counterparts.
Lemma~\ref{lem:practical-reweighting-consistency} gives consistency after reweighting.
Lemma~\ref{lem:practical-resampling-consistency} gives consistency after resampling.
Lemma~\ref{lem:practical-mutation-consistency} gives consistency after mutation
\(
    \EmpiricalMeasure(\TestFunction)
    \ConvergesProb
    \StabilisedTargetAt(\TestFunction).
\)
The result follows by induction.

%% file: experiment_detailed_tables.tex
\subsection{Detailed Endpoint Probabilities}\label{app:detailed-endpoint-probabilities}
\begin{table}[!htbp]
\centering
\small
\caption{Robust variable-selection final empirical model probabilities and per-model \(\MSE\) against the fixed-model SMC reference.}
\label{tab:robust-vs-final-counts}
\resizebox{\textwidth}{!}{%
\begin{tabular}{crrrrrrr}
\toprule
& \multicolumn{4}{c}{Mean final probability} & \multicolumn{3}{c}{Per-model MSE} \\
\cmidrule(lr){2-5}\cmidrule(lr){6-8}
Model & Ref. & Standard & Tangent & OER tangent & Standard & Tangent & OER tangent \\
\midrule
\((1,0,0,0)\) & 0.0414 & 0.0543 & 0.0414 & 0.0416 & \(1.80\times10^{-4}\) & \(1.08\times10^{-5}\) & \(9.03\times10^{-6}\) \\
\((1,1,0,0)\) & 0.0728 & 0.0963 & 0.0728 & 0.0722 & \(5.73\times10^{-4}\) & \(2.13\times10^{-5}\) & \(2.11\times10^{-5}\) \\
\((1,0,1,0)\) & 0.1693 & 0.2243 & 0.1694 & 0.1690 & \(3.07\times10^{-3}\) & \(4.39\times10^{-5}\) & \(4.02\times10^{-5}\) \\
\((1,1,1,0)\) & 0.4618 & 0.6086 & 0.4657 & 0.4651 & \(2.16\times10^{-2}\) & \(9.31\times10^{-5}\) & \(6.57\times10^{-5}\) \\
\((1,0,0,1)\) & 0.0105 & 0.0134 & 0.0096 & 0.0096 & \(1.13\times10^{-5}\) & \(4.13\times10^{-6}\) & \(3.50\times10^{-6}\) \\
\((1,1,0,1)\) & 0.0060 & 0.0030 & 0.0037 & 0.0037 & \(1.78\times10^{-5}\) & \(7.70\times10^{-6}\) & \(7.91\times10^{-6}\) \\
\((1,0,1,1)\) & 0.2164 & 0.0000 & 0.2176 & 0.2190 & \(4.68\times10^{-2}\) & \(5.23\times10^{-5}\) & \(4.91\times10^{-5}\) \\
\((1,1,1,1)\) & 0.0217 & 0.0000 & 0.0199 & 0.0197 & \(4.72\times10^{-4}\) & \(9.09\times10^{-6}\) & \(1.02\times10^{-5}\) \\
\bottomrule
\end{tabular}}
\end{table}

\begin{table}[!htbp]
\centering
\small
\caption{Gaussian-mixture final empirical model probabilities and per-model \(\MSE\) over 100 runs with \(\NumParticles=8000\).}
\label{tab:gmm-n8000-mse}
\resizebox{\textwidth}{!}{%
\begin{tabular}{crrrrrrr}
\toprule
& \multicolumn{4}{c}{Mean final probability} & \multicolumn{3}{c}{Per-model MSE} \\
\cmidrule(lr){2-5}\cmidrule(lr){6-8}
Model & Ref. & Standard & Tangent & OER tangent & Standard & Tangent & OER tangent \\
\midrule
2 & 0 & 0 & 0 & 0 & 0 & 0 & 0 \\
3 & 0 & 0 & 0 & 0 & 0 & 0 & 0 \\
4 & .0193 & .0195 & .0191 & .0178 & \(1.85\times10^{-4}\) & \(1.94\times10^{-4}\) & \(1.34\times10^{-4}\) \\
5 & .0470 & .0440 & .0440 & .0426 & \(4.48\times10^{-4}\) & \(4.69\times10^{-4}\) & \(3.51\times10^{-4}\) \\
6 & .0762 & .0709 & .0704 & .0704 & \(5.38\times10^{-4}\) & \(5.02\times10^{-4}\) & \(4.83\times10^{-4}\) \\
7 & .0977 & .0906 & .0918 & .0916 & \(5.30\times10^{-4}\) & \(3.89\times10^{-4}\) & \(4.62\times10^{-4}\) \\
8 & .1073 & .1015 & .1023 & .1021 & \(4.11\times10^{-4}\) & \(2.58\times10^{-4}\) & \(3.54\times10^{-4}\) \\
9 & .1074 & .1017 & .1048 & .1045 & \(2.43\times10^{-4}\) & \(1.76\times10^{-4}\) & \(2.26\times10^{-4}\) \\
10 & .1004 & .0965 & .0997 & .0990 & \(1.46\times10^{-4}\) & \(1.45\times10^{-4}\) & \(1.35\times10^{-4}\) \\
11 & .0892 & .0888 & .0915 & .0910 & \(9.52\times10^{-5}\) & \(1.23\times10^{-4}\) & \(1.08\times10^{-4}\) \\
12 & .0757 & .0784 & .0797 & .0799 & \(1.06\times10^{-4}\) & \(1.27\times10^{-4}\) & \(1.18\times10^{-4}\) \\
13 & .0646 & .0677 & .0685 & .0680 & \(1.32\times10^{-4}\) & \(1.35\times10^{-4}\) & \(1.33\times10^{-4}\) \\
14 & .0529 & .0566 & .0567 & .0572 & \(1.76\times10^{-4}\) & \(1.47\times10^{-4}\) & \(1.54\times10^{-4}\) \\
15 & .0441 & .0481 & .0467 & .0468 & \(2.01\times10^{-4}\) & \(1.42\times10^{-4}\) & \(1.65\times10^{-4}\) \\
16 & .0351 & .0396 & .0374 & .0382 & \(1.92\times10^{-4}\) & \(1.18\times10^{-4}\) & \(1.57\times10^{-4}\) \\
17 & .0284 & .0323 & .0302 & .0310 & \(1.77\times10^{-4}\) & \(9.76\times10^{-5}\) & \(1.47\times10^{-4}\) \\
18 & .0225 & .0260 & .0235 & .0248 & \(1.49\times10^{-4}\) & \(7.35\times10^{-5}\) & \(1.18\times10^{-4}\) \\
19 & .0179 & .0208 & .0189 & .0196 & \(1.12\times10^{-4}\) & \(5.82\times10^{-5}\) & \(9.39\times10^{-5}\) \\
20 & .0142 & .0169 & .0148 & .0154 & \(8.26\times10^{-5}\) & \(3.98\times10^{-5}\) & \(6.36\times10^{-5}\) \\
\bottomrule
\end{tabular}}
\end{table}

The Gaussian factor-analysis reference was constructed from ten independent
fixed-model SMC runs for each \(\Model\in\{1,2,3,4\}\), using
\(\NumParticles=50000\), 129 temperatures, and \(\NumMutations=20\) mutation
steps per temperature.  If \(\widehat{\Evidence}_{\Model,s}\) is the evidence
estimate from seed \(s\), we first computed
\begin{equation}
    \overline{\Evidence}_{\Model}
    =
    \frac{1}{10}
    \sum_{s=1}^{10}\widehat{\Evidence}_{\Model,s},
    \qquad
    \Target_{\mathrm{ref}}(\Model)
    =
    \frac{\Prior(\Model)\overline{\Evidence}_{\Model}}
    {\sum_{\AltModel\in\ModelSet}
     \Prior(\AltModel)\overline{\Evidence}_{\AltModel}},
    \label{eq:factor-analysis-reference-probability}
\end{equation}
evaluating the evidence average by log-sum-exp for numerical stability.

\begin{table}[!htbp]
\centering
\small
\caption{Gaussian factor-analysis final empirical model probabilities and per-model \(\MSE\) over 20 runs with \(\NumParticles=4000\). The evidence relative standard deviation describes the ten fixed-model SMC estimates used to form the reference.}
\label{tab:factor-analysis-final-probabilities}
\resizebox{\textwidth}{!}{%
\begin{tabular}{crrrrrrrr}
\toprule
& \multicolumn{4}{c}{Mean final probability} & \multicolumn{1}{c}{Evidence rel. SD} & \multicolumn{3}{c}{Per-model MSE} \\
\cmidrule(lr){2-5}\cmidrule(lr){7-9}
Model & Ref. & Standard & Tangent & OER tangent & & Standard & Tangent & OER tangent \\
\midrule
1 & \(5.05\times10^{-49}\) & 0 & 0 & 0 & 0.0191 & 0 & 0 & 0 \\
2 & 0.8791 & 0.9554 & 0.9479 & 0.9447 & 0.0355 & \(5.91\times10^{-3}\) & \(4.93\times10^{-3}\) & \(4.49\times10^{-3}\) \\
3 & 0.1006 & 0.0424 & 0.0512 & 0.0541 & 0.1356 & \(3.47\times10^{-3}\) & \(2.64\times10^{-3}\) & \(2.35\times10^{-3}\) \\
4 & 0.0203 & 0.0022 & 0.0009 & 0.0012 & 0.5469 & \(3.28\times10^{-4}\) & \(3.75\times10^{-4}\) & \(3.65\times10^{-4}\) \\
\bottomrule
\end{tabular}}
\end{table}

\begin{table}[!htbp]
\centering\small
\caption{Population-genetics mean final model probabilities for data seed 2011 over ten runs with \(\NumParticles=10500\).}
\label{tab:popgen-1200300-2011}
\resizebox{\textwidth}{!}{\begin{tabular}{lrrrrrrr}
\toprule
Method & 1 & 2 & 3 & 4 & 5 & 6 & 7 \\
\midrule
Reference & .0022 & .0324 & .0724 & .1033 & .1498 & .2320 & .4079 \\
Standard SMC & .0036 & .0406 & .0853 & .1089 & .1590 & .2026 & .4000 \\
Tangent mass-stabilised SMC & .0089 & .1104 & .2395 & .2608 & .1940 & .0912 & .0952 \\
OER tangent mass-stabilised SMC & .0038 & .0478 & .0935 & .1166 & .1535 & .2320 & .3528 \\
Interacting SMC & .0058 & .0772 & .1460 & .1558 & .1405 & .2233 & .2514 \\
\bottomrule
\end{tabular}}
\end{table}

\begin{table}[!htbp]
\centering\small
\caption{Population-genetics mean final model probabilities for data seed 2012 over ten runs with \(\NumParticles=10500\).}
\label{tab:popgen-1200300-2012}
\resizebox{\textwidth}{!}{\begin{tabular}{lrrrrrrr}
\toprule
Method & 1 & 2 & 3 & 4 & 5 & 6 & 7 \\
\midrule
Reference & .0854 & .3141 & .2494 & .1499 & .0912 & .0612 & .0488 \\
Standard SMC & .1018 & .3626 & .2800 & .1535 & .0472 & .0236 & .0313 \\
Tangent mass-stabilised SMC & .1211 & .4251 & .3269 & .1202 & .0068 & 0 & 0 \\
OER tangent mass-stabilised SMC & .1044 & .3718 & .2778 & .1534 & .0557 & .0221 & .0148 \\
Interacting SMC & .1135 & .3849 & .2671 & .0967 & .0333 & .0694 & .0350 \\
\bottomrule
\end{tabular}}
\end{table}

%% file: experiment_mutation_kernels.tex
\section{Experiment-specific Markov mutation kernels}
\label{app:experiment-mutation-kernels}

\subsection{Setup and common notation}
\label{app:mutation-kernel-common}

This section specifies the Markov kernels supplied to Algorithm~\ref{alg:tangent-ms-smc} in the reported experiments.  The same experiment-specific mutation kernel is used for standard SMC, tangent mass-stabilised SMC, and OER tangent mass-stabilised SMC.  These methods differ in the target used in the Metropolis--Hastings ratio, not in the proposal mechanism.  We retain the state, model-set, particle, weight, and unnormalised-target notation of Algorithm~\ref{alg:tangent-ms-smc}.

At temperature \(\Temperature_{\TempIndex}\), write \(\MutationTargetAt\) for the normalised target used by the current algorithm. For standard SMC its model correction is identically one; for the plain tangent and OER tangent methods it contains the estimated stabilising weight.  For component \(\KernelComponentLabel\), let \(\StateValue=\ParticleState\), \(\ProposedStateValue=(\AltModel,\AltParam)\), and let \(\KernelProposal{\KernelComponentLabel}(\StateValue,\ProposedStateValue)\) denote the density for proposing \(\ProposedStateValue\) from \(\StateValue\).  The corresponding acceptance probability is
\begin{equation}
    \KernelAcceptanceProbability{\KernelComponentLabel}
    (\StateValue,\ProposedStateValue)
    =
    1\wedge
    \frac{
        \MutationTargetAt(\ProposedStateValue)
        \KernelProposal{\KernelComponentLabel}(\ProposedStateValue,\StateValue)
    }{
        \MutationTargetAt(\StateValue)
        \KernelProposal{\KernelComponentLabel}(\StateValue,\ProposedStateValue)
    }.
    \label{eq:experiment-kernel-mh-acceptance}
\end{equation}
The proposal \(\KernelProposal{\KernelComponentLabel}\), this acceptance probability, and the possibility of remaining at \(\StateValue\) together define the Metropolis--Hastings component kernel \(\KernelComponent{\KernelComponentLabel}\).  Gibbs components are specified directly as \(\KernelComponent{\KernelComponentLabel}\).  The complete mutation kernel is either a named mixture or an ordered composition of the component kernels, as specified below.  The estimated stabilising weight is used in every accept--reject step for the stabilised samplers.  

In each experiment subsection below, a ``mixture'' means that one component is selected randomly for a single Markov step.  By contrast, a ``sweep'' applies several component kernels in a fixed order and is therefore a composition.  This distinction is
important for the implementation of the population-genetics surrogate experiment.

For interacting SMC, before the combination stage, the same kernel definitions apply with the normalised target restricted to the current permitted model range.  After the combination stage, they apply coordinate-wise to the product target.  Thus the component proposals in the below experiment subsections define the same mutation kernels for the single-population and interacting SMC implementations.

\subsubsection{Adaptive proposals}\label{apdx:adaptive-propsals}
When the kernel is adaptive, the experiment-specific quantities identified below are fitted once at each temperature from \(\WeightedEmpiricalMeasureCurrent\), after importance weighting and before resampling.  They are held fixed during resampling and all mutation steps at that temperature; their dependence on \(\WeightedEmpiricalMeasureCurrent\) is suppressed in the component-kernel and proposal notation.  Consequently, adaptation uses the post-weighting particle weights, which already reflect the current stabilising correction, but does not update in response to accepted mutations within the same temperature. One exceptional case is in the population-genetics surrogate experiment, where terminal mutation cycles repeat this fit--freeze--mutate operation at \(\Temperature=1\).  The Gaussian mixture model experiment is non-adaptive, so it has no fitted kernel state.

When model \(\Model\) is represented, the adaptive affine kernels use the within-model normalised weights
\begin{equation}
    \KernelConditionalWeight
    =
    \frac{
        \NormalisedWeightFor{\ParticleIndex}\Indicator\{\ParticleModelFor{\ParticleIndex}=\Model\}
    }{
        \sum_{\AltParticleIndex=1}^{\NumParticles}
        \NormalisedWeightFor{\AltParticleIndex}
        \Indicator\{\ParticleModelFor{\AltParticleIndex}=\Model\}
    },
    \label{eq:kernel-conditional-weights}
\end{equation}
and fit
\begin{align}
    \KernelLocation
    &=
    \sum_{\ParticleIndex=1}^{\NumParticles}
    \KernelConditionalWeightFor{\ParticleIndex}\Param^{(\ParticleIndex)},
    \nonumber\\
    \KernelCovariance
    &=
    \sum_{\ParticleIndex=1}^{\NumParticles}
    \KernelConditionalWeightFor{\ParticleIndex}
    (\Param^{(\ParticleIndex)}-\KernelLocation)
    (\Param^{(\ParticleIndex)}-\KernelLocation)^{\Transpose}
    +10^{-4}\IdentityMatrix,
    \qquad
    \KernelCholesky(\KernelCholesky)^{\Transpose}=\KernelCovariance,
    \label{eq:kernel-affine-fit}
\end{align}
on the active coordinates.  If no particle represents \(\Model\), \eqref{eq:kernel-conditional-weights} is not evaluated.  The robust variable-selection and population-genetics adaptation maps then assign zero location and identity covariance to that model; the Gaussian factor-analysis experiment instead retains the prior-calibrated state described in its experiment-specific subsection. The affine reference coordinate is
\begin{equation*}
    \ReferenceCoordinate
    =
    (\KernelCholesky)^{-1}(\Param-\KernelLocation).
    \label{eq:kernel-affine-coordinate}
\end{equation*}
The reference density \(\ReferenceDensity\) used below is the product standard-normal density on the coordinates added or removed by a proposal.

\subsubsection{Affine transport reversible jump proposals}

The robust variable-selection, Gaussian factor-analysis, and population-genetics surrogate experiments use the affine transport construction of \citet{davies_transport_2023}.  For a proposal from \(\Model\) to \(\AltModel\), coordinates active in both models retain their entries in \(\ReferenceCoordinate\), coordinates active only in \(\AltModel\) are drawn as \(\AuxiliaryVariable\sim\ReferenceDensity\), and coordinates active only in \(\Model\) form the reverse auxiliary variable \(\ReverseAuxiliaryVariable\).  The retained and newly drawn entries form \(\AltReferenceCoordinate\), and the proposed parameter is
\begin{equation}
    \AltParam
    =
    \KernelLocationFor{\AltModel}
    +
    \KernelCholeskyFor{\AltModel}\AltReferenceCoordinate.
    \label{eq:kernel-affine-transport-map}
\end{equation}
Let \(\ModelProposalProbFor{\Model}{\AltModel}\) denote the probability of selecting destination model \(\AltModel\) from \(\Model\).  For any component \(\KernelComponent{\KernelComponentLabel}\) using this construction, its reverse-to-forward proposal ratio is
\begin{equation}
    \frac{
        \KernelProposal{\KernelComponentLabel}(\ProposedStateValue,\StateValue)
    }{
        \KernelProposal{\KernelComponentLabel}(\StateValue,\ProposedStateValue)
    }
    =
    \frac{\ModelProposalProbFor{\AltModel}{\Model}}
         {\ModelProposalProbFor{\Model}{\AltModel}}
    \frac{\ReferenceDensity(\ReverseAuxiliaryVariable)}
         {\ReferenceDensity(\AuxiliaryVariable)}
    \frac{\AbsoluteDeterminant{\KernelCholeskyFor{\AltModel}}}
         {\AbsoluteDeterminant{\KernelCholesky}}.
    \label{eq:kernel-affine-transport-proposal-ratio}
\end{equation}

As usual for reversible jump proposals, a difference in dimension between models in the jump $\Model\rightarrow\AltModel$ is accounted for in the Metropolis--Hastings proposal in the auxiliary variable density ratio factor. In situations where we use transport proposals to construct a jump between models of equal dimension, this factor reduces to one.

\subsubsection{Simplex notation}
The Gaussian mixture model experiment defines variables on a simplex. For simplicity, we define the shorthand here. For any \(\Dimension\)-component simplex \(\SimplexValue\) stored in centred log-ratio coordinate \(\SimplexCoordinate\in\R^{\Dimension-1}\), write
\begin{equation}
    \SimplexValue
    =
    \SimplexInverseChart{\Dimension}(\SimplexCoordinate)
    =
    \SoftmaxFunction
    \left(
        \SimplexCoordinateEntryFor{1},\ldots,
        \SimplexCoordinateEntryFor{\Dimension-1},
        -\sum_{\SimplexCoordinateIndex=1}^{\Dimension-1}
        \SimplexCoordinateEntryFor{\SimplexCoordinateIndex}
    \right),
    \qquad
    \SimplexCoordinate=\SimplexChart{\Dimension}(\SimplexValue),
    \label{eq:experiment-simplex-transform}
\end{equation}
and let \(\SimplexInverseLogJacobian{\Dimension}(\SimplexCoordinate)\) denote the log absolute Jacobian of \(\SimplexInverseChart{\Dimension}\).  Here \(\SimplexCoordinateEntryFor{\SimplexCoordinateIndex}\) is entry \(\SimplexCoordinateIndex\) of \(\SimplexCoordinate\).  All target densities and proposal ratios below are evaluated in the stored coordinates.

\subsection{Robust variable selection experiment}
\label{app:robust-vs-mutation-kernel}

We use the regression-model notation of \eqref{eq:robust-vs-regression}--\eqref{eq:robust-vs-likelihood}. The reported single-population transdimensional runs for the robust variable selection experiment use an adaptive two-component mixture
\begin{equation}
    \frac{1}{2}\KernelWithin
    +
    \frac{1}{2}\KernelBetween.
    \label{eq:robust-vs-mixture-kernel}
\end{equation}
The adaptive quantities are \((\KernelLocation,\KernelCholesky)\) from \eqref{eq:kernel-affine-fit} for each of the eight models and the weighted empirical model probabilities
\begin{equation*}
      \KernelModelProposalMass
      \propto
      \sum_{\ParticleIndex=1}^{\NumParticles}
      \NormalisedWeightFor{\ParticleIndex}
      \Indicator\{\ParticleModelFor{\ParticleIndex}=\Model\}
      +
      10^{-6}
      \Indicator\left\{
          \sum_{\ParticleIndex=1}^{\NumParticles}
          \Indicator\{\ParticleModelFor{\ParticleIndex}=\Model\}=0
      \right\},
      \qquad
      \sum_{\Model\in\ModelSet}\KernelModelProposalMass=1.
      \label{eq:robust-vs-adapted-model-mass}
  \end{equation*}
Thus \(\KernelModelProposalMassFor{\Model}\) is the normalised proposal mass, with \(10^{-6}\) used only as a fallback for an unrepresented model.

For \(\KernelWithin\), let \(\ActiveCoordinateSetFor{\Model}\) be the set of active coefficient-coordinate indices in the saturated representation of model \(\Model\).  This includes the intercept and every coordinate in an active multi-coordinate block.  One coordinate is selected uniformly from this set.  In affine coordinates the proposal is
\begin{equation}
    \ReferenceCoordinate^{\star}
    =
    \ReferenceCoordinate
    +0.4\ProposalNoise\CoordinateBasisVectorFor{\RobustSelectedCoordinate},
    \qquad
    \RobustSelectedCoordinate
    \sim\UniformDistribution(\ActiveCoordinateSetFor{\Model}),
    \qquad
    \ProposalNoise\sim\Normal(0,1).
    \label{eq:robust-vs-within-proposal}
\end{equation}
Here \(\CoordinateBasisVectorFor{\RobustSelectedCoordinate}\) is the standard coordinate vector associated with the selected active coefficient.  This is the proposal for \(\KernelWithin\).  It is symmetric conditional on the frozen fitted state and, together with
\eqref{eq:experiment-kernel-mh-acceptance}, defines that component kernel.

For \(\KernelBetween\), a destination model \(\AltModel\) is drawn
independently from \(\KernelModelProposalMass\).  Coordinates active under both models retain their entries in \(\ReferenceCoordinate\), coordinates active only under \(\AltModel\) are drawn independently from \(\Normal(0,1)\), and coordinates active only under \(\Model\) are discarded and become the reverse auxiliary variables.  The vector assembled from the retained and newly drawn coordinates is \(\AltReferenceCoordinate\), and the proposed coefficient vector is given by \eqref{eq:kernel-affine-transport-map}.  In \eqref{eq:kernel-affine-transport-proposal-ratio}, the destination-model probability is \(\ModelProposalProbFor{\Model}{\AltModel}=\KernelModelProposalMassFor{\AltModel}\).  That proposal ratio and \eqref{eq:experiment-kernel-mh-acceptance} define \(\KernelBetween\).  If the sampled destination equals the current model, \(\KernelBetween\) instead applies the within-model proposal \eqref{eq:robust-vs-within-proposal}.  The frozen mixture \eqref{eq:robust-vs-mixture-kernel} is applied 20 times at each temperature.

The fixed-model reference for the robust variable selection experiment sets the cross-model probability to zero and uses a non-adaptive Gaussian random walk with independent increments of standard deviation \(0.4\) on all active coefficients.  It also applies 20 Metropolis--Hastings steps at each temperature.

\subsection{Gaussian mixture model experiment}
\label{app:gmm-mutation-kernels}

We use the mixture-model notation of \eqref{eq:gmm-likelihood}--\eqref{eq:gmm-priors}. The reported runs for the Gaussian mixture model experiment use a non-adaptive four-component mixture
\begin{equation*}
    \frac{1}{4}\KernelGMMWeight
    +\frac{1}{4}\KernelGMMSpacing
    +\frac{1}{4}\KernelGMMScale
    +\frac{1}{4}\KernelRJ,
    \label{eq:gmm-mixture-kernel}
\end{equation*}
where \(\KernelGMMWeight\) updates the mixture weights, \(\KernelGMMSpacing\) updates the spacing simplex, \(\KernelGMMScale\) updates a component scale, and \(\KernelRJ\) is the birth/death kernel.  One component is selected independently for each particle and mutation step.  The mixture is applied $\NumMutations=20$ times at each temperature.

\subsubsection{Within-model proposal component}
Both simplex-valued parameters use the common transform \eqref{eq:experiment-simplex-transform}.  For \(\KernelGMMWeight\), take \(\Dimension=\Model\) and \(\SimplexValue=\GMMWeights\). For \(\KernelGMMSpacing\), take \(\Dimension=\Model+1\) and \(\SimplexValue=\GMMSpacing\).  In either component, let \(\GMMComponent\) be the lower index selected uniformly from \(\{1,\ldots,\Dimension-1\}\), so \(\GMMAdjacentComponent=\GMMComponent+1\).  The adjacent pair \((\SimplexEntryFor{\GMMComponent}, \SimplexEntryFor{\GMMAdjacentComponent})\) is updated as
\begin{equation*}
    \ProposedSimplexEntryFor{\GMMComponent}
    =\GMMSplitFraction
    (\SimplexEntryFor{\GMMComponent}
    +\SimplexEntryFor{\GMMAdjacentComponent}),
    \qquad
    \ProposedSimplexEntryFor{\GMMAdjacentComponent}
    =(1-\GMMSplitFraction)
    (\SimplexEntryFor{\GMMComponent}
    +\SimplexEntryFor{\GMMAdjacentComponent}),
    \qquad
    \GMMSplitFraction\sim\BetaDistribution(1,1).
    \label{eq:gmm-simplex-pair-proposal}
\end{equation*}
All entries outside the selected pair are unchanged.  Let \(\KernelSimplexPairProposal\) denote the density of this adjacent-pair proposal in the stored coordinate. Set \(\ProposedSimplexCoordinate=\SimplexChart{\Dimension}(\ProposedSimplexValue)\).  Since the split distribution is uniform, both named simplex components have log proposal ratio
\begin{equation*}
    \log\frac{
        \KernelSimplexPairProposal
        (\ProposedSimplexCoordinate,\SimplexCoordinate)
    }{
        \KernelSimplexPairProposal
        (\SimplexCoordinate,\ProposedSimplexCoordinate)
    }
    =
    \SimplexInverseLogJacobian{\Dimension}(\SimplexCoordinate)
    -\SimplexInverseLogJacobian{\Dimension}(\ProposedSimplexCoordinate).
    \label{eq:gmm-simplex-pair-ratio}
\end{equation*}
For \(\KernelGMMScale\), the selected component index \(\GMMComponent\) is uniform on \(\{1,\ldots,\Model\}\), and
\begin{equation*}
    \log\GMMScale^{\star}
    =
    \log\GMMScale+\ProposalNoise,
    \qquad \ProposalNoise\sim\Normal(0,1),
    \label{eq:gmm-scale-proposal}
\end{equation*}
which is symmetric in the stored log-scale coordinate.

\subsubsection{Reversible jump proposal component}
The transdimensional component first chooses birth or death with probability one half each.  An unavailable direction at \(\Model=2\) or \(\Model=20\) is rejected.  Write \(\KernelRJProposal\) for the proposal density of the local component \(\KernelRJ\).  For a birth from \(\Model\) to \(\Model+1\), draw \(\GMMSpacingSplitLocation\sim\UniformDistribution(0,1)\), locate the spacing interval containing \(\GMMSpacingSplitLocation\), and denote its index by \(\GMMSpacingIntervalIndex\).  That interval is split at \(\GMMSpacingSplitLocation\).  Let \(\GMMComponent\) index the weight whose cumulative boundary is nearest to \(\GMMSpacingSplitLocation\).  This weight is split into the adjacent entries \(\GMMComponent\) and \(\GMMAdjacentComponent\) as
\begin{equation*}
    (\GMMWeightFor{\GMMComponent}^{\star},
     \GMMWeightFor{\GMMAdjacentComponent}^{\star})
    =
    (\GMMWeightSplitFraction\GMMWeight,
     (1-\GMMWeightSplitFraction)\GMMWeight),
    \qquad
    \GMMWeightSplitFraction\sim\BetaDistribution(1,1),
    \label{eq:gmm-birth-weight-split}
\end{equation*}
and the new scale \(\GMMScale^\star\) inserted at index \(\GMMComponent\) is drawn from \(\HalfNormal(10)\).  Because the scale is stored on the log scale, its proposal density in the implemented coordinate is
\begin{equation*}
    \GMMLogScaleProposalDensity(\log\GMMScale)
    =
    \HalfNormal(\GMMScale;10)\GMMScale.
    \label{eq:gmm-log-scale-proposal-density}
\end{equation*}
Let \(\GMMWeightCoordinate,\GMMSpacingCoordinate\) and \(\GMMWeightCoordinate^\star,\GMMSpacingCoordinate^\star\) be the old and new centred log-ratio coordinates.  The implemented reverse-to-forward log proposal ratio is
\begin{align*}
    \log\frac{\KernelRJProposal(\ProposedStateValue,\StateValue)}
             {\KernelRJProposal(\StateValue,\ProposedStateValue)}
    ={}&
    \log \GMMWeight
    -\log(\Model+1)
    -\log\GMMLogScaleProposalDensity(\log\GMMScale^\star)
    \nonumber\\
    &+\SimplexInverseLogJacobian{\Model}(\GMMWeightCoordinate)
    -\SimplexInverseLogJacobian{\Model+1}(\GMMWeightCoordinate^\star)
    +\SimplexInverseLogJacobian{\Model+1}(\GMMSpacingCoordinate)
    -\SimplexInverseLogJacobian{\Model+2}(\GMMSpacingCoordinate^\star).
\end{align*}
The death proposal selects \(\GMMSpacingIntervalIndex\) uniformly from \(\{1,\ldots,\Model\}\), merges spacing entries \(\GMMSpacingIntervalIndex\) and \(\GMMSpacingIntervalIndex+1\), and removes \(\GMMScaleFor{\GMMSpacingIntervalIndex}\).  Let \(\GMMComponent\) denote the lower index of the associated adjacent weight pair.  The implementation takes \(\GMMComponent=\GMMSpacingIntervalIndex-1\) at the right boundary, or when the left selected spacing is shorter than its right neighbour and a left weight exists. Otherwise, \(\GMMComponent=\GMMSpacingIntervalIndex\). 
The merged weight is \(\GMMWeightFor{\GMMComponent}+\GMMWeightFor{\GMMAdjacentComponent}\), and the inverse split fraction is 
\(\GMMWeightSplitFraction=\GMMWeightFor{\GMMComponent}/ (\GMMWeightFor{\GMMComponent}+\GMMWeightFor{\GMMAdjacentComponent})\).
With stars denoting the state after deletion, its implemented
reverse-to-forward log proposal ratio is
\begin{align*}
    \log\frac{\KernelRJProposal(\ProposedStateValue,\StateValue)}
             {\KernelRJProposal(\StateValue,\ProposedStateValue)}
    ={}&
    -\log(\GMMWeightFor{\GMMComponent}
          +\GMMWeightFor{\GMMAdjacentComponent})
    +\log\Model
    +\log\GMMLogScaleProposalDensity
        (\log\GMMScaleFor{\GMMSpacingIntervalIndex})
    \nonumber\\
    &+\SimplexInverseLogJacobian{\Model}(\GMMWeightCoordinate)
    -\SimplexInverseLogJacobian{\Model-1}(\GMMWeightCoordinate^\star)
    +\SimplexInverseLogJacobian{\Model+1}(\GMMSpacingCoordinate)
    -\SimplexInverseLogJacobian{\Model}(\GMMSpacingCoordinate^\star).
    \label{eq:gmm-death-proposal-ratio}
\end{align*}
Each proposal above, together with \eqref{eq:experiment-kernel-mh-acceptance}, defines its named component of \eqref{eq:gmm-mixture-kernel}.

\subsection{Gaussian factor-analysis experiment}
\label{app:factor-analysis-mutation-kernel}

We use the factor-analysis notation of \eqref{eq:factor-analysis-observation-model}--\eqref{eq:factor-analysis-priors}.  The parameter is stored in a saturated coordinate vector containing the lower-triangular loading coordinates followed by the six log-uniqueness coordinates. For model \(\Model\), the active coordinates are \(\log\FALoadingFor{k}{k}\) for the positive diagonal loadings, \(\FALoadingFor{j}{k}\) for the off-diagonal loadings with \(j>k\), and \(\log\FAUniquenessFor{j}\) for the six positive uniqueness entries. Hence
\begin{equation*}
    \ModelDim
    =
    6+\sum_{k=1}^{\Model}(7-k),
    \qquad
    \ModelDim\in\{12,17,21,24\}
    \quad\text{for}\quad
    \Model\in\{1,2,3,4\}.
    \label{eq:factor-analysis-model-dimension}
\end{equation*}
The reported transdimensional runs use the adaptive mixture
\begin{equation}
    \frac{1}{2}\KernelAffineWithin
    +\frac{1}{2}\KernelAffineRJ.
    \label{eq:factor-analysis-mixture-kernel}
\end{equation}

\subsubsection{Adaptive affine state}

For each model, the adaptive quantities are \((\KernelLocation,\KernelCholesky)\) from \eqref{eq:kernel-affine-fit}. Before an empirical fit is available, the affine state is a diagonal Gaussian approximation calibrated to the transformed parameter prior:
\begin{equation}
    \begin{array}{c|cc}
        \text{coordinate} & \text{location} & \text{marginal scale} \\
        \hline
        \FALoadingFor{j}{k},\ j>k
        & 0 & 1 \\
        \log\FALoadingFor{k}{k}
        & -\{\gamma+\log(2)\}/2 & \sqrt{\pi^2/8} \\
        \log\FAUniquenessFor{j}
        & \log(0.05)-\operatorname{digamma}(1.1)
        & \sqrt{\operatorname{trigamma}(1.1)}
    \end{array}
    \label{eq:factor-analysis-prior-affine-state}
\end{equation}
where \(\gamma\) is the Euler--Mascheroni constant.

At each temperature, a new empirical affine fit is proposed separately for every represented model. Because the model-conditional weights in \eqref{eq:kernel-conditional-weights} sum to one, the fit replaces the current affine state for model \(\Model\) only when its model-conditional effective sample size satisfies
\begin{equation}
    \left[
        \sum_{\ParticleIndex=1}^{\NumParticles}
        \left(\KernelConditionalWeightFor{\ParticleIndex}\right)^2
    \right]^{-1}
    \geq 2\ModelDim.
    \label{eq:factor-analysis-affine-fit-threshold}
\end{equation}
An empirical covariance based on fewer effectively weighted particles is poorly determined relative to its dimension. Even with ridge regularisation, such a fit can yield a badly scaled transport map and unstable determinant and auxiliary-density terms in the reversible-jump ratio. The threshold in \eqref{eq:factor-analysis-affine-fit-threshold} is therefore a practical proposal-stability safeguard, rather than part of the target distribution. If the threshold is not met, the most recent accepted fit is retained; if no empirical fit has yet been accepted, the prior-calibrated state in \eqref{eq:factor-analysis-prior-affine-state} is retained. When a model is absent, its model-conditional weights are not formed and the same retention rule applies. This also keeps the transport into an unrepresented model well defined. The resulting affine state is frozen during all mutation steps at that temperature.

\subsubsection{Within-model proposal component}

For \(\KernelAffineWithin\), all active reference coordinates are updated simultaneously according to
\begin{equation*}
    \ReferenceCoordinate^{\star}
    =
    \ReferenceCoordinate
    +0.4\VectorProposalNoiseFor{\mathrm{within}},
    \qquad
    \VectorProposalNoiseFor{\mathrm{within}}
    \sim\Normal(0,\IdentityMatrix_{\ModelDim}).
    \label{eq:factor-analysis-affine-within}
\end{equation*}
The model indicator and all inactive saturated coordinates are unchanged. Conditional on the frozen affine state, the proposal is symmetric, so \eqref{eq:experiment-kernel-mh-acceptance} reduces to the ratio of the mutation-target densities.

\subsubsection{Reversible jump proposal component}

For \(\KernelAffineRJ\), the destination \(\AltModel\) is selected uniformly from \(\ModelSet\setminus\{\Model\}\), so \(\ModelProposalProbFor{\Model}{\AltModel}=1/3\). Thus the proposal can change the factor count by more than one, and the forward and reverse model-selection probabilities cancel. The six log-uniqueness coordinates are active under every model and retain their entries in \(\ReferenceCoordinate\), as do loading coordinates active under both models. For a move to a higher-dimensional model, newly active loading coordinates are drawn independently from \(\ReferenceDensity\). For a move to a lower-dimensional model, the removed loading coordinates form the reverse auxiliary variable. The proposed parameter is obtained from \eqref{eq:kernel-affine-transport-map}; the determinant and auxiliary-density terms in \eqref{eq:kernel-affine-transport-proposal-ratio}, together with \eqref{eq:experiment-kernel-mh-acceptance}, define \(\KernelAffineRJ\).

Each of the \(\NumMutations=20\) mutation steps at a temperature independently selects \(\KernelAffineWithin\) or \(\KernelAffineRJ\) with probability one half according to \eqref{eq:factor-analysis-mixture-kernel}. Thus there are 20 component selections, rather than 20 applications of each component.

The fixed-model reference runs omit \(\KernelAffineRJ\) and apply 20 steps of \(\KernelAffineWithin\) at each temperature, with the same adaptation rule and proposal scale.

\subsection{Population-genetics surrogate experiment}
\label{app:popgen-mutation-kernel}

We use the latent-allocation and allele-frequency notation of
\eqref{eq:popgen-likelihood}--\eqref{eq:popgen-prior}.  In particular, for
\(\PopGenPopulation\in\{1,\ldots,\Model\}\) and
\(\PopGenLocus\in\{1,\ldots,\PopGenNumLoci\}\),
\begin{equation*}
    \PopGenAlleleProbFor{\PopGenPopulation}{\PopGenLocus}
    =
    \SigmoidFunction
    (\PopGenAlleleLogitFor{\PopGenPopulation}{\PopGenLocus}).
    \label{eq:popgen-allele-logit-definition}
\end{equation*}
The reported runs for the population-genetics surrogate experiment use adaptive affine transport.  The adaptive quantities are \((\KernelLocation,\KernelCholesky)\), fitted separately for each model from the flattened active allele-logit block using \eqref{eq:kernel-affine-fit}; the discrete allocations are not included in the covariance fit.

Each configured group of three mutation steps is one ordered sweep,
\begin{equation*}
    \KernelTransport\circ\KernelAllele\circ\KernelAllocation,
    \label{eq:popgen-composition-kernel}
\end{equation*}
with the allocation Gibbs kernel applied first.  These three named kernels are the component kernels in the displayed composition.  For each allele copy, \(\KernelAllocation\) samples independently from
\begin{equation}
    \Prob(\PopGenAllocation=\PopGenPopulation
    \mid\PopGenAlleleLogit,\Model,\Temperature_{\TempIndex})
    \propto
    \Indicator\{\PopGenPopulation\leq\Model\}
    \left[
        \PopGenAlleleProbFor{\PopGenPopulation}{\PopGenLocus}^{\Indicator\{\PopGenAllele=2\}}
        (1-\PopGenAlleleProbFor{\PopGenPopulation}{\PopGenLocus})^{\Indicator\{\PopGenAllele=1\}}
    \right]^{\Temperature_{\TempIndex}}.
    \label{eq:popgen-allocation-gibbs}
\end{equation}
For \(\KernelAllele\), let
\(\PopGenAlleleCountFor{2}{\PopGenPopulation}{\PopGenLocus}\) and
\(\PopGenAlleleCountFor{1}{\PopGenPopulation}{\PopGenLocus}\) be the numbers
of alleles coded two and one at locus \(\PopGenLocus\) currently allocated to
population \(\PopGenPopulation\).  Then
\begin{equation*}
    \PopGenAlleleProbFor{\PopGenPopulation}{\PopGenLocus}^{\star}
    \sim
    \BetaDistribution
    \left(
        1+\Temperature_{\TempIndex}
        \PopGenAlleleCountFor{2}{\PopGenPopulation}{\PopGenLocus},
        1+\Temperature_{\TempIndex}
        \PopGenAlleleCountFor{1}{\PopGenPopulation}{\PopGenLocus}
    \right),
    \qquad
    (\PopGenAlleleLogitFor{\PopGenPopulation}{\PopGenLocus})^{\star}
    =
    \log\frac{
        \PopGenAlleleProbFor{\PopGenPopulation}{\PopGenLocus}^{\star}
    }{
        1-\PopGenAlleleProbFor{\PopGenPopulation}{\PopGenLocus}^{\star}
    }.
    \label{eq:popgen-allele-gibbs}
\end{equation*}
These two components are exact Gibbs kernels for the within-model tempered
target and hence are accepted with probability one.

The transport component is itself the mixture
\begin{equation*}
    \KernelTransport
    =
    \frac{1}{2}\KernelAffineWithin
    +\frac{1}{2}\KernelAffineRJ.
    \label{eq:popgen-transport-mixture}
\end{equation*}
For \(\KernelAffineWithin\), all active affine coordinates are perturbed as
\begin{equation*}
    \ReferenceCoordinate^\star
    =
    \ReferenceCoordinate+0.25\PopGenAffineNoise,
    \qquad
    \PopGenAffineNoise\sim\Normal(0,\IdentityMatrix).
    \label{eq:popgen-affine-within}
\end{equation*}
For \(\KernelAffineRJ\), the proposed model is \(\Model+1\) or
\(\Model-1\), with equal probability in the interior and the only valid direction at a boundary. It uses the common construction in
\eqref{eq:kernel-affine-transport-map}--\eqref{eq:kernel-affine-transport-proposal-ratio} on the active allele-logit coordinates.  Conditional on either proposed logit block, including a within-model proposal, a fresh allocation array is drawn from \eqref{eq:popgen-allocation-gibbs}.

Let \(\ModelProposalProbFor{\Model}{\AltModel}\) be the adjacent-model proposal probability and let \(\KernelAllocationProposal(\PopGenAllocation\mid\Model,\PopGenAlleleLogit)\) denote the Gibbs density in \eqref{eq:popgen-allocation-gibbs}.  Write \(\KernelAffineRJProposal\) and \(\KernelAffineWithinProposal\) for the proposal densities of \(\KernelAffineRJ\) and \(\KernelAffineWithin\), respectively.  In the following ratios, \((\PopGenAlleleLogit)^\star\) is the complete proposed logit array and \(\PopGenAllocation^\star\) is the complete freshly drawn allocation array.  The affine-RJ branch has proposal ratio
\begin{equation*}
    \frac{\KernelAffineRJProposal(\ProposedStateValue,\StateValue)}
         {\KernelAffineRJProposal(\StateValue,\ProposedStateValue)}
    =
    \frac{\ModelProposalProbFor{\AltModel}{\Model}}
         {\ModelProposalProbFor{\Model}{\AltModel}}
    \frac{\ReferenceDensity(\ReverseAuxiliaryVariable)}
         {\ReferenceDensity(\AuxiliaryVariable)}
    \frac{\AbsoluteDeterminant{\KernelCholeskyFor{\AltModel}}}
         {\AbsoluteDeterminant{\KernelCholesky}}
    \frac{
        \KernelAllocationProposal
        (\PopGenAllocation\mid\Model,\PopGenAlleleLogit)
    }{
        \KernelAllocationProposal
        (\PopGenAllocation^\star\mid\AltModel,(\PopGenAlleleLogit)^\star)
    }.
    \label{eq:popgen-affine-rj-proposal-ratio}
\end{equation*}
The auxiliary-density terms are omitted in the direction in which the corresponding auxiliary vector is empty.  For the within-model branch, the model-direction and auxiliary terms cancel, but the allocation-density ratio remains:
\begin{equation*}
    \frac{\KernelAffineWithinProposal(\ProposedStateValue,\StateValue)}
         {\KernelAffineWithinProposal(\StateValue,\ProposedStateValue)}
    =
    \frac{
        \KernelAllocationProposal
        (\PopGenAllocation\mid\Model,\PopGenAlleleLogit)
    }{
        \KernelAllocationProposal
        (\PopGenAllocation^\star\mid\Model,(\PopGenAlleleLogit)^\star)
    }.
    \label{eq:popgen-affine-within-proposal-ratio}
\end{equation*}
Applying \eqref{eq:experiment-kernel-mh-acceptance} to the two branch proposals defines \(\KernelAffineWithin\) and \(\KernelAffineRJ\), and hence the mixture \(\KernelTransport\).

All reported single-population transdimensional methods use the same fitted state and kernel.  The interacting SMC baseline fits the affine state separately within each restricted population before expansion and uses the same kernel after expansion and combination.